\documentclass[10.5pt]{article}
\usepackage{amsfonts}
\usepackage{fullpage,graphicx,subfigure,mathdots,mathpazo,color}
\usepackage{amsmath,amscd,tikz,mathrsfs,cite}
\usepackage[normalem]{ulem}
\usepackage{amsmath}
\usepackage{setspace}
\usepackage{epsfig,amsmath,graphicx,amssymb,overpic}
\usepackage{bm}
\usepackage{graphicx}
\usepackage{subfigure, xcolor}
\usepackage{ntheorem}
\usepackage{listings,diagbox}
\usepackage{color}
\usepackage{epsfig,amsmath,graphicx,amssymb,overpic}
\usepackage{booktabs}
\usepackage{diagbox}
\usepackage{graphicx}
\usepackage{dcolumn}
\usepackage{bm}
\usepackage{graphicx}
\usepackage{subfigure}
\usepackage{epsfig,amsmath,graphicx,amssymb,overpic,cite}
\usepackage{makecell}
\usepackage{geometry}
\usepackage{epsfig}
\usepackage{epstopdf}
\usepackage[colorlinks=true, allcolors=blue]{hyperref}
\usepackage{bm}
\numberwithin{equation}{section}
\usepackage{lipsum}
\usepackage{appendix}

\usepackage{indentfirst}
\numberwithin{equation}{section}

\makeatletter

\newcommand{\Rmnum}[1]{\expandafter\@slowromancap\romannumeral #1@}
\makeatother

\newcommand{\proref}[1]{$\mathbf{Proposition}$~\ref{#1}}
\newcommand{\sectionref}[1]{$\mathbf{Section}$~\ref{#1}}
\newcommand{\figref}[1]{$\mathbf{Fig}$~\ref{#1}}

\def\be{\begin{equation}}
\def\ee{\end{equation}}
\def\bee{\begin{eqnarray}}
\def\ene{\end{eqnarray}}
\def\bes{\begin{subequations}}
\def\ees{\end{subequations}}
\def\no{\nonumber}

\newcommand{\ii}{\mathrm{i}}

\newtheorem{RH}{Riemann-Hilbert Problem}
\newtheorem{dRH}{$\bar\partial$-Riemann-Hilbert Problem}

\newtheorem{dbar}{$\bar{\partial}$-Problem}

\def\det{{\rm det}}

\def\l{\left}
\def\r{\right}
\def\v{\vspace{0.1in}}
\def\no{{\nonumber}}

\theoremstyle{plain}
\newtheorem{theorem}{Theorem}[section]

\newtheorem{proposition}[theorem]{Proposition}

\newtheorem{condition}[theorem]{Condition}

\theoremstyle{definition}

\newtheorem{remark}[theorem]{Remark}

\allowdisplaybreaks[4]

\title{\bf Long-time asymptotics for the Toda lattice  with low-regularity initial data}

\begin{document}

\baselineskip=14pt \renewcommand {\thefootnote}{\dag}
	\renewcommand
	{\thefootnote}{\ddag} \renewcommand {\thefootnote}{ }
	
	\pagestyle{plain}

\begin{center}
	\baselineskip=18pt \leftline{} \vspace{0.05in} 
	{\large\bf On the long-time asymptotics for the Toda lattice  with low-regularity initial data} \\[0.2in]
\end{center}

\begin{center}
	{{Zhuojie Lin}$^{1,2}$,\,\,  Zhenya\, Yan$^{3,1,2,*}$,\,\,  Guoqiang\, Zhang$^{1}$}
	\footnote{$^{*}${\it Email address}: zyyan@mmrc.iss.ac.cn (Corresponding author)}  \\[0.1in]
	\baselineskip=11pt {\footnotesize  $^1${\it State Key Laboratory of Mathematical Sciences, Academy of Mathematics and Systems Science, Chinese Academy of Sciences,\\  Beijing 100190, China}}\\
	{\footnotesize  $^2${\it School of Mathematical Sciences, University of Chinese Academy of Sciences, Beijing 100049, China}}\\
	{\footnotesize  $^3${\it School of Mathematics and Information Science, Zhongyuan University of Technology, Zhengzhou 450007, China}} \\
\end{center}
\vspace{0.2in}

\begin{abstract}
 In this paper, we investigate the long-time asymptotical behaviors of the Toda lattice for low-regularity initial data in the weighted space $\ell^{3,1}$ by using the $\bar\partial$-nonlinear steepest-descent method. In the similarity region, we derive the soliton-resolution asymptotics, with the local radiation contribution described by a parabolic-cylinder model. We also analyze the Transition zones near the critical rays, where a Painlev\'e-II structure emerges in the leading asymptotics. These results extend the asymptotic analysis of the Toda lattice to the weaker initial-data regularity and incorporate the transition behavior into the long-time picture.

\vspace{1em}
\end{abstract}
	
	\baselineskip=14pt \renewcommand {\thefootnote}{\dag}
	\renewcommand
	{\thefootnote}{\ddag} \renewcommand {\thefootnote}{ }
	
	\pagestyle{plain}

	
	
	\begin{spacing}{1.05}
		\tableofcontents
	\end{spacing}

\section{Introduction}
\subsection{Background and Motivation}

In 1953$\sim$1955, the study of nonlinear wave motion in lattices gained considerable momentum following the Fermi--Pasta--Ulam experiment, which exposed the nontrivial energy-transfer and recurrence properties of weakly nonlinear chains \cite{FermiPastaUlam1955}. In 1965, a related line of development emerged from the continuum theory: Zabusky and Kruskal showed that solutions of the Korteweg--de Vries (KdV) equation exhibit particle-like soliton interactions \cite{ZabuskyKruskal1965}. These results highlighted the interplay between dispersion and nonlinearity in the formation of coherent structures, and naturally motivated the search for analogous wave phenomena in discrete systems. One important outcome was the Toda lattice \cite{Toda1967a,Toda1967b,Toda1981,Toda18}
\bee\label{Toda}
	\dfrac{d^2}{dt^2}q(n,t)=e^{-(q(n,t)-q(n-1,t))}-e^{-(q(n+1,t)-q(n,t))},\quad n\in \mathbb{Z},
\ene
introduced through an interaction potential that depends exponentially on the displacement between neighboring particles. Besides supporting localized nonlinear waves, this model has the distinctive property of complete integrability.

Several complementary formulations have shaped the mathematical theory of the Toda lattice, including its Hamiltonian and Lax structures and Hirota's bilinear formalism \cite{Toda1981,Flaschka1974,FlaschkaInverse1974,mana,Moser1975,Hirota1977}. Since the spectral approach used in this paper is based on the Lax representation, we recall the Toda lattice \eqref{Toda} in the particle coordinates and momenta \cite{KrugerTeschl2009}
\begin{equation}
	\label{1-1}
 \begin{array}{l}
   	\dfrac{d}{dt}p(n,t)=-\dfrac{\partial \hat H(p(n,t),q(n,t))}{\partial q(n,t)}=e^{-(q(n,t)-q(n-1,t))}-e^{-(q(n+1,t)-q(n,t))},
	\qquad n\in\mathbb Z, \v\\
   \dfrac{d}{dt}q(n,t)=\dfrac{\partial \hat H(p(n,t),q(n,t))}{\partial p(n,t)}=p(n,t),
  \end{array}
\end{equation}
where the Hamiltonian of the system describing a chain of particles with nearest neighbor interaction is
\bee
 \hat H(p(n,t),q(n,t))=\sum_{n\in\mathbb{Z}}\left[\frac{1}{2}p^2(n,t)-V(q(n+1,t)-q(n,t))\right]
\ene
with  the interaction potential being $V(r)=e^{-r}+r-1$ \cite{Toda1967a,Toda1967b}.
System \eqref{1-1} can be rewritten as another Flaschka form \cite{Flaschka1974}
\begin{equation}
	\label{1-3}
		\begin{array}{l}
   \dfrac{d}{dt}a(n,t)=a(n,t)\bigl[b(n+1,t)-b(n,t)\bigr],\v\\
	\dfrac{d}{dt}b(n,t)=2\bigl[a^2(n,t)-a^2(n-1,t)\bigr].
   \end{array}
\end{equation}
where the Flaschka variables are related to the original coordinates and momenta by
\begin{equation}
	\label{1-2}
	   a(n,t)=\frac{1}{2}e^{-\frac{1}{2}(q(n+1,t)-q(n,t))}, \qquad
	 b(n,t)=-\frac{1}{2}p(n,t).
   \end{equation}
In these variables, the evolution can be written as a Lax equation. Introducing the shift operators $(S^\pm f)(n)=f(n\pm1)$, one defines the Lax pair of \eqref{1-3} by \cite{KrugerTeschl2009,Teschl2000}
\begin{equation}
	\label{1-4}
	\left\{\begin{aligned}
		\mathcal{H}(n,t)&=a(n,t)S^++a(n-1,t)S^-+b(n,t),\\
		\mathcal{P}(n,t)&=a(n,t)S^+-a(n-1,t)S^-.
	\end{aligned}\right.
\end{equation}
The corresponding Lax equation is
$\frac{d}{dt}\mathcal{H}(n,t)=\mathcal{P}(n,t)\mathcal{H}(n,t)-\mathcal{H}(n,t)\mathcal{P}(n,t)$,
which is precisely the Flaschka system above, which makes the integrable structure explicit.

The Lax formulation is more than a convenient rewriting of the equations: it implies that the spectrum of the Jacobi operator $\mathcal{H}(t)$ is invariant under the Toda evolution \cite{Lax1968}. Consequently, questions about the lattice dynamics can be approached through direct and inverse spectral theory. This perspective underlies both Flaschka's inverse-scattering construction for the infinite chain and Moser's treatment of the finite-particle problem \cite{FlaschkaInverse1974,Moser1975}. It also connects the Toda hierarchy with commuting difference operators and with algebro-geometric solutions \cite{Teschl1999,Teschl2000,BullaGesztesyHoldenTeschl1998,GesztesyHoldenMichorTeschl2008}. In particular, periodic and finite-gap backgrounds lead to spectral bands separated by gaps, with the associated structure encoded by algebraic curves. The same operator-theoretic framework therefore provides a common basis for studying the hierarchy, finite-gap dynamics, and inverse-scattering problems.

The inverse-scattering transform (IST) provides a systematic way to exploit this spectral structure. Its modern development can be traced to the method of Gardner, Greene, Kruskal, and Miura for the KdV equation \cite{GardnerGreeneKruskalMiura1967}. Subsequent formulations by Zakharov and Shabat, and by Ablowitz, Kaup, Newell, and Segur, extended the method to broader classes of integrable equations \cite{ZakharovShabat1972,AblowitzKaupNewellSegur1974}. The underlying scattering framework was further developed for first-order systems by Beals and Coifman \cite{BealsCoifman1984}.
In the Toda setting, scattering theory is formulated in terms of the Jacobi operator associated with the Flaschka variables. Flaschka obtained the inverse-scattering solution for the lattice \cite{FlaschkaInverse1974}; later work by Teschl placed the trace identities and inverse spectral problem in a unified operator-theoretic setting \cite{TeschlTrace1998,Teschl1999,Teschl2000}. The theory has since been extended beyond the constant background, including Jacobi operators with quasi-periodic and steplike quasi-periodic asymptotics \cite{EgorovaMichorTeschl2006,EgorovaMichorTeschl2007a,EgorovaMichorTeschl2007b}.

A particularly useful formulation of the inverse-scattering step is the Riemann--Hilbert (RH) representation. Instead of reconstructing the solution directly from the scattering data, one seeks an analytic function on the complement of a contour whose boundary values satisfy a prescribed jump relation and normalization; the scattering information is incorporated into the jump matrix \cite{FokasItsKitaev1992,Deift1999}. This formulation makes techniques such as matrix factorization and contour deformation available for the study of the inverse problem. RH methods have also played a central role in the asymptotic analysis of orthogonal polynomials and in random-matrix theory \cite{DeiftKriecherbauerMcLaughlinVenakidesZhou1999,Deift1999}, and have consequently become a powerful tool for deriving long-time behavior in integrable systems.

For oscillatory RH problems, Deift and Zhou introduced the nonlinear steepest-descent method and first applied it to the long-time analysis of the modified KdV equation \cite{DeiftZhou1993}; the approach was subsequently developed to obtain higher-order asymptotic expansions for integrable systems \cite{DeiftZhou1994}. Its main steps consist of factoring the jump matrix and deforming the contour so that the oscillatory terms become amenable to asymptotic estimation. The resulting problem is approximated locally near stationary phase points or spectral endpoints by suitable model solutions (parametrices), while the difference between the exact and approximate solutions is controlled through a small-norm RH problem. Applications include regimes with more complicated modulation, such as the collisionless-shock region for KdV equation \cite{DeiftVenakidesZhou1994,GrunertTeschl2009}. According to the local phase structure, the relevant model may be expressed in terms of parabolic-cylinder functions or Painlev\'e equations \cite{DeiftZhou1995,CharlierLenells2020}.

The standard steepest-descent analysis generally requires the jump data to possess analytic continuations into regions adjacent to the contour. Such a requirement may impose more smoothness than is available for the scattering data generated by low-regularity initial conditions. To address this issue, McLaughlin and Miller developed a $\bar\partial$ steepest-descent approach for RH problems whose jump data are not analytic. Their initial studies concerned orthogonal polynomials on the unit circle with nonanalytic weights, followed by the case of orthogonal polynomials on the real line with varying weights \cite{McLaughlinMiller2006,McLaughlinMiller2008}. In this framework, one constructs an appropriate nonanalytic extension of the jump data and obtains a coupled RH--$\bar\partial$ problem. The RH part carries the principal oscillatory behavior and its local parametrices, whereas the $\bar\partial$ equation measures the nonanalyticity introduced by the extension and is controlled through an associated integral equation. The method has also been adapted to long-time problems for integrable dispersive equations, including the nonlinear Schr\"odinger (NLS) equation, and to soliton-resolution questions for the derivative NLS equation \cite{DiengMcLaughlin2008,JenkinsLiuPerrySulem2018}. It therefore retains the geometric and factorization ideas of the classical method while avoiding the need for full analytic continuation, making it suitable for problems in which the scattering data have limited regularity.

Long-time behavior for the Toda lattice has been studied under a range of decay assumptions and background conditions. In the case of perturbations of the constant background that decay at infinity, Kamvissis analyzed the associated RH problem and described the behavior near the critical propagation rays \cite{Kamvissis1993}. The subsequent works of Kr\"uger and Teschl gave a more detailed steepest-descent analysis in the soliton and similarity regimes, distinguishing the contributions of coherent solitons and dispersive radiation \cite{KrugerTeschlSoliton2009,KrugerTeschl2009}. Other background configurations have also received attention. For step-like data, the literature includes results on soliton asymptotics as well as analyses of shock and rarefaction regimes, in which the two limiting backgrounds produce different spectral structures and corresponding space-time zones \cite{BoutetDeMonvelEgorova2000,EgorovaMichorTeschl2010,KamvissisShock1993,Michor2016,EgorovaMichorTeschlRarefaction2018}. Periodic and finite-gap backgrounds, including their stability under short-range perturbations, have likewise been investigated by RH techniques on hyperelliptic Riemann surfaces \cite{KamvissisTeschl2007,KrugerTeschlPeriodic2009,KamvissisTeschl2012}.

 Taken together, these studies describe a broad range of asymptotic phenomena for the Toda lattice \eqref{1-3}, from soliton propagation and radiation to modulated finite-gap behavior and shock or rarefaction waves. For decaying perturbations of the constant background, however, the regularity required to obtain asymptotics in the similarity and critical regions remains an important issue. In particular, it is of interest to determine whether these descriptions persist when the initial data have fewer finite weighted moments.

\subsection{Main Results}

The present work addresses this regularity question by applying the $\bar\partial$ steepest-descent method to the Toda lattice \eqref{1-3} with the initial data belonging to the weighted space
\begin{equation}
	\ell^{k,1}=\left\{\{a(n,0),b(n,0)\}_{n\in\mathbb Z}:
	\sum_{n\in\mathbb Z}(1+|n|^k)
	\left(\left|a(n,0)-\frac12\right|+|b(n,0)|\right)<\infty\right\},\quad k\in\mathbb{N}_+.
\end{equation}
A principal consequence is that the asymptotic description in the similarity region can be obtained under the $\ell^{3,1}$ assumption, whereas the corresponding result of Kr\"uger and Teschl requires $\ell^{k,1}$ with $k\geq5$ \cite{KrugerTeschl2009}. Under the same weaker hypothesis, we derive Painlev\'e-II asymptotics in neighborhoods of both critical rays $n/t=\pm1$ and account for the discrete spectrum.

We describe the large-time asymptotic behaviors of $a(n,t)$ and $b(n,t)$ separately in the following regions of the $(n,t)$-half plane:
\begin{itemize}
	\item Sector I: $\{(n,t)\,\big|\,\xi<-M_0\}$,
	\item Sector II: $\{(n,t)\,\big|\,|\xi|<M^{-1}_0\}$,
	\item Sector III: $\{(n,t)\,\big|\,\xi>M_0\}$,
\end{itemize}
where $\xi=n/t$ with a positive constant $M_0>1$, see \figref{Fig1}. The boundaries separating these regions contain transition zones. We specify them by:
\begin{itemize}
	\item 1st transition zone: $\{(n,t)\,\big|\,0< |\xi+1|t^{\frac{2}{3}}<C\}$ (between Sectors I and II),
	\item 2nd transition zone: $\{(n,t)\,\big|\,0< |\xi-1|t^{\frac{2}{3}}<C\}$ (between Sectors II and III),
\end{itemize}
where $C>0$ is arbitrary. The main asymptotic statement is given below:

\begin{figure}[!t]
	\centering
	{\scalebox{0.45}[0.45]{\includegraphics{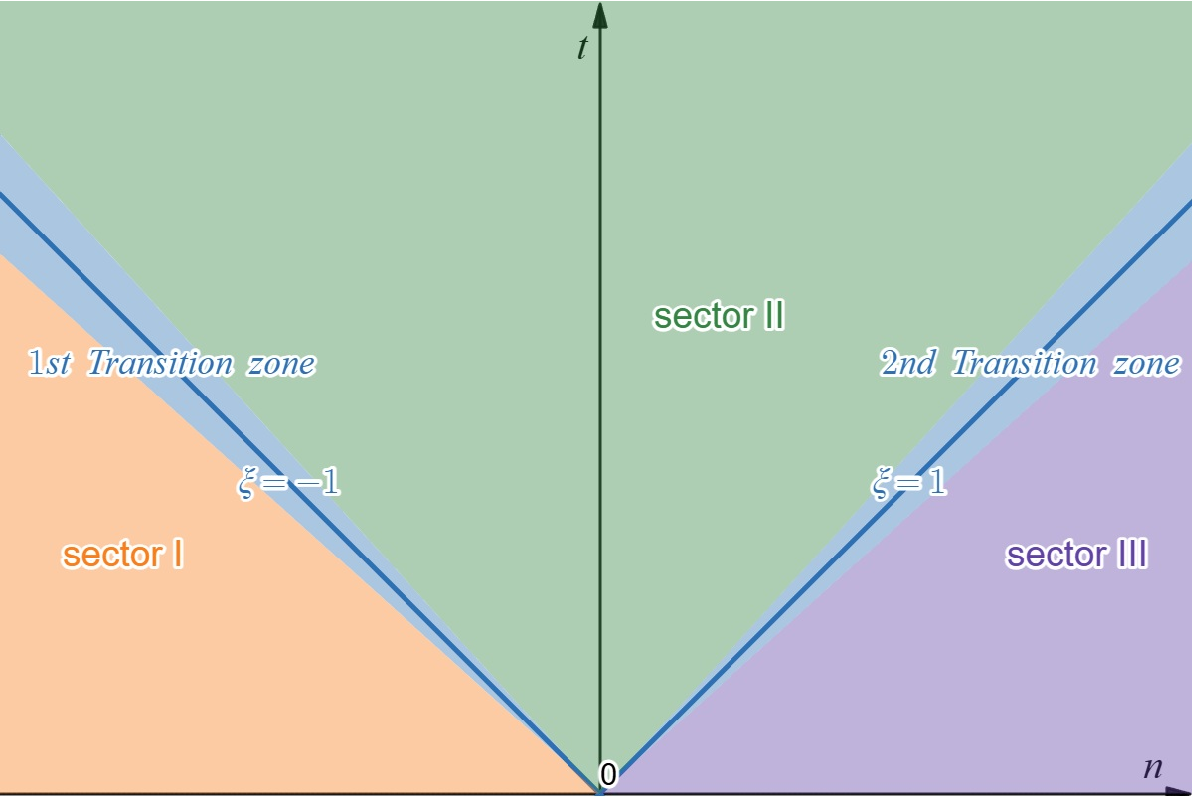}}}\hspace{-0.3in}
	\caption{The different sector of $(n,t)$-half plane.}	
	\label{Fig1}	
\end{figure}

\begin{theorem} \label{Th1}
	The Toda lattice \eqref{1-3} with the initial conditions $\{a(n,0),b(n,0)\}_{n\in\mathbb Z}\in \ell^{3,1}$ is uniquely solved, and the reflection coefficient $R(z)$ defined in \eqref{02.15} belongs to $H^1\!:=\!\{f(z)\in L^2(\mathbb{T})\,|\,\partial_\theta f(e^{i\theta})\in L^2([0,2\pi])\}$. When assuming the scattering coefficient $|R(\pm 1)|<1$, the solution $\{a(n,t), b(n,t)\}$ admits the following long-time asymptotics in the $(n, t)$-half plane as $t\to +\infty$,
	\begin{itemize}
		\item In sector II (Similarity region),
		\begin{equation} \label{1-12}
			\begin{aligned}
				a(n,t)&=a_{sol}(n,t)+t^{-\frac{1}{2}}a_1^E(n,t)+\mathcal{O}(t^{-\frac{3}{4}}),\\
				b(n,t)&=b_{sol}(n,t)+t^{-\frac{1}{2}}b_1^E(n,t)+\mathcal{O}(t^{-\frac{3}{4}}),
			\end{aligned}			
		\end{equation}
		where
			\begin{align}
				a_{sol}(n,t)&=\frac{1}{2}\sqrt{\dfrac{1+\left[M^{(0)}_{12}+M^{(0)}_{22}\right](n+1,t)}
{1+\left[M^{(0)}_{12}+M^{(0)}_{22}\right](n,t)}},\no\\
				a_1^E(n,t)&=\dfrac{\left[(1+M_{22}^{(0)})\sum_{j=1}^{3}E_j\right](n+1,t)}{4\left(1+[M^{(0)}_{12}
+M^{(0)}_{22}](n,t)\right)^{\frac{1}{2}}\left(1+[M^{(0)}_{12}
+M^{(0)}_{22}](n+1,t)\right)^{\frac{1}{2}}} \no\\
				&\qquad-\dfrac{\left(1+[M^{(0)}_{12}+M^{(0)}_{22}](n+1,t)\right)^{\frac{1}{2}}\left[(1+M^{(0)}_{22})
\sum_{j=1}^3E_j\right](n,t)}{4\left(1+[M^{(0)}_{12}+M^{(0)}_{22}](n,t)\right)^{\frac{3}{2}}},\no\\
				b_{sol}(n,t)&=\frac{1}{2}\left(\left[M^{(1)}_{11}+M^{(1)}_{21}\right](n,t)-\left[M^{(1)}_{11}
+M^{(1)}_{21}\right](n+1,t)\right),\no\\
				b_1^E(n,t)&=\frac{1}{2}\bigg(\left[M^{(1)}_{21}\sum_{j=1}^{3}E_j-\left({\rm Re}(z_1)E_{3}+z_1^*E_{2}+z_1E_{1}\right)\right](n,t) \no\\
				&\qquad-\left[M^{(1)}_{21}\sum_{j=1}^{3}E_j-\left({\rm Re}(z_1)E_{3}+z_1^*E_{2}+z_1E_{1}\right)\right](n+1,t)\bigg), \label{1-11}
			\end{align}
		and the definitions of each symbol see \eqref{3-47} \eqref{03.86} with $\delta(z)$ as \eqref{03.3}. The leading term $a_{sol},\,b_{sol}$ are multi-soliton solutions of the Toda lattice, see Section \ref{section3.1}.
		
		\item In 2nd transition zone,
		\begin{equation} \label{1-15}
			\begin{aligned}
				a(n,t)&=a_{sol}(n,t)+t^{-\frac{1}{3}}a_3^E(n,t)+\mathcal{O}(t^{-\frac{1}{2}}),\\
				b(n,t)&=b_{sol}(n,t)+t^{-\frac{1}{3}}b_3^E(n,t)+\mathcal{O}(t^{-\frac{1}{2}}),
			\end{aligned}			
		\end{equation}
		where
			\begin{align}
				a_{sol}(n,t)&=\frac{1}{2}\sqrt{\dfrac{1+\left[M^{(0)}_{12}+M^{(0)}_{22}\right](n+1,t)}{1+\left[M^{(0)}_{12}+M^{(0)}_{22}\right](n,t)}},
\no \\
				a^E_3(n,t)&=\dfrac{\left[(1+M_{22}^{(0)})\left(\hat{E}_{12}\!+\!\hat{E}_{11}\right)\right](n+1,t)}{4\left(1+[M^{(0)}_{12}
+M^{(0)}_{22}](n,t)\right)^{\frac{1}{2}}\left(1+[M^{(0)}_{12}+M^{(0)}_{22}](n+1,t)\right)^{\frac{1}{2}}}\no \\
				&\qquad -\dfrac{\left(1+[M^{(0)}_{12}+M^{(0)}_{22}](n+1,t)\right)^{\frac{1}{2}}\left[(1+M^{(0)}_{22})\left(\hat{E}_{12}\!
+\!\hat{E}_{11}\right)(n,t)\right]}{4\left(1+[M^{(0)}_{12}+M^{(0)}_{22}](n,t)\right)^{\frac{3}{2}}},\no \\
				b_{sol}(n,t)&=\frac{1}{2}\left(\left[M^{(1)}_{11}+M^{(1)}_{21}\right](n,t)-\left[M^{(1)}_{11}+M^{(1)}_{21}\right](n+1,t)\right),\no \\
				b_3^E(n,t)&=\frac{1}{2}\bigg(\left[\hat{E}_{11}\!+\!\hat{E}_{21}\!+\!M_{21}^{(1)}\left(\hat{E}_{11}+\hat{E}_{12}\right)\right](n,t)
-\left[\hat{E}_{11}\!+\!\hat{E}_{21}\!+\!M_{21}^{(1)}\left(\hat{E}_{11}+\hat{E}_{12}\right)\right](n+1,t)\bigg), \label{1-14}
			\end{align}
		and the definition of each symbol (see \eqref{3-47} and \eqref{04.55}) with $\delta(z)$ as \eqref{04.2}.
 
\item In the 1st transition zone, $a(n,t),\, b(n,t)$ have the same forms as \eqref{1-15} with $\delta(z)$ replaced by \eqref{04.58}, $R(-1)$ and $\hat{s}\!=\!2(\xi\!-\!1)t^{2/3}$ replaced by $R(1)$ and $\hat{s}\!=\!-2(1\!+\!\xi)t^{2/3}$, respectively.
		
	\end{itemize}
\end{theorem}

\v \noindent{\bf Proof.} 	
	\eqref{1-12} see \sectionref{section3.5} and \eqref{1-15} see \sectionref{section4.1.4}, \sectionref{section4.2}.
	$\hfill\square$

\begin{remark}
The condition $|R(\pm1)|\!<\!1$ is also used in \cite{Kamvissis1993,KrugerTeschl2009}. At the limiting value $|R(\pm1)|\!=\!1$, the asymptotic picture changes: a collisionless-shock region may appear, and elliptic functions can enter the leading-order description \cite{KrugerTeschl2009}. This regime lies outside the scope of the present paper. For the analogous KdV problem, an outline of the $g$-function approach to this region can be found in \cite{DeiftVenakidesZhou1994}.
\end{remark}

\begin{remark}
The results complement the analyses in \cite{Kamvissis1993,KrugerTeschl2009}. Whereas Kr\"uger and Teschl work with data in $\ell^{k,1}$ for $k\geq5$, and Kamvissis assumes polynomial decay, our Similarity-Region analysis is valid for the weaker class $\ell^{3,1}$. We also obtain the asymptotic descriptions in these two Transition Zones.
\end{remark}
\begin{remark}
In Sectors I and III (Soliton region),
note that $\{\zeta_k\}_{k=1}^N$ are distinct spectra with the $k$-th soliton's velocity as
\begin{equation}
	c_k=-\frac{\zeta_k-\zeta_k^{-1}}{2\ln|\zeta_k|},\quad 1\leq k\leq N.
\end{equation}
Let $\epsilon > 0$ sufficiently small such that the intervals $[c_k - \epsilon,c_k + \epsilon],\,1\leq k \leq N$ ,
are disjoint and lie inside $(-\infty,-1) \cup (1,\infty)$. For our initial data, Theorem 2.1 in \cite{KrugerTeschl2009} can directly gives the following result:

If $|\frac{n}{t}-c_k|<\epsilon$ for some $k$, the solution is asymptotically given by a single soliton
\begin{equation} \label{1-16}
	\begin{aligned}
		&a(n,t)=\frac{1}{2}\sqrt{\dfrac{1-\zeta_k^2+\tilde{\gamma}_k(n,t)}{1-\zeta_k^2+\tilde{\gamma}_k(n+2,t)}}+\mathcal{O}(t^{-3}),\\
		&b(n,t)=\dfrac{\tilde{\gamma}_k(n-1,t)\zeta_k(1-\zeta_k^2)}{2\left((\tilde{\gamma}_k(n-1,t)-1)\zeta_k^2+1\right)}-\dfrac{\tilde{\gamma}_k(n,t)\zeta_k(1-\zeta_k^2)}{2\left((\tilde{\gamma}_k(n,t)-1)\zeta_k^2+1\right)}+\mathcal{O}(t^{-3}),
	\end{aligned}
\end{equation}
where
\begin{equation}
	\begin{aligned}
		&\tilde{\gamma}_k(n,t)=\gamma_k\delta^{2}(c_k)e^{t(\zeta_{k}-\zeta_{k}^{-1})}\zeta_k^{2n}
	\end{aligned}
\end{equation}
with $\gamma_k$ defined in \eqref{2-6b} and $\delta(z)$ defined as \eqref{5.1}.
If $|\frac{n}{t}-c_k|\geq\epsilon$, for any $k$, one has
\begin{equation} \label{1-018}
	\begin{aligned}
		a(n,t)&=a_{sol}(n,t)+\mathcal{O}(t^{-3}),\\
		b(n,t)&=b_{sol}(n,t)+\mathcal{O}(t^{-3}),
	\end{aligned}			
\end{equation}
where
\begin{equation}
	\begin{aligned}
		a_{sol}(n,t)&=\frac{1}{2}\sqrt{\dfrac{1+\left[M^{(0)}_{12}+M^{(0)}_{22}\right](n+1,t)}{1+\left[M^{(0)}_{12}+M^{(0)}_{22}\right](n,t)}},\\
		b_{sol}(n,t)&=\frac{1}{2}\left(\left[M^{(1)}_{11}+M^{(1)}_{21}\right](n,t)-\left[M^{(1)}_{11}+M^{(1)}_{21}\right](n+1,t)\right),
	\end{aligned}
\end{equation}
and the definitions of each symbol see \eqref{3-47} with $\delta(z)$ defined as
\begin{equation} \label{5.1}
	\begin{aligned}
		\delta(z)\!=\!\delta(z,\xi)=\begin{cases}
			\prod\limits_{\zeta_{k}\in\mathcal{Z}_+}\left(|\zeta_k|^{-1}\dfrac{z-\zeta_{k}}{z-\zeta_{k}^{-1}}\right),&\text{in Sector I},\\[1.5em]
			\prod\limits_{\zeta_k\in\mathcal{Z_+}}\biggl(|\zeta_k|^{-1}\dfrac{z-\zeta_k}{z-\zeta_k^{-1}}\biggr)\exp\bigg[\frac{-1}{4\pi i}\int_{\mathbb{T}}\ln(1-|R(s)|^2)\dfrac{s+z}{s-z}\dfrac{ds}{s}\bigg],& \text{in Sector III}.
		\end{cases}
	\end{aligned}
\end{equation}
\end{remark}

\subsection{Strategy of the Proof}

We begin in Section~\ref{section2} by developing the direct
scattering transform for the Jacobi operator associated with the
Toda lattice. Under the $\ell^{3,1}$ assumption, the reflection
coefficient belongs to $H^1$, and the scattering data
determine a vector RH problem. To deform its contour, we factor the
jump matrix according to the sign of the real part of phase function and
extend the resulting factors nonanalytically off the unit circle.
The transformed problem has jumps on the deformed contour and a
$\bar\partial$ equation in the regions of extension.

In the similarity region, the phase has two distinct stationary
points on the unit circle. After scalar conjugation, the pole
conditions associated with the discrete spectrum are incorporated
into the outer model $M^{out}$. Its relation to the $N$-soliton
solution is described by the construction in Appendix~\ref{C}.
Near each stationary point, the phase is quadratic to leading order,
and the local model $M^{in}$ is constructed from the parabolic-cylinder
RH problem in Appendix~\ref{A}.

Matching the local and outer models gives a small-norm RH problem
for the error matrix $E$. The nonanalytic extensions give rise to
a pure $\bar\partial$ problem for $m^D$, which is estimated through
an area integral equation. In the reconstruction at $z=0$, the outer
model determines the leading term, the expansion of $E$ gives the
$t^{-1/2}$ radiation correction, and $m^D$ contributes to the
$O(t^{-3/4})$ remainder. These estimates yield the similarity-region
asymptotics in Section~\ref{section3}.

The local construction changes in the transition zones studied in
Section~\ref{section4}. As $\xi$ approaches either critical value
$\pm1$, the two stationary points coalesce at the corresponding
spectral endpoint. The cubic term of the phase and the linear
perturbation due to the displacement from the critical ray balance
when $(\xi\mp1)t^{2/3}$ is of order one near $\xi\!=\!\pm1$,
respectively. This balance leads to the Painlev\'e~II RH model
described in Appendix~\ref{B}, whose expansion yields the
$t^{-1/3}$ correction in the transition asymptotics.

The analysis in both the similarity region and the transition zones uses the same notation for the initial data, the scattering quantities, and the phase function. For ease of reference, we collect these conventions below, together with the notation for the contours used in the deformation:
\begin{itemize}
	\item The initial value $\{a_n,b_n\}_{n=-\infty}^{+\infty}:=\{a(n,0),b(n,0)\}_{n=-\infty}^{+\infty}.$
	
	\item $\ell^{k,1}:=\bigg\{\{a_n,b_n\}_{n=-\infty}^{+\infty}:\mathop{\Sigma}\limits_{n=-\infty}\limits^{+\infty}(1+|n|^k)\Big(|a_n-\frac{1}{2}|+|b_n|\Big)<\infty\bigg\}$, where \begin{equation}
		\begin{aligned}
			&\l\|\{a_n,b_n\r\}_{n=-\infty}^{+\infty}\|_{\ell^{k,1}}=\mathop{\Sigma}\limits_{n=-\infty}\limits^{+\infty}(1+|n|^k)\Big(|a_n-\frac{1}{2}|+|b_n|\Big),
\quad k=1,2,3.
		\end{aligned}
	\end{equation}
	
	\item $H^1:=\{f(z)\in L^2(\mathbb{T})\,|\,\partial_\theta f(e^{i\theta})\in L^2([0,2\pi])\}$, where $\mathbb{T}:=\{z\in\mathbb{C}\,|\, |z|=1\}$ is the unit circle at the origin and the norm is $\|f\|_{H^1}=\|f\|_{L^2(\mathbb{T})}+\|\partial_\theta f\|_{L^2(\mathbb{T})}$.
	
	\item The Pauli matrices:
	\begin{equation}
		\sigma_1=\begin{pmatrix}0&1\\1&0\end{pmatrix},\quad
		\sigma_2=\begin{pmatrix}0&-i\\i&0\end{pmatrix},\quad
		\sigma_3=\begin{pmatrix}1&0\\0&-1\end{pmatrix}.
	\end{equation}

    \item The phase function on $z\in\mathbb{C}$
    \begin{equation}
    	\Phi(z)=z-z^{-1}+2\frac{n}{t}\log z,
    \end{equation}
    and $D^+:=\{z\,|\,{\rm Re}\Phi(z)>0\},\,D^-:=\{z\,|\,{\rm Re}\Phi(z)\leq0\}$.

    \item The (modified) Wronskian
    \begin{equation}
    	W_n(f,g)\!=\!a_n\det\left[\begin{pmatrix}
    		f(n)&g(n)\\
    		f(n+1)&g(n+1)
    	\end{pmatrix}\!\right]=\!a_n[f(n)g(n+1)\!-\!f(n+1)g(n)].
    \end{equation}

    \item The discrete spectrum points
    \begin{equation}
    	\mathcal{Z}:=\{\zeta_k\}_{k=1}^N\subset(-1,0)\cup(0,1),\qquad
    	\mathcal{Z}^{-1}:=\{\zeta_k^{-1}\,|\,\zeta_k\in\mathcal{Z}\},
    \end{equation}
    and $	\mathcal{Z}_-:=\mathcal{Z}\cap D_-,\,   	\mathcal{Z}_+:=\mathcal{Z}\cap D_+$
    with $\mathcal{Z}_-^{-1}:=\{\zeta_k^{-1}\,|\,\zeta_k\in\mathcal{Z}_-\}$ and $\mathcal{Z}_+^{-1}:=\{\zeta_k^{-1}\,|\,\zeta_k\in\mathcal{Z}_+\}$.
    \item $\widehat{AB}$: the arc along the unit circle $\mathbb{T}$ from $A$ to $B$ in the counterclockwise direction.
    \item If $A$ is a set on $\mathbb{C}$, then $A^{-1}:=\{a^{-1}|a\in A\}$ and $\overline{A}$ is the closure of $A$.
    \item $\partial A$: the edge of simply connected domain $A$, taken in the counterclockwise direction.
    \item $U(A,r)$: a neighborhood that contains the segment $A \bigl(1 \pm e^{\pm i\pi/4}(-r,\bar{r})\bigr)$ where $\bar{r}\!=\!-\!\frac{1}{\sqrt{2}}\!+\!\sqrt{\frac{1+\sqrt{2}r-r^2}{2(1-\sqrt{2}r+r^2)}}$, with the endpoints of the segment lying on the boundary.

    \item $A^\dagger$: Hermitian transpose of matrix $A$; $A^*$: the complex conjugate of scalar $A$; $(A)_{ij}$: the element in the $i$-th row and $j$-th column of matrix $A$.

   \item $B(A,r)$: the circle centered at $A$ with radius $r$.

   \item $l(A)$: the length of contour $A$.

   \item $f\lesssim g$: there exists $0<C$ such that $f\leq C g$; $f\asymp g$: there exists $0<C<C'$ such that $Cg\leq f\leq C'g$.
\end{itemize}

\section{Outline of the direct scattering transform} \label{section2}

In this paper, we impose the initial condition $\{a_n,b_n\}_{n=-\infty}^\infty\!\in\! \ell^{3,1}$, under which the solution is globally well-posed \cite{Teschl2000,KrugerTeschl2009,KrugerTeschlSoliton2009}. This section is devoted to a brief overview of the direct scattering procedure for the Lax pair. We shall present the properties of the scattering data and then set up the associated Riemann-Hilbert problem.

\subsection{The Direct Scattering Transform}
Associated with the pair $\{a(n,t),b(n,t)\}_{n\in\mathbb{Z}}$, we consider the Jacobi operator $H(n,t)$ in \eqref{1-4} and
the corresponding spectral problem reads
\begin{equation}
\mathcal{H}(n,t)\psi(z,n,t)=\frac{1}{2}\bigl(z+z^{-1}\bigr)\psi(z,n,t),
\label{02.3}
\end{equation}
then the following proposition holds.

\begin{proposition}
	For the spectral problem \eqref{02.3} with initial condition $\{a_n,b_n\}_{n=-\infty}^{+\infty}\!\in\! \ell^{3,1}$,
	it holds that
	\begin{itemize}
		\item There uniquely exists two Jost solutions $\psi_{\pm}(z,n,t)$ characterized by the asymptotics
		\begin{equation}
			\lim_{n\to \pm \infty} z^{\mp n}\psi_{\pm}(z,n,t)=1.
			\label{02.4}
		\end{equation}

	   \item As $z\to 0$, these Jost solutions have the expansions
	   \begin{equation}
	   	\psi_{\pm}(z,n,t)=\frac{z^{\pm n}}{A^{\pm}(n,t)}\bigl(1+2B^{\pm}(n,t)z+O(z^2)\bigr),
	   	\label{2-3}
	   \end{equation}
	   where
	   \begin{equation} \label{02.6}
	   	\begin{aligned}
	   		A^+(n,t)=\prod_{j=n}^{+\infty} 2a(j,t),
	   		\qquad
	   		B^+(n,t)=-\sum_{j=n+1}^{+\infty} b(j,t),\\
	   		A^-(n,t)=\prod_{j=-\infty}^{n-1} 2a(j,t),
	   		\qquad
	   		B^-(n,t)=-\sum_{j=-\infty}^{n-1} b(j,t).
	   	\end{aligned}
	   \end{equation}

	   \item Setting $\widehat{\psi}_\pm(z,n,t)=A^{\pm}(n,t)z^{\mp n}\psi_{\pm}(z,n,t)$, both $\widehat{\psi}_{\pm}(z)$ are analytic for $|z|<1$ with continuous boundary values for $|z| = 1$ and
	   \begin{equation} \label{02.7}
	   	\widehat{\psi}_\pm(z,n,0)\in H^1,\quad |z|=1.
	   \end{equation}
	\end{itemize}
\end{proposition}

\noindent {\bf Proof.}	Due to $\ell^{3,1}\subset \ell^{1,1}$, \eqref{02.4}-\eqref{02.6} have been proven in \cite{Teschl2000,KrugerTeschl2009,Teschl1999}.
	Then we proof that $\widehat{\psi}_+$ is analytic for $|z|<1$ with continuous boundary values for $|z| =1$ and the proof of $\widehat{\psi}_-$ is similar.
	For $\widehat{\psi}_+(z,n,0)$, it has been proven in \cite{Teschl2000} that
	\begin{equation} \label{02.8}
		\begin{aligned}
			\widehat{\psi}_+(z,n,0)=
1-\sum_{m=n+1}^{+\infty}\dfrac{1-z^{2(m-n)}}{1-z^2}\left[z^2(4a_{m}^2-1)\widehat{\psi}_+(z,m\!+\!1,0)+2zb_m\widehat{\psi}_+(z,m,0)\right]
			=\sum_{j=0}^{+\infty}\widehat{\psi}^{(j)}_+(z,n,0),
		\end{aligned}
	\end{equation}
   where
   \begin{equation} \nonumber
   	\begin{aligned}
   		\widehat{\psi}^{(0)}_+(z,n,0)=1,\quad \widehat{\psi}_+^{(j)}(z,n,0)
   		=
   		-\sum_{m=n+1}^{\infty}
   		\frac{1-z^{2(m-n)}}{1-z^2}
   		\,[z^2(4a_m^2-1)S^++2zb_m]\widehat{\psi}_+^{(j-1)}(z,m,0),
   		\quad j\geq 1.
   	\end{aligned}
   \end{equation}

   Let
   $$\hat{r}_n\!=\!\sum_{m=n+1}^{\infty}(m-n)(|4a^2_{m}-1|+|2b_m|),$$
   it is easy to see $\hat{r}_{n+1}\leq \hat{r}_n$ and
   we aim to prove
   \begin{equation} \nonumber
   	\left|\widehat{\psi}^{(j)}_+(z,n,0)\right|
   	\le
   	\frac{1}{j!}\hat{r}_n^j.
   \end{equation}
  By the above induction hypothesis and
  $$\bigg|\dfrac{1-z^{2(m-n)}}{1-z^2}\bigg|=m-n,\quad z\to \pm 1,$$
  there is
  \begin{equation} \nonumber
  	\begin{aligned}
  		\left|\widehat{\psi}^{(j)}_+(z,n,0)\right|&\leq \sum_{m=n+1}^{+\infty}(m-n)\left(|4a_m^2-1|+|2b_m|\right)\hat{r}_m^{j-1}\\
  		&\le
  		\sum_{i=n}^{\infty}
  		(\hat{r}_i-\hat{r}_{i+1})\hat{r}_{i+1}^{j-1}\\
  		&\le
  		\frac{1}{j}\sum_{i=n}^{\infty}
  		(\hat{r}_i^j-\hat{r}_{i+1}^j)
  		=
  		\frac{1}{j}\hat{r}_n^j.
  	\end{aligned}
  \end{equation}

  Finally, we have
  $$\left|\widehat{\psi}_+(z,n,0)\right|\leq\frac{1}{j}\hat{r}_n^j\lesssim\sum_{j=0}^{+\infty}\frac{1}{j!}\|\{a_n,b_n\}_{n=-\infty}^{+\infty}\|_{\ell^{3,1}}^j=e^{\|\{a_n,b_n\}_{n=-\infty}^{+\infty}\|_{\ell^{3,1}}}<+\infty,\quad |z|\leq 1,$$
  hence $\widehat{\psi}_+$ is analytical for $|z|<1$ with continuous boundary values for $|z| =1$.
  Since
  \begin{equation} \nonumber
  	\begin{aligned}
  		&\left|\sum_{m=n+1}^{+\infty}\left[\dfrac{d}{dz}\bigg(\dfrac{1\!-\!z^{2(m-n)}}{1\!-\!z^2}\bigg)+\dfrac{d^2}{dz^2}\left(\dfrac{1\!-\!z^{2(m-n)}}{1\!-\!z^2}\right)\right]\left(|4a_m^2-1|+|2b_m|\right)\right|\\
  		\leq&\sum_{m=n+1}^{+\infty}\left[(m\!-\!n)(m\!-\!n\!-\!1)\!+\!\dfrac{(m-n)(m\!-\!n\!-\!1)(4(m\!-\!n)\!-\!5)}{3}\right]\left(|4a_m^2-1|+|2b_m|\right)\\ \lesssim&\|\{a_n,b_n\}_{n=-\infty}^{+\infty}\|_{\ell^{3,1}},\quad |z|\leq 1,
  	\end{aligned}
  \end{equation}
  through a discussion similar to the above, it can be verified that
  $$\left|\frac{d}{dz}\widehat{\psi}_\pm(z,n,0)\right|+\left|\frac{d^2}{dz^2}\widehat{\psi}_{\pm}(z,n,0)\right|<\infty,\quad |z|\leq 1.$$
  Therefore $\frac{d}{dz}\widehat{\psi}_\pm,\frac{d^2}{dz^2}\widehat{\psi}_\pm$ are analytical for $|z|<1$ with continuous boundary values for $|z|=1$.
$\hfill\square$

\v Since the Jost solutions $\{\psi_\pm(z,n),\,\psi_{\pm}(z^{-1},n)\}$ are linearly independent, we may set
\begin{equation}
	\psi_-(z,n)=\alpha(z)\psi_+(z^{-1},n)+\beta(z)\psi_+(z,n),\quad |z|=1,
\end{equation}
where
\begin{equation} \label{2-11}
	\begin{aligned}
		&\alpha(z)\!=\!\dfrac{W_n(\psi_{+}(z),\psi_{-}(z))}{W_n(\psi_{+}(z),\psi_{+}(z^{-1}))}, \quad
		\beta(z)\!=\!\dfrac{W_n(\psi_{-}(z),\psi_{+}(z^{-1}))}{W_n(\psi_{+}(z),\psi_{+}(z^{-1}))},
	\end{aligned}
\end{equation}
and from \cite{Teschl2000} we have
\begin{equation} \label{2-9}
	|\alpha(z)|^2=1+|\beta(z)|^2\geq 1.
\end{equation}
Dividing both sides by $\alpha(z)$, we obtain the scattering relation
\begin{equation}
T(z,t)\psi_-(z,n,t)=\psi_+(z^{-1},n,t)+R(z,t)\psi_+(z,n,t),
\qquad |z|=1,
\label{2-5}
\end{equation}
where the transmission coefficient $T(z,t)$ and reflection coefficients $R(z,t)$ are
\begin{equation} \label{02.15}
	T(z)=\frac{1}{\alpha(z)},\quad R(z)=\dfrac{\beta(z)}{\alpha(z)},\quad z\in\mathbb{T}.
\end{equation}
These two coefficients satisfy the following proposition.

\begin{proposition}
	It holds true that:
	\begin{itemize}
		\item $T(z,t)$ admits a meromorphic continuation to $\{|z|<1\}$ with only simple poles at the discrete spectrum points $\mathcal{Z}\!:=\{\zeta_k\}_{k=1}^N\subset(-1,0)\cup(0,1)$.
		
		\item The residues of $T(z,t)$ are given by
		\begin{equation}
			\operatorname*{Res}_{z=\zeta_k}T(z,t)=\dfrac{1}{\partial_z\alpha(\zeta_{k})}
			=
			-\zeta_k\frac{\gamma_{+,k}(t)}{\mu_k(t)}
			=
			-\zeta_k\gamma_{-,k}(t)\mu_k(t),
			\label{2-6a}
		\end{equation}
		where
		\begin{equation}
			\gamma_{\pm,k}(t)^{-1}
			=
			\sum_{n\in\mathbb{Z}}|\psi_{\pm}(\zeta_k,n,t)|^2
			\label{2-6b}
		\end{equation}
		and
		\begin{equation}
			\psi_-(\zeta_k,n,t)=\mu_k(t)\psi_+(\zeta_k,n,t).
			\label{2-6c}
		\end{equation}
		\item There are
		\begin{equation}
			|T(z,t)|^2+|R(z,t)|^2=1,
			\qquad z\in\mathbb{T},
			\label{02.16}
		\end{equation}
	  and
	  \begin{equation}
	  	T(z^{-1})=T^*(z),\quad R(z^{-1})=R^*(z),\quad z\in\mathbb{T}.
	  \end{equation}

     \item 	If we denote the norming constants by $\gamma_k(t)\!=\!\gamma_{+,k}(t)$, then their time dependence is
     \begin{equation}
     	\begin{aligned}
     		&R(z,t)=R(z,0)e^{t(z-z^{-1})},\\
     		&\gamma_k(t)=\gamma_k(0) e^{t(\zeta_k-\zeta_k^{-1})},
     		\qquad k=1,\dots,N.
     	\end{aligned}
     \end{equation}
   	
   	\item For $R(z)$ defined above, there is
   	\begin{equation} \label{02.19}
   		R(z,0)\in H^1.
   	\end{equation}
	\end{itemize}
\end{proposition}

\v \noindent{\bf Proof.} 	We firstly prove the $T(z,t)$ only has simple poles. Since $\psi_\pm$ are Jost solution of \eqref{02.3} which means
	\begin{equation}
		a_n\psi_{\pm}(z,n+1,0)+a_{n-1}\psi_\pm(z,n-1,0)+b_n\psi_\pm(z,n,0)=\frac{1}{2}(z+z^{-1})\psi_\pm(z,n,0),
	\end{equation}
	a direct calculation shows that
	\begin{equation}
		\begin{aligned}			&W_n(\psi_\pm(z^k),\psi_\pm(z^k))=W_{n-1}(\psi_\pm(z^k),\psi_\pm(z^k)),\\ &W_n(\psi_\pm(z^k),\psi_\mp(z^k))=W_{n-1}(\psi_\pm(z^k),\psi_\mp(z^k)),\quad k=\pm 1.
		\end{aligned}
	\end{equation}
    As \eqref{02.4}, there is
    \begin{equation}
    	W_n(\psi_+(z),\psi_+(z^{-1}))=\lim\limits_{n\to+\infty}W_n(\psi_+(z),\psi_+(z^{-1}))=\frac{1}{2}(z^{-1}-z),
    \end{equation}
    which implies that
    \begin{equation} \label{2-22}
    	\begin{aligned}
    		&\alpha(z)=\dfrac{f_\alpha(z)}{z^{-1}-z},\quad \beta(z)=\frac{f_\beta(z)}{z^{-1}-z},\\
    		&f_\alpha(z)=2W_n(\psi_+(z),\psi_-(z)),\quad f_\beta(z)=2W_n(\psi_-(z),\psi_+(z^{-1})).
    	\end{aligned}
    \end{equation}
    By \eqref{2-11},\eqref{2-9} and \eqref{02.15}, we know that $\alpha(z)$ have no zeros on $\mathbb{T}$ and just need to verify that $W_n\left(\psi_{+}(z),\psi_{-}(z)\right)$ only has simple zeros in $|z|<1$. Setting $\lambda(z)\!=\!\frac{1}{2}\left(z\!+\!z^{-1}\right)$ and differentiating both sides of \eqref{02.3}, we obtain
	\begin{equation}
		\begin{aligned}
			\left(H-\lambda\right)\partial_z\psi_{\pm}=(\partial_z\lambda)\psi_{\pm},\quad
			(H-\lambda)\psi_{\pm}=0,
		\end{aligned}
	\end{equation}
   which leads to
   \begin{equation}
   	W_n(\psi_-,\partial_z\psi_+)-W_{n-1}(\psi_-,\partial_z\psi_+)
   	=
   	(\partial_z\lambda)\psi_{-}(n)\psi_+(n).
   \end{equation}
     Summing over $-M\leq n\leq M$ at $z=\zeta_k$, we have
    \begin{equation}
    	W_M(\psi_-,\partial_z\psi_+)-W_{-M-1}(\psi_-,\partial_z\psi_+)
    	=
    	\partial_z\lambda(\zeta_k)\mu_k
    	\sum_{n=-M}^{M}|\psi_+(\zeta_k)|^2.
    \end{equation}
    As $n\to  +\infty$,
    $$ |\psi_{+}(\zeta_{k})|=\mathcal{O}(|\zeta_{k}|^n),\quad |\partial_z\psi_{+}(\zeta_{k})|=\mathcal{O}(n|\zeta_k|^{n-1}),\quad \psi_{-}(\zeta_k)=\mu_k\psi_+(\zeta_k),\quad a_n\to \frac{1}{2},
    $$
    hence it exists constant $C>0$ such that
    \begin{equation}
    	\begin{aligned}
    		|W_M(\psi_-,\partial_z\psi_+)(\zeta_k)|
    		&=
    		|\mu_k|\,|a_M|\,
    		|\psi_+(M)\partial_z\psi_+(M+1)-\psi_+(M+1)\partial_z\psi_+(M)|\\
    		&\le C\bigl(
    		|\psi_+(M)||\partial_z\psi_+(M+1)|+
    		|\psi_+(M+1)||\partial_z\psi_+(M)|
    		\bigr)\\
    		&\le C\bigl(
    		|\zeta_k|^M(M+1)|\zeta_k|^M+
    		|\zeta_k|^{M+1}M|\zeta_k|^{M-1}
    		\bigr)\\
    		&\le C(M+1)|\zeta_k|^{2M}.
    	\end{aligned}
    \end{equation}
   Since $|\zeta_k|<1$, we have
    $$\lim\limits_{n\to +\infty}W_n(\psi_-,\partial_z\psi_+)(\zeta_{k})=0,\quad \lim\limits_{n\to +\infty}W_{-n-1}(\psi_-,\partial_z\psi_+)(\zeta_{k})
    =
    -\partial_z\lambda(\zeta_k)\mu_k
    \sum_{n=-\infty}^{+\infty}|\psi_+(\zeta_k)|^2.$$
    Similarly, based on  $$\partial_z\psi_{-}(\zeta_k,n)=O(|n|\zeta_k^{-n-1}),\quad n\to -\infty,$$
    there is
    $$\lim\limits_{n\to -\infty}W_n(\partial_z\psi_-,\psi_+)(\zeta_k)=0.$$
    Therefore
    \begin{equation}
    	\begin{aligned}
    		\partial_zW_n(\psi_{+},\psi_-)(\zeta_k)&=-\partial_zW_n(\psi_{-},\psi_+)(\zeta_k)\\
    		&=-W_n(\partial_z\psi_{-},\psi_+)(\zeta_k)-W_n(\psi_-,\partial_z\psi_+)(\zeta_k)\\
    		&=-\lim\limits_{n\to -\infty}\left(W_n(\partial_z\psi_{-},\psi_+)(\zeta_k)+W_n(\psi_-,\partial_z\psi_+)(\zeta_k)\right)\\
    		&=-\lim\limits_{n\to +\infty}W_{-n-1}(\psi_-,\partial_z\psi_+)(\zeta_{k})\\
    		&=\partial_z\lambda(\zeta_k)\mu_k
    		\sum_{n=-\infty}^{+\infty}|\psi_+(\zeta_{k})|^2\neq 0,
    	\end{aligned}
    \end{equation}
    which implies that $W_n(\psi_{+},\psi_-)$ only has simple zeros on $\{\zeta_k\}_{k=1}^N$ and \eqref{2-6a}.

	Finally, we prove \eqref{02.19}, the proof of other part refers to \cite{KrugerTeschl2009}.
	Since $\widehat{\psi}_\pm,\frac{d}{dz}\widehat{\psi}_\pm,\frac{d^2}{dz^2}\widehat{\psi}_\pm$ are bounded in $|z|\leq 1$, a direct computation shows that for a fixed integer $n$, the function $f_\alpha,f_\beta,\frac{d}{dz}f_\alpha,\frac{d}{dz}f_\beta,\frac{d^2}{dz^2}f_\alpha,\frac{d^2}{dz^2}f_\beta$ are bounded in $|z|\leq 1$. Moreover, by \eqref{2-9} and \eqref{2-22}, we obtain that $|R(z)|\leq 1$ on the unit circle, and that $\frac{d}{dz}R(z)$ is bounded away from $\pm 1$. On the other hand, since $\alpha(z)\!\neq\! 0$ on the unit circle, \eqref{2-22} also shows that $f_\alpha(z)$ has no zeros on $\mathbb{T}\setminus\{1,-1\}$ and has at most simple zeros at $\pm 1$. If $f_\alpha(1)\!=\!0$, then
	\begin{equation}\nonumber
		\left|\frac{d}{dz}R(1)\right|=\left|\dfrac{\frac{d}{dz}f_\alpha(1)\frac{d^2}{dz^2}f_\beta(1)-\frac{d^2}{dz^2}f_\alpha(1)\frac{d}{dz}f_\beta(1)}{2\left(\frac{d}{dz}f_\alpha(1)\right)^2}\right|<\dfrac{\left|\frac{d}{dz}f_\alpha(1)\frac{d^2}{dz^2}f_\beta(1)\right|+\left|\frac{d^2}{dz^2}f_\alpha(1)\frac{d}{dz}f_\beta(1)\right|}{2\left|\left(\frac{d}{dz}f_\alpha(1)\right)\right|^2}<\infty.
	\end{equation}
	And if $f_\alpha(1)\!\neq\!0$, then
	\begin{equation}\nonumber
		\left|\frac{d}{dz}R(1)\right|=\left|\dfrac{f_\alpha(1)\frac{d}{dz}f_\beta(1)-\frac{d}{dz}f_\alpha(1)f_\beta(1)}{2\left(f_\alpha(1)\right)^2}\right|<\dfrac{\left|f_\alpha(1)\frac{d}{dz}f_\beta(1)\right|+\left|\frac{d}{dz}f_\alpha(1)f_\beta(1)\right|}{\left|2\left(f_\alpha(1)\right)\right|^2}<\infty.
	\end{equation}
	For $z=-1$, a similar discussion shows $\left|\frac{d}{dz}R(-1)\right|<\infty$. Therefore we complete to show $R(z)\in H^1$.
    $\hfill\square$

\v For notational simplicity, we shall write $R(z)$ for $R(z,0)$ and $\gamma_k$ for $\gamma_k(0)$ throughout the remainder of the paper.

\subsection{Vector Riemann-Hilbert Problem}

We now introduce the sectionally meromorphic vector
\begin{equation}
m(z,n,t)=
\begin{cases}
\bigl(T(z)\psi_-(z,n,t)z^n,\ \psi_+(z,n,t)z^{-n}\bigr), & |z|<1, \v\\
\bigl(\psi_+(z^{-1},n,t)z^n,\ T(z^{-1})\psi_-(z^{-1},n,t)z^{-n}\bigr), & |z|>1.
\end{cases}
\label{3-1}
\end{equation}
And then $m(z,n,t)$ solves a vector Riemann-Hilbert problem on the unit circle (oriented counterclockwise).

\begin{RH} \label{RHP1}
	m(z,n,t) is a meromorphic vector function in $\mathbb{C}\setminus\mathbb{T}$ that satisfies
	\begin{itemize}
		\item Jump condition:
		\begin{equation}
		m_+(z)=m_-(z)V(z),\quad	V(z)=
			\begin{pmatrix}
				1-|R(z)|^2 & -R^*(z)e^{-t\Phi(z)} \v\\
				R(z)e^{t\Phi(z)} & 1
			\end{pmatrix}, \qquad z\in \mathbb{T},
			\label{02.24}
		\end{equation}	
		and
		$	\Phi(z)=z-z^{-1}+2\xi\log z.
			\label{3-4}$
		
		\item Residue conditions:
		\begin{equation}
			\operatorname*{Res}_{z=\zeta_k} m(z)
			=
			\lim_{z\to \zeta_k}m(z)
			\begin{pmatrix}
				0&0\\
				-\zeta_k\gamma_ke^{t\Phi(\zeta_k)}&0
			\end{pmatrix},
			\label{3-5a}
		\end{equation}
		\begin{equation}
			\operatorname*{Res}_{z=\zeta_k^{-1}} m(z)
			=
			\lim_{z\to \zeta_k^{-1}}m(z)
			\begin{pmatrix}
				0&\zeta_k^{-1}\gamma_ke^{t\Phi(\zeta_k)}\\
				0&0
			\end{pmatrix}.
			\label{3-5b}
		\end{equation}
	
	 \item Symmetry:
	 \begin{equation}
	 	m(z^{-1})=m(z)\sigma_1,
	 	\qquad
	 	\sigma_1=
	 	\begin{pmatrix}
	 		0&1\\
	 		1&0
	 	\end{pmatrix},
	 	\label{3-6}
	 \end{equation}

    \item Normalization:
    \begin{equation}
    	m(0)=\bigl(m_1\ \ m_2\bigr),
    	\qquad
    	m_1m_2=1,
    	\qquad
    	m_1>0.
    	\label{3-7}
    \end{equation}
	\end{itemize}
\end{RH}
The existence and uniqueness of the solution to such a RHP have already been discussed in \cite{KrugerTeschlSoliton2009,KrugerTeschl2009}.
And the behavior of $m(z,n,t)$ near $z=0$ is
\begin{equation}
m(z,n,t)=
\Bigl(
A(n,t)\bigl(1-2B(n-1,t)z\bigr),\
A(n,t)^{-1}\bigl(1+2B(n,t)z\bigr)
\Bigr)
+\mathcal{O}(z^2),
\label{4-1}
\end{equation}
where
\begin{equation}
A(n,t)=A^+(n,t),
\qquad
B(n,t)=B^+(n,t).
\label{4-2}
\end{equation}
Hence the Toda coefficients can be recovered from the RH solution by
\begin{equation} \label{4-3a}
a(n,t)=\frac{1}{2}\frac{A(n,t)}{A(n+1,t)},\qquad
b(n,t)=B(n,t)-B(n-1,t).
\end{equation}
Therefore, once the vector Riemann-Hilbert problem is solved, the solution of the Toda lattice is recovered directly from the expansion coefficients of $m(z,n,t)$ at the origin.

\begin{figure}[!t]
	\centering
	{\scalebox{0.75}[0.75]{\includegraphics{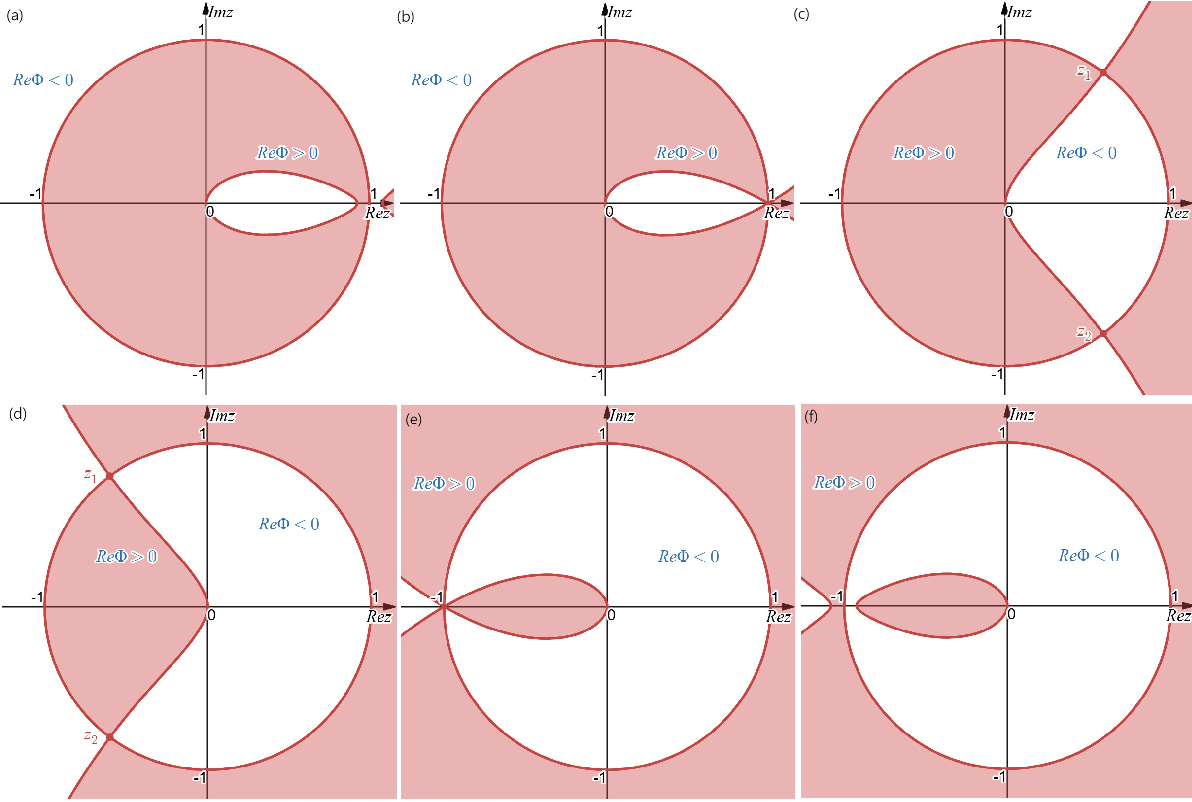}}}
	\caption{The signature table of ${\rm Re}\Phi(z)$ with different $\xi=t/n$: (a) $\xi<-1$; (b) $\xi=-1$; (c) (d) $-1<\xi<1$; (e) $\xi=1$; (f) $\xi>1$.}	
	\label{Fig2}	
\end{figure}

In what follows, we will investigate the asymptotic behavior of solutions to the Toda equation based on this initial Riemann-Hilbert problem. The key step is to decompose the jump matrix in such a way that each factor decays rapidly to the identity matrix as $t\to +\infty$. This requires knowledge of the sign table of the real part of phase function $\Phi$ when $\xi$ is in the different sectors, as illustrated in \figref{Fig2}, where the white regions correspond to $D_-:=\{z\,|\,{\rm Re}\Phi(z)\leq0\}$ and the red regions to $D_+:=\{z\,|\,{\rm Re}\Phi(z)>0\}$.

\section{Soliton Resolution in Sector II} \label{section3}

In this section, we study the case of $(n,t)$ in Sector II. For this case, we derive
that there are two first-order stationary phase points
\begin{equation} \label{02.37}
	z_k=-\xi-i(-1)^{k}\left|\sqrt{1-\xi^2}\right|,\quad k=1,2,
\end{equation}
on the unit circle $\mathbb{T}$. Therefore we obtain that
\begin{equation}
	\Phi(z)=(-1)^{j-1}\Phi_0+\frac{\Phi''(z_j)}{2}(z-z_j)^2+\mathcal{O}\left((z-z_j)^3\right),\quad j=1,2.
\end{equation}
Here we set
\begin{equation}
	z_1 = e^{i \theta_0},\quad z_2=e^{-i\theta_0}, \quad \theta_0\in(0,\pi),
\end{equation}
respectively $\cos\theta_0 = -n/t=-\xi$, which implies
\[
\Phi_0 = 2i(\sin\theta_0 - \theta_0 \cos\theta_0),\qquad
\Phi''(z_j) = 2 ie^{-2i(-1)^{j-1}\theta_0} \sin(-1)^{j-1}\theta_0,\quad j=1,2.
\]

By the following factorization of the jump matrix \eqref{02.24}
\begin{equation}
	V(z)
	\!=\!\begin{cases}
		\begin{pmatrix}
			1&-R^*e^{-t\Phi}\\
			0&1
		\end{pmatrix}
		\begin{pmatrix}
			1&0\\
			Re^{t\Phi}&1
		\end{pmatrix},\quad &z\in\mathbb{T}\setminus\widehat{z_1z_2},\\[1.5em]
		\begin{pmatrix}
			1&0\\
			\dfrac{Re^{t\Phi}}{1-|R|^2}&1
		\end{pmatrix}
		\begin{pmatrix}
			1-|R|^2&0\\
			0&\dfrac{1}{1-|R|^2}
		\end{pmatrix}
		\begin{pmatrix}
			1&\dfrac{-R^*e^{-t\Phi}}{1-|R|^2}\\
			0&1
		\end{pmatrix},\quad &z\in \widehat{z_1z_2},
	\end{cases}
\end{equation}
where
$\widehat{z_1z_2}$ denotes the arc along the unit circle $\mathbb{T}$ from $z_1$ to $z_2$ in the counterclockwise direction,
we can observe that the residue condition of $\mathcal{Z_+}$ are diverge to infinity as $t\to +\infty$ from (c)(d) in \figref{Fig2}. To deal with these, we introduce the scalar function admits a jump on unit arc $\widehat{z_1z_2}$
\begin{equation} \label{03.3}
	\delta(z,\xi):=\prod\limits_{\zeta_k\in\mathcal{Z_+}}\biggl(|\zeta_k|^{-1}\dfrac{z-\zeta_k}{z-\zeta_k^{-1}}\biggr)\exp\bigg[\frac{-1}{4\pi i}\int_{\widehat{z_1z_2}}\ln(1-|R(s)|^2)\dfrac{s+z}{s-z}\dfrac{ds}{s}\bigg],\quad \text{in Sector II}.
\end{equation}
We assert that $\delta(z)$ admits properties shown in the following proposition.

\begin{proposition}
	$\delta(z)$ satisfies
	\begin{itemize}
		\item $\delta(z)$ is a meromorphic function for $z\in\mathbb{C}\setminus\widehat{z_1z_2}$, and admits simple poles at $\zeta_k^{-1}\in\mathcal{Z}_+^{-1}$.
		
		\item For $z\in\mathbb{C}\setminus(\widehat{z_1z_2}\cup\mathcal{Z}_-^{-1})$, $\delta(z)$ admits the symmetric property
		\begin{equation}
			\delta(z^{-1})=\delta^{-1}(z)
		\end{equation}
	    and $\delta(0)>0$.
	
	    \item For $z\in\widehat{z_1z_2}$, the boundary values $\delta_\pm$ admit the jump condition
	    \begin{equation}
	    	\delta_-(z)=\delta_+(z)\big(1-|R(z)|^2\big)
	    \end{equation}

       \item Near the stationary phase points $z_j(j=1,2)$, $\delta(z)$ admits the asymptotic properties,
       \begin{equation} \label{03.4}
       	\delta(z)=\prod\limits_{\zeta_k\in\mathcal{Z_+}}\biggl(|\zeta_k|^{-1}\dfrac{z_j-\zeta_k}{z_j-\zeta_k^{-1}}\biggr)
       	\bigg(\dfrac{z-z_2}{z-z_1}\bigg)^{i\nu_j}
       	e^{\alpha_j}
       	+\mathcal{O}(|z-z_j|^{\frac{1}{2}}),
       \end{equation}
       where
       \begin{equation}
       	\begin{aligned}
       		\nu_j&=\dfrac{\ln(1\!-\!|R(z_j)|^2)}{2\pi},\\[0.5em]
       		\alpha_j&=-\dfrac{1}{2\pi i}\int_{\widehat{z_1z_2}}\frac{1}{s-z_j}\ln\bigg(\dfrac{1-|R(s)|^2}{1-|R(z_j)|^2}\bigg)ds+\dfrac{1}{4\pi i}\int_{\widehat{z_1z_2}}\ln(1-|R(s)|^2)\dfrac{ds}{s}.
       	\end{aligned}
       \end{equation}
	\end{itemize}
\end{proposition}

\v \noindent{\bf Proof.}	We just focus on \eqref{03.4}, others can be verify by direct calculation or refer to \cite{BealsDeiftTomei1988}. Setting $g(s)\!=\!\ln(1\!-\!|R(s)|^2)$, there is
	\begin{equation}
		\begin{aligned}
			&\dfrac{1}{4\pi i}\int_{z_1}^{z_2}\ln(1-|R(s)|^2)\dfrac{s+z}{s-z}\dfrac{ds}{s}=\dfrac{1}{4\pi i}\int_{z_1}^{z_2}\ln(1-|R(s)|^2)\bigg(\frac{2}{s-z}-\frac{1}{s}\bigg)ds\\
			&\qquad =\dfrac{1}{2\pi i}\int_{z_1}^{z_2}\dfrac{g(s)-g(z_1)}{s-z}ds-\dfrac{i}{2\pi }g(z_1)\ln\bigg(\dfrac{z-z_2}{z-z_1}\bigg)-\dfrac{1}{4\pi i}\int_{z_1}^{z_2}g(s)\dfrac{ds}{s}
		\end{aligned}
	\end{equation}
   near $z=z_1$. With the conformal mapping: $z\to z',s\to s'$,
   \begin{equation}
   	z=\sqrt{z_1z_2}\frac{\sqrt{z_1}+\sqrt{z_2}z'}{\sqrt{z_2}+\sqrt{z_1}z'},\qquad s=\sqrt{z_1z_2}\frac{\sqrt{z_1}+\sqrt{z_2}s'}{\sqrt{z_2}+\sqrt{z_1}s'},
   \end{equation}
   we obtain that
   \begin{equation}
   	\dfrac{1}{2\pi i}\int_{z_1}^{z_2}\dfrac{g(s)-g(z_1)}{s-z}ds=\frac{\sqrt{z_2}+\sqrt{z_1}z'}{2\pi\ii}\int_{-\infty}^{0}\frac{g(s)-g(z_1)}{(\sqrt{z_2}+\sqrt{z_1}s')(s'-z')}ds'.
   \end{equation}
   Since $R(z)\in H^{1}$, it follows that
   \begin{equation}
   	F(s')=\begin{cases}
   		\dfrac{g(s(s'))-g(z_1)}{\sqrt{z_2}+\sqrt{z_1}s'},&s'\le0,\\[1em]
   		0,&s'>0,
   	\end{cases}
   \end{equation}
   belongs to $H^1(\mathbb{R})$ and $F(s'=0)=0$;
   therefore, we apply Lemma 23.3 of \cite{BealsDeiftTomei1988} on $F(s')\in H^1(\mathbb{R})$, and get that for any $\lambda\in\mathbb{C}\setminus\mathbb{R}$,
   \begin{equation}
   	\bigg|\int_{-\infty}^{+\infty}\frac{F(s')}{(2\pi\ii)(s'-z')}ds'-\int_{-\infty}^{+\infty}\frac{F(s')}{2\pi i s'}ds'\bigg| \lesssim\parallel F\parallel_{H^1}|z'|^{\frac{1}{2}}\sim\mathcal{O}(|z-S_1|^{\frac{1}{2}}).
   \end{equation}
   Hence we get \eqref{03.4} near $z\!=\!z_1$, while the proof for $z\!=\!z_2$ is parallel. $\hfill\square$
\v
Then we transform $m(z)$ into
\begin{equation} \label{03.11}
	m^{(1)}(z)=m(z)\delta(z)^{\sigma_3},
\end{equation}
which satisfies the following Riemann-Hilbert problem:

\begin{RH} \label{RH2} Find a  meromorphic vector function $m^{(1)}(z)$ in $\mathbb{C}\setminus\mathbb{T}$ solves
	\begin{itemize}
		\item Jump condition:
		\begin{equation}
			m^{(1)}_+(z)=m^{(1)}_-(z)V_1(z),
			\qquad z\in \mathbb{T},
		\end{equation}
		with jump matrix
		\begin{equation}
			V_1(z)=\begin{cases}
					\begin{pmatrix}
					1-|R(z)|^2 & -R^*(z)\delta^{-2}(z)e^{-t\Phi(z)}\\[0.5em]
					R(z)\delta^2(z)e^{t\Phi(z)} & 1
				\end{pmatrix},\quad z\in\mathbb{T}\setminus\widehat{z_1z_2},\\[2em]
			    \begin{pmatrix}
			    	1 & -\dfrac{R^*(z)}{1-|R(z)|^2}\delta_+^{-2}(z)e^{-t\Phi(z)}\\[0.5em]
			    	\dfrac{R(z)}{1-|R(z)|^2}\delta_-^2(z)e^{t\Phi(z)} & 1-|R(z)|^2
			    \end{pmatrix},\quad z\in\widehat{z_1z_2}.
			\end{cases}	
		\end{equation}	
		
		\item Residue conditions:
		\begin{equation}
			\begin{aligned}
			&\operatorname*{Res}_{z=\zeta_k} m^{(1)}(z)
			=
			\lim_{z\to \zeta_k}m^{(1)}(z)
			\begin{pmatrix}
				0&0\\[0.5em]
				-\delta^2(\zeta_k)\zeta_k\gamma_ke^{t\Phi(\zeta_k)}&0
			\end{pmatrix},\quad \zeta_k\in\mathcal{Z_-},\\[1em]
	   	&\operatorname*{Res}_{z=\zeta_k} m^{(1)}(z)
	   	=
	   	\lim_{z\to \zeta_k}m^{(1)}(z)
	   	\begin{pmatrix}
	   		0&-\left(\partial_z\delta(\zeta_k)\right)^{-2}\zeta_k^{-1}\gamma_k^{-1}e^{-t\Phi(\zeta_k)}\\[0.5em]
	   		0&0
	   	\end{pmatrix},\quad \zeta_k\in\mathcal{Z_+},\\[1em]
   	    &\operatorname*{Res}_{z=\zeta_k^{-1}} m^{(1)}(z)
   	    =
   	    \lim_{z\to \zeta_k^{-1}}m^{(1)}(z)
   	    \begin{pmatrix}
   	    	0&0\\[0.5em]
   	    	\left(\partial_z\delta^{-1}(\zeta_k^{-1})\right)^{-2}\zeta_k\gamma_k^{-1}e^{-t\Phi(\zeta_k)}&0
   	    \end{pmatrix},\quad \zeta_k\in\mathcal{Z}_+,\\[1em]
			&\operatorname*{Res}_{z=\zeta_k^{-1}} m^{(1)}(z)
			=
			\lim_{z\to \zeta_k^{-1}}m^{(1)}(z)
			\begin{pmatrix}
				0&\delta^{-2}(\zeta_k^{-1})\zeta_k^{-1}\gamma_ke^{t\Phi(\zeta_k)}\\[0.5em]
				0&0
			\end{pmatrix},\quad \zeta_k\in\mathcal{Z}_-.
		\end{aligned}
		\end{equation}
		
		\item Symmetry:
		\begin{equation}
			m^{(1)}(z^{-1})=m^{(1)}(z)\sigma_1.
		\end{equation}
		
		\item Normalization:
		\begin{equation}
			m^{(1)}(0)=\biggl(m_1\delta(0)\ \ \dfrac{m_2}{\delta(0)}\biggr).
		\end{equation}
	\end{itemize}
\end{RH}
The behavior of $m^{(1)}(z,n,t)$ near $z=0$ is
\begin{equation} \label{03.18}
	\begin{aligned}
		&m^{(1)}(z,n,t)=\left(\delta(0)A(n,t),\delta^{-1}(0)A^{-1}(n,t)\right)\\
		&+z\left(\partial_z\delta(0)A(n,t)-2\delta(0)A(n,t)B(n-1,t),-\dfrac{\partial_z\delta(0)}{\delta^2(0)}A^{-1}(n,t)+2\delta^{-1}(0)A^{-1}(n,t)B(n,t)\right)\\
		&+\mathcal{O}(z^2).
	\end{aligned}
\end{equation}

\begin{figure}[!t]
	\centering
	{\scalebox{0.4}[0.4]{\includegraphics{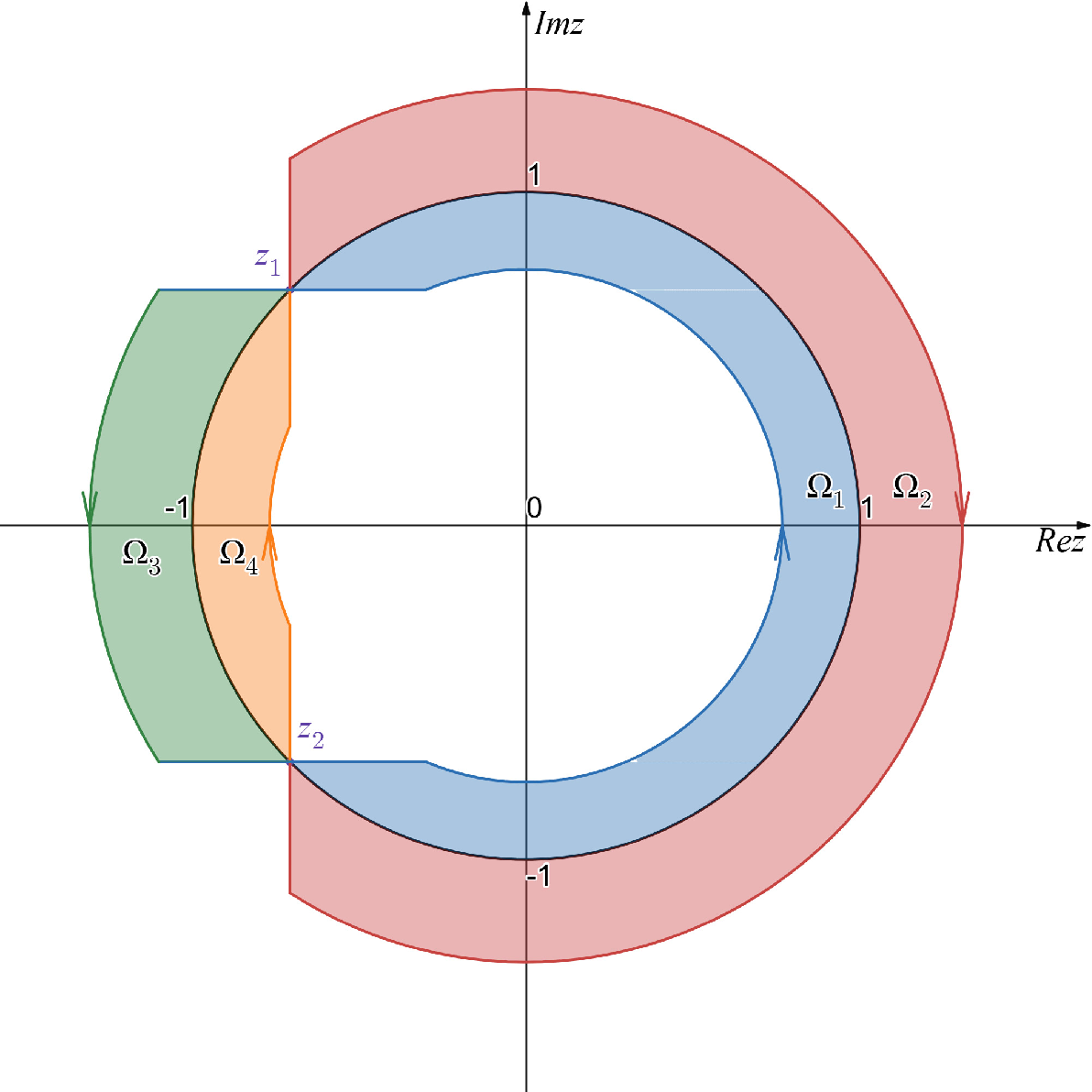}}}\hspace{-0.3in}
	\caption{The jump contour $\Sigma\!=\!\cup_{j=1}^{4}\Sigma_j$ and $\Omega_j(j\!=\!1,2,3,4)$ where $\Sigma_j\!=\!\partial\Omega_j\cap D_-(j=1,3)$ and $\Sigma_j\!=\!\partial\Omega_j\cap D_+(j=2,4)$.}	
	\label{Fig3}	
\end{figure}

Next, we will open the jump contour and obtain a tractable $\overline{\partial}$-RH problem.
First, we confirm the revised contour.
For $\epsilon_0>0$, if
\begin{equation}\nonumber			\begin{aligned}
		&z_1(1-e^{\frac{i\pi}{4}}\epsilon_0)=\rho_1e^{i\theta_1}\neq 0,\quad z_1(1-e^{\frac{-i\pi}{4}}\epsilon_0)=\rho_1e^{i\theta_2}\neq 0,
	\end{aligned}
\end{equation}
then for $\bar{\epsilon}_0=-\frac{1}{\sqrt{2}}+\sqrt{\frac{1+\sqrt{2}\epsilon_0-\epsilon_0^2}{2(1-\sqrt{2}\epsilon_0+\epsilon_0^2)}}$, there is
$$|z_1(1+e^{\frac{i\pi}{4}}\bar{\epsilon}_0)|=|z_1(1+e^{\frac{-i\pi}{4}}\bar{\epsilon}_0)|=1/\rho_1.$$
Setting
$$z_1(1+e^{\frac{i\pi}{4}}\bar{\epsilon}_0)=\rho_1^{-1}e^{i\theta_3},\quad z_1(1+e^{\frac{-i\pi}{4}}\bar{\epsilon}_0)=\rho_1^{-1}e^{i\theta_4},$$
we chose the contour as
\begin{equation}
	\Sigma=z_1 \bigl(1 + e^{\pm i\pi/4}(-\epsilon_0, \bar{\epsilon}_0\bigr)\cup\{z^{-1}\,|\,z\in z_1 \bigl(1 + e^{\pm i\pi/4}(-\epsilon_0, \bar{\epsilon}_0)\bigr)\}\cup\Sigma_{re},
\end{equation}
where
$\Sigma_{re}=\{z=\rho_1e^{i\theta}\,|\,\theta\in[-\theta_4,\theta_1]\}
\cup\{z=\rho_1e^{i\theta}\,|\,\theta\in[\theta_2,2\pi-\theta_3]\},\,
\cup\{z=\rho_1^{-1}e^{i\theta}\,|\,\theta\in[\theta_2,2\pi-\theta_3]\}\cup\{z=\rho^{-1}_1e^{i\theta}\,|\,\theta\in[-\theta_4,\theta_1]\}$
and the orientation of the contour is shown in \figref{Fig3}. When $\epsilon_0$ is small enough, the following conditions hold.
\begin{condition} For small enough $\epsilon_0>0$, it holds that
	\begin{itemize}
   \item The contour $\Sigma$ satisfies the symmetry
   $\Sigma=\Sigma^{-1}.$

   \item Together with the unit circle $\mathbb{T}$, $\Sigma$ partitions the complex plane into six sections,
   denoted $\Omega_1, \ldots, \Omega_4$ (and two additional regions) and $\bigcup_{k=1}^4 \Omega_k$ avoids the discrete spectrum.

   \item
   Based on our chose of $\Sigma$, for $z\in z_1 \bigl(1 + e^{\pm i\pi/4}(-\epsilon_0, \bar{\epsilon}_0\bigr)$, we can find
   $$|z-z_1|\asymp |z^{-1}-z_2|\asymp (|z|-1).$$
   Hence there exist $c_{\epsilon_0}>0$ corresponding to $\epsilon_0$ such that
   \begin{equation} \label{3-23}
   	\begin{cases}
   		{\rm Re}\Phi(z)\leq -c_{\epsilon_0}(|z|-1)^2,\quad &z\in z_1(1+e^{\frac{i\pi}{4}}(-\epsilon_0,\bar{\epsilon}_0))\cup\{z^{-1}|z\in z_1(1+e^{\frac{-i\pi}{4}}(-\epsilon_0,\bar{\epsilon}_0))\},\\[0.5em]
   		{\rm Re}\Phi(z)\geq c_{\epsilon_0}(|z|-1)^2,\quad &z\in z_1(1+e^{\frac{-i\pi}{4}}(-\epsilon_0,\bar{\epsilon}_0))\cup\{z^{-1}|z\in z_1(1+e^{\frac{i\pi}{4}}(-\epsilon_0,\bar{\epsilon}_0))\}.
   	\end{cases}
   \end{equation}
	\end{itemize}
\end{condition}

We introduce the following transform
\begin{align}\label{e4.25}
	m^{(2)}(z)=m^{(1)}(z)\mathcal{R}(z),\quad \mathcal{R}(z)=\begin{cases}
		\left(\begin{matrix}
			1&0\\
			-R_1(z)\delta^2(z)e^{t\Phi(z)}&1
		\end{matrix}\right)&z\in\Omega_1,\\[1.5em]
		\left(\begin{matrix}
			1&-R_2(z)\delta^{-2}(z)e^{-t\Phi(z)}\\
			0&1
		\end{matrix}\right)&z\in\Omega_2,\\[1.5em]
		\left(\begin{matrix}
			1&0\\
			R_3(z)\delta^2(z)e^{t\Phi(z)}&1
		\end{matrix}\right)&z\in\Omega_3,\\[1.5em]
		\left(\begin{matrix}
			1&R_4(z)\delta^{-2}(z)e^{-t\Phi(z)}\\
			0&1
		\end{matrix}\right)&z\in\Omega_4,\\[1.5em]
		I&otherwise.
	\end{cases}
\end{align}
where $R_j(j=1,2,3,4)$ are continuous functions on $\mathbb{C}\setminus\{0\}$
\begin{equation} \label{03.20}
	\begin{aligned}
		&R_1(z)=R(z/|z|),\quad &R_2(z)=R_1(z^{-1}),\\
		&R_3(z)=\bigg(\dfrac{R}{1-|R|^2}\bigg)(z/|z|),\quad &R_4(z)=R_3(z^{-1}).
	\end{aligned}
\end{equation}
And it come to the the following  $\overline{\partial}$-$RH$ problem:
\begin{dRH} \label{dRH1}
	$m^{(2)}(z)$ is a continuous vector function in $\mathbb{C}\setminus\{\Sigma\cup\mathcal{Z}\cup\overline{\mathcal{Z}^{-1}}\}$ that solves
	\begin{itemize}
		\item Jump condition:
		\begin{align}\label{e4.21}
			m^{(2)}_+(z)=m^{(2)}_-(z)V_2(z),\quad V_2(z)=\begin{cases}
				\left(\begin{matrix}
					1&0\\
					R_1(z)\delta^2(z)e^{t\Phi(z)}&1
				\end{matrix}\right),&z\in\Sigma_1=\partial\Omega_1\cap D_-,\\[1.5em]
				\left(\begin{matrix}
					1&R_2(z)\delta^{-2}(z)e^{-t\Phi(z)}\\0&1
				\end{matrix}\right),&z\in\Sigma_2=\partial\Omega_2\cap D_+,\\[1.5em]
				\left(\begin{matrix}
					1&0\\
					R_3(z)\delta^2(z)e^{t\Phi(z)}&1
				\end{matrix}\right),&z\in\Sigma_3=\partial\Omega_3\cap D_-,\\[1.5em]
				\left(\begin{matrix}
					1&R_4(z)\delta^{-2}(z)e^{-t\Phi(z)}\\0&1
				\end{matrix}\right),&z\in\Sigma_4=\partial\Omega_4\cap D_+.
			\end{cases}
		\end{align}
		\item Residue condition: It is the same as that of RHP \ref{RH2} with $m^{(1)}(z)$ replaced by $m^{(2)}(z)$.
		\item $\bar{\partial}$ condition:
		 \begin{equation} \label{03.22}
		 \bar\partial m^{(2)}(z)=m^{(2)}(z)\bar\partial\mathcal{R}(z).
		 \end{equation}
	
	 \item Symmetry:
	 \begin{equation}
	 	m^{(2)}(z^{-1})=m^{(2)}(z)\sigma_1.
	 \end{equation}
	
	 \item Normalization:
	 \begin{equation}
	 	m^{(2)}(0)=m^{(1)}(0).
	 \end{equation}
		\end{itemize}
\end{dRH}
The factors of $\bar{\partial}\mathcal{R}$ satisfies the following estimation:
\begin{proposition}
	For $R_j$ defined above, we have
	\begin{equation}
		\overline{\partial}R_j\in L^1(\{|z|=C>0\}).
	\end{equation}
\end{proposition}

\v\noindent {\bf Proof.}
	If rewrite $z\in\mathbb{C}$ in the polar coordinates: $z=\rho e^{i\theta}$, $R_j(\rho e^{i\theta})$ remain constant for fixed $\theta$.
	Utilizing the formula $\bar\partial=e^{i\theta}(\partial_\rho+\ii\rho^{-1}\partial_\theta)/2$, we calculate
	\begin{equation}\label{03.23}
		\begin{aligned}
			\bar\partial R_1(z)&=\dfrac{i}{2}\rho^{-1}e^{i\theta}\partial_\theta R(e^{i\theta}),\\[0.5em]
			\bar\partial R_3(z)
			&=\frac{i}{2}\rho^{-1}e^{i\theta}
			\frac{\partial_\theta R(e^{i\theta})+R^2(e^{i\theta})\,
				\left(\partial_\theta R(e^{i\theta})\right)^*}
			{\bigl(1-|R(e^{i\theta})|^2\bigr)^2}.
		\end{aligned}
	\end{equation}
	Hence we have
	\begin{equation}
		\|\bar\partial R_j\|_{L^1(\{|z|=C>0\})}\lesssim \|R\|_{H^1},
	\end{equation}
    from the relationship \eqref{03.20}.  $\hfill\square$

\v In the following section, we will decompose the solution of the $\bar{\partial}\!-\!RH$ problem as
\begin{equation} \label{03.029}
	\dfrac{m^{(2)}(z)}{\big(m^{(2)}(0)\big)_{11}}=m^D(z)E(z)M^{out}(z)M^{in}(z)
\end{equation}
where each part remain to be defined as
\begin{itemize}
	\item The local model $M^{in}(z)$ handles the local approximation near the saddle point and incorporates the jump condition in its vicinity.
	\item The outer model $M^{out}(z)$	accounts for the poles in $\mathcal{Z}\cup\mathcal{Z}^{-1}$ which leads to the leading term in asymptotic result.
	\item $E(z)$ deals with the analytical part of error term, that is $\bar{\partial}E(z)=0$.
	\item $m^D(z)$ satisfies a pure $\bar{\partial}$-problem which have the same $\bar{\partial}$ condition as \eqref{03.22} about the error term.
\end{itemize}

\subsection{The Outer Model $M^{out}(z)$ and Soliton} \label{section3.1}
In this section, we mainly deal with the poles away from the jump contour and obtain an outer model, which will lead to the leading-order term in the long-time asymptotic estimate. The following matrix Riemann-Hilbert problem will be considered.

\begin{RH} \label{RH3}
	$M^{out}(z,n,t)$ is an invertible meromorphic matrix function   with poles $\mathcal{Z}\cup\mathcal{Z}^{-1}$ that solves
	\begin{itemize}
		\item Residue condition: It is the same as that of RHP \ref{RH2} with $m^{(1)}(z)$ replaced by $M^{out}(z)$.
	
		\item Symmetry:
		\begin{equation} \label{03.29}
			M^{out}(z^{-1})=\sigma_1 M^{out}(z)\sigma_1.
		\end{equation}
		
		\item Normalization:
		\begin{equation}  \label{03.30}
		    M^{out}(0)\begin{pmatrix}
		    	1\\0
		    \end{pmatrix}=\begin{pmatrix}
		    1\\0
	    \end{pmatrix}.
		\end{equation}
	\end{itemize}
\end{RH}
Setting $\mathcal{Z_-}\!=\!\{\zeta_i\}_{i=1}^{p}$ and $\mathcal{Z_+}\!=\!\{\zeta_{p+j}\}_{j=1}^{q}$,
\eqref{03.29} leads to that
\begin{equation} \label{03.31}
	\begin{aligned}
		M^{out}(z,n,t)
		={}&
		\begin{pmatrix}
			D_0-\displaystyle\sum_{i=1}^{p}\zeta_iu_i(n,t)
			-\displaystyle\sum_{j=1}^{q}\zeta_{p+j}^{-1}u_{p+j}(n,t)
			&C_0\\[1em]
			C_0-\displaystyle\sum_{i=1}^{p}\zeta_iv_i(n,t)
			-\displaystyle\sum_{j=1}^{q}\zeta_{p+j}^{-1}v_{p+j}(n,t)
			&D_0
		\end{pmatrix}
		\\
		&-\sum_{i=1}^{p}\frac{\zeta_i^2}{z-\zeta_i}
		\begin{pmatrix}u_i(n,t)&0\\v_i(n,t)&0\end{pmatrix}
		+\sum_{j=1}^{q}\frac{1}{z-\zeta_{p+j}}
		\begin{pmatrix}0&v_{p+j}(n,t)\\0&u_{p+j}(n,t)\end{pmatrix}
		\\
		&-\sum_{j=1}^{q}\frac{\zeta_{p+j}^{-2}}{z-\zeta_{p+j}^{-1}}
		\begin{pmatrix}u_{p+j}(n,t)&0\\v_{p+j}(n,t)&0\end{pmatrix}
		+\sum_{i=1}^{p}\frac{1}{z-\zeta_i^{-1}}
		\begin{pmatrix}0&v_i(n,t)\\0&u_i(n,t)\end{pmatrix}.
	\end{aligned}
\end{equation}
Substituting \eqref{03.31} into the residue condition, we have
\begin{equation}
	\begin{cases}
		\vec{u}(n,t)+\mathbf{L}\vec{v}(n,t)=C_0\vec{g}(n,t),\\[0.5em]
		\vec{v}(n,t)+\mathbf{L}\vec{u}(n,t)=D_0\vec{g}(n,t),
	\end{cases}
\end{equation}
where
\begin{equation} \label{3-35}
	\begin{aligned}
	&\vec{u}(n,t)\!=\!
	\begin{pmatrix}
		u_i(n,t)\\
		\vdots\\
		u_p(n,t)\\
		u_{p+1}(n,t)\\
		\vdots\\
		u_{p+q}{\eta_q}(n,t)
	\end{pmatrix},
	\quad
	\vec{v}(n,t)\!=\!
	\begin{pmatrix}
		v_1(n,t)\\
		\vdots\\
		v_p(n,t)\\
		v_{p+1}(n,t)\\
		\vdots\\
		v_{p+1}(n,t)
	\end{pmatrix},\quad
   \vec{g}(n,t)=
   \begin{pmatrix}
   	g_1(n,t)\\
   	\vdots\\
   	g_p(n,t)\\
   	g_{p+1}(n,t)\\
   	\vdots\\
   	g_{p+q}(n,t)
   \end{pmatrix},\\[0.5em]
   &g_i(n,t)=\delta^{-2}(\zeta_i^{-1})\zeta_i^{-1}\gamma_ie^{t\Phi(\zeta_i)},\quad \zeta_i\in\mathcal{Z_-},\quad i=1,\dots,p,\\[0.5em]
   &g_{p+j}(n,t)=-\left(\partial_z\delta(\zeta_{p+j})\right)^{-2}\zeta_{p+j}^{-1}\gamma_{p+j}^{-1}e^{-t\Phi(\zeta_{p+j})},\quad j=1,\dots,q.
   \end{aligned}
\end{equation}
and $L\in\mathbb{C}^{p+q}\times\mathbb{C}^{p+q}$ with block representation
\begin{equation}
	\mathbf{L}=
	\begin{pmatrix}
		\mathbf{L_1}&\mathbf{L_2}\\
		\mathbf{L_3}&\mathbf{L_4}
	\end{pmatrix}
\end{equation}
where $$\mathbf{L_1}\in\mathbb C^{p\times p},
\quad
\mathbf{L_2}\in\mathbb C^{p\times q},
\quad
\mathbf{L_3}\in\mathbb C^{q\times p},
\quad
\mathbf{L_4}\in\mathbb C^{q\times q}.$$
Direct calculation show that
\begin{equation} \label{3-37}
	\begin{aligned}
		&(\mathbf{L_1})_{ij}
		=-
		\frac{g_i}{\zeta_i-\zeta_j^{-1}},
		\qquad
		1\le i,j\le p,\\
		&(\mathbf{L_2})_{ij}
		=
		-\frac{g_i}{\zeta_i-\zeta_{p+j}},
		\qquad
		1\le i\le p,
		\quad
		1\le j\le q,\\
		&(\mathbf{L_3})_{ij}=-
		\frac{g_{p+i}}{\zeta^{-1}_{p+i}-\zeta^{-1}_j},
		\qquad
		1\le i\le q,
		\quad
		1\le j\le p,\\
		&(\mathbf{L_4})_{ij}=-
		\frac{g_{p+i}}{\zeta^{-1}_{p+i}-\zeta_{p+j}},
		\qquad
		1\le i,j\le q.
	\end{aligned}
\end{equation}
In sector II, there is
$$\left|\frac{n}{t}\right|<M_0^{-1}<1<|c_k|,\quad 1\leq k\leq N,$$
where
$$c_k=-\frac{\zeta_k-\zeta_k^{-1}}{2\ln|\zeta_k|}$$ is the k-th soliton's velocity determined by ${\rm Re}(\Phi(\zeta_{k}))\!=\!0$.
Hence the element in $\mathbf{L}$ vanish as $t\to+\infty$, then $I\pm \mathbf{L}$ is invertible for enough large $t$. Therefore we have
\begin{equation}
	\begin{aligned}
		\vec{u}&=
		\frac12
		\left[
		(C_0+D_0)(I+\mathbf{L})^{-1}\vec{g}
		+
		(C_0-D_0)(I-\mathbf{L})^{-1}\vec{g}\right],\\[0.5em]
		\vec{v}&=
		\frac12
		\left[
		(C_0+D_0)(I+\mathbf{L})^{-1}\vec{g}
		-
		(C_0-D_0)(I-\mathbf{L})^{-1}\vec{g}\right].
	\end{aligned}
\end{equation}
Consider the normalization \eqref{03.30}, there is $C_0=0,\,D_0=1$, then
\begin{equation}
	\begin{aligned}
		\vec{u}&=
		\frac12
		\left[
		(I+\mathbf{L})^{-1}
		-
		(I-\mathbf{L})^{-1}\right]\vec{g},\\[0.5em]
		\vec{v}&=
		\frac12
		\left[
		(I+\mathbf{L})^{-1}
		+
		(I-\mathbf{L})^{-1}\right]\vec{g}.
	\end{aligned}
\end{equation}
Reformulating the residue condition as a jump on a small contour around the pole yields $\det M^{out}\!=\!\text{const}$. As $t$ is large enough,
\begin{equation}
	\det M^{out}(z)=\det\begin{pmatrix}
		1-
		\displaystyle\sum_{i=1}^{p}\xi_iu_i
		-
		\displaystyle\sum_{j=1}^{q}\zeta_{p+j}^{-1}u_{p+j}
		&
		0
		\\[1em]
		-\displaystyle\sum_{i=1}^{p}\xi_iv_i
		-
		\displaystyle\sum_{j=1}^{q}\zeta_{p+j}^{-1}v_{p+j}
		&
		1
	\end{pmatrix}=1-
\displaystyle\sum_{i=1}^{p}\xi_iu_i
-
\displaystyle\sum_{j=1}^{q}\zeta_{p+j}^{-1}u_{p+j}\neq 0.
\end{equation}
Hence $M^{out}(z)$ is invertible in $\mathbb{C}$ and
\begin{equation}
	\begin{aligned}
		\Big(M^{out}\Big)^{-1}(z)=&\dfrac{1}{1-
			\displaystyle\sum_{i=1}^{p}\zeta_iu_i
			-
			\displaystyle\sum_{j=1}^{q}\zeta_{p+j}^{-1}u_{p+j}}\Bigg[
		\begin{pmatrix}
			1
			&
			0
			\\[1em]
			\displaystyle\sum_{i=1}^{p}\zeta_iv_i
			+
			\displaystyle\sum_{j=1}^{q}\zeta_{p+j}^{-1}v_{p+j}
			&
			1-
			\displaystyle\sum_{i=1}^{p}\zeta_iu_i
			-
			\displaystyle\sum_{j=1}^{q}\zeta_{p+j}^{-1}u_{p+j}
		\end{pmatrix}
		\\
		&-
		\sum_{i=1}^{p}
		\frac{\zeta_i^2}{z-\zeta_i}
		\begin{pmatrix}0&0\\ -v_i&u_i\end{pmatrix}
		+
		\sum_{j=1}^{q}
		\frac{1}{z-\zeta_{p+j}}
		\begin{pmatrix}u_{p+j}&-v_{p+j}\\ 0&0\end{pmatrix}
		\\
		&-
		\sum_{i=j}^{q}
		\frac{\zeta_{p+j}^{-2}}{z-\zeta_{p+j}^{-1}}
		\begin{pmatrix}0&0\\
		-v_{p+j}&u_{p+j} \end{pmatrix}
		+
		\sum_{i=1}^{p}
		\frac{1}{z-\zeta_{i}^{-1}}
		\begin{pmatrix}
		u_{i}&-v_{i}\\
		0&0
	   \end{pmatrix}\Bigg].
	\end{aligned}
\end{equation}
If the reflection coefficients $R(z)\!\equiv\! 0$, the outer model $M^{out}(z)$ leads to soliton solution. For this case, the $\bar{\partial}$-RHP \ref{dRH1} can becomes the following Riemann-Hilbert problem:
\begin{RH} \label{RH3-1}
	$m^{out}(z)$ is a meromorphic vector function withe poles $\mathcal{Z}\cup\mathcal{Z}^{-1}$ such that
	\begin{itemize}
		\item Residue condition: It is the same as that of RH problem \ref{RH2} with $m^{(1)}(z)$ replaced by $m^{out}(z)$.
		
		\item Symmetry:
		\begin{equation}
			m^{out}(z^{-1})=m^{out}(z)\sigma_1.
		\end{equation}
		
		\item Normalization:
		\begin{equation}   \label{3-43}
			m^{out}(0)\begin{pmatrix}
				1\\0
			\end{pmatrix}=1.
		\end{equation}
	\end{itemize}
\end{RH}
and the behavior of $m^{out}(z,n,t)$ near $z=0$ is
\begin{equation} \label{3-44}
	\begin{aligned}
		&m^{out}(z,n,t)=\left(1,\delta^{-2}(0)A(n,t)^{-2}\right)\\
		&+z\left(\partial_z\delta(0)/\delta(0)-2B(n-1,t),-\dfrac{\partial_z\delta(0)}{\delta^3(0)}A(n,t)^{-2}+2\delta^{-2}(0)A(n,t)^{-2}B(n,t)\right)\\
		&+\mathcal{O}(z^2),
	\end{aligned}
\end{equation}
where the $A(n,t)$ and $B(n,t)$ correspond to soliton solution here. Considering $m^{out}\left(M^{out}\right)^{-1}$, it is analytical on the complex plane and
$$m^{out}\left(M^{out}\right)^{-1}(z^{-1})=m^{out}\left(M^{out}\right)^{-1}(z)\sigma_1.$$ Then \eqref{3-43} implies
\begin{equation} \label{3-45}
	m^{out}\left(M^{out}\right)^{-1}\equiv \left(1,\,1\right).
\end{equation}
Rewriting
\begin{equation} \label{3-46}
	M^{out}(z)=\begin{pmatrix}
					1&M^{(0)}_{12}(n,t)\\[0.5em]
					0&1+M^{(0)}_{22}(n,t)
				\end{pmatrix}+
		    z\begin{pmatrix}
			    	M^{(1)}_{11}(n,t)&M^{(1)}_{12}(n,t)\\[0.5em]
			    	M^{(1)}_{21}(n,t)&M^{(1)}_{22}(n,t)
			    \end{pmatrix}+\mathcal{O}(z^2),\quad z\to 0,
\end{equation}
where
\begin{equation} \label{3-47}
	\begin{aligned}
		&M^{(0)}_{12}(n,t)=-\displaystyle\sum_{i=1}^{p}\zeta_iv_i(n,t)-\displaystyle\sum_{j=1}^{q}\zeta_{p+j}^{-1}v_{p+j}(n,t),\\
		&M^{(0)}_{22}(n,t)=-\displaystyle\sum_{i=1}^{p}\zeta_iu_i(n,t)-\displaystyle\sum_{j=1}^{q}\zeta_{p+j}^{-1}u_{p+j}(n,t),\\
		&M^{(1)}_{11}(n,t)=\displaystyle\sum_{i=1}^{p+q}u_i(n,t),\\
		&M^{(1)}_{12}(n,t)=-\displaystyle\sum_{j=1}^{q}\zeta_{p+j}^{-2}v_{p+j}(n,t)-\displaystyle\sum_{i=1}^{p}\zeta_i^2v_{i}(n,t),\\
		&M^{(1)}_{21}(n,t)=\displaystyle\sum_{i=1}^{p+q}v_i(n,t),\\
		&M^{(1)}_{22}(n,t)=-\displaystyle\sum_{j=1}^{q}\zeta_{p+j}^{-2}u_{p+j}(n,t)-\displaystyle\sum_{i=1}^{p}\zeta_i^{2}u_{i}(n,t),\\
	\end{aligned}
\end{equation}
\eqref{3-45} and \eqref{3-46} lead to
\begin{equation}
	\begin{aligned}
		&\delta^{-2}(0)A^{-2}(n,t)\!=\!1\!+\!\left[M^{(0)}_{12}\!+\!M^{(0)}_{22}\right](n,t)\\
		&\qquad\qquad\qquad=1-\displaystyle\sum_{i=1}^{p}\zeta_i\left(u_i(n,t)\!+\!v_i(n,t)\right)-\displaystyle\sum_{j=1}^{q}\zeta_{p+j}^{-1}\left(u_{p+j}(n,t)\!+\!v_{p+j}(n,t)\right),\\
		&\dfrac{\partial_z\delta(0)}{\delta(0)}-2B(n-1,t)=\left[M^{(1)}_{11}+M^{(1)}_{21}\right](n,t)
		=\displaystyle\sum_{i=1}^{p+q}\left(u_i(n,t)+v_{i}(n,t)\right).
	\end{aligned}
\end{equation}
Finally we get the soliton solution
\begin{equation}
	\begin{aligned}
		a(n,t)&=\frac{1}{2}\sqrt{\dfrac{1+\left[M^{(0)}_{12}+M^{(0)}_{22}\right](n+1,t)}{1+\left[M^{(0)}_{12}+M^{(0)}_{22}\right](n,t)}},\\
		b(n,t)&=\frac{1}{2}\left(\left[M^{(1)}_{11}+M^{(1)}_{21}\right](n,t)-\left[M^{(1)}_{11}+M^{(1)}_{21}\right](n+1,t)\right).
	\end{aligned}
\end{equation}

Note that in considering the solvability of $M^{out}$, we require that $\xi$ is not equal to the velocity of any soliton. This does not affect our asymptotic discussion in sector II. For the treatment when $\xi$ is close to a certain soliton's velocity, we refer to \cite{KrugerTeschl2009}; in that case, the leading-order term of the asymptotics is given by a single soliton. In the appendix \ref{C}, we will supplement a more general procedure for solving the
N-soliton case without requiring the solvability of $M^{out},$ and we will see that both approaches ultimately yield the same solution.

\subsection{The Local Model $M^{in}(z)$}

In this section, we construct a local parametric model in the vicinity of the saddle points $z_1$ and $z_2$. The following discussion will concentrate on the case near $z_1$, while the corresponding results near $z_2$ can be obtained immediately by symmetry.

As a first step we make a change of coordinates as
\begin{equation} \label{03.42}
	\eta= t^{\frac{1}{2}}\frac{\sqrt{-2\sin\theta_0}}{iz_1} (z-z_1), \qquad
	z= z_1 + t^{-\frac{1}{2}}\frac{iz_1}{\sqrt{-2\sin\theta_0}} \eta
\end{equation}
such that the phase function reads
\bee t\Phi(z)= it \Phi_0 + \frac{i}{2} \eta^2 +O(\eta^3).\ene
Under the scaling \eqref{03.42}, it is readily seen that $R_1(z), R_2(z)$ and $\delta(z)$ admit the following asymptotic properties around $z_1$.

\begin{proposition} \label{pro5}
	When $|\xi|<1$, setting $\beta_{1}=t^{-\frac{1}{2}}\dfrac{iz_1}{\sqrt{-2\sin\theta_0}}$, then from \eqref{03.42} we have the following asymptotics that as $t\to +\infty$ (then $z\to z_1$),
	\begin{align}
		&R_1(z)\sim R(z_1)+\mathcal{O}(t^{-\frac{1}{4}}|\eta|^{\frac{1}{2}}),\quad R_3(z)\sim \frac{R(z_1)}{1-|R(z_1)|^2}+\mathcal{O}(t^{-\frac{1}{4}}|\eta|^{\frac{1}{2}}),\label{03.44}\\
		&\delta^2(z)e^{t\Phi(z)}\sim \phi_1^2\eta^{-2\ii\nu_1}e^{\ii\frac{\eta^2}{2}}+\mathcal{O}(t^{-\frac{1}{4}}|\eta|^{\frac{1}{2}}e^{\ii\frac{\eta^2}{2}}),\label{03.45}
	\end{align}
	where
	\begin{align}\label{e5.58}
		\phi_1&=\prod\limits_{\zeta_k\in\mathcal{Z_+}}\biggl(|\zeta_k|^{-1}\dfrac{z_1-\zeta_k}{z_1-\zeta_k^{-1}}\biggr)\bigg(\dfrac{z_1-z_2}{\beta_1}\bigg)^{i\nu_1}e^{\alpha_j+\frac{it}{2}\Phi_0}
		.
	\end{align}
\end{proposition}

\v\noindent {\bf Proof.}
	From the definition \eqref{03.20}, the transform \eqref{03.42} leads to \eqref{03.44}. And \eqref{03.4} gives out the \eqref{03.45}. $\hfill\square$

\v Hence the local asymptoic behavior near $S_1$ can be describe as the parabolic cylinder model in appendix \ref{A} and we construct
\begin{equation} \label{03.47}
	M^{in}(z)=\begin{cases}
		\phi_1^{-\sigma_3}M^{PC}\Big(\eta(z),R(z_1)\Big)\phi_1^{\sigma_3},\quad &z\in U(z_1,\epsilon_0),\\[0.5em]
		\sigma_1 \phi_1^{-\sigma_3}M^{PC}\Big(\eta(z^{-1}),R(z_1)\Big)\phi_1^{\sigma_3}\sigma_1,\quad& z\in U(z_1,\epsilon_0)^{-1},\\[0.5em]
		I,\quad &else.
	\end{cases}
\end{equation}
From the definition, it can be verified that $M^{in}$ is invertible and $\det(M^{in})\equiv 1$. As $t\to+\infty$, there is
\begin{equation}  \label{03.49}
	M^{in}(z)=
	\begin{cases}
		I+t^{-\frac{1}{2}}\dfrac{iz_1}{\sqrt{-2\sin\theta_0}(z-z_1)}M^{in}_1+\mathcal{O}(t^{-1}),\quad &z\in\partial U(S_1,\epsilon_0),\\[1em]
		I-t^{-\frac{1}{2}}\dfrac{iz}{\sqrt{-2\sin\theta_0}(z-z_2)}\sigma_1M^{in}_1\sigma_1+\mathcal{O}(t^{-1}),\quad &z\in\partial U(S_1,\epsilon_0)^{-1},
	\end{cases}
\end{equation}
where
\begin{equation}
	M^{in}_1=\phi_1^{-\sigma_3}M^{PC}_1(R(z_1))\phi_1^{\sigma_3}
\end{equation}
and $M^{PC}_1(\cdot)$ is defined in Appendix \ref{A}.

\subsection{The $\bar{\partial}$-Vanishing Component $E(z)$ of the Error Term}  \label{section3.3}

\begin{figure}[!t]
 	\centering
 	{\scalebox{0.4}[0.4]{\includegraphics{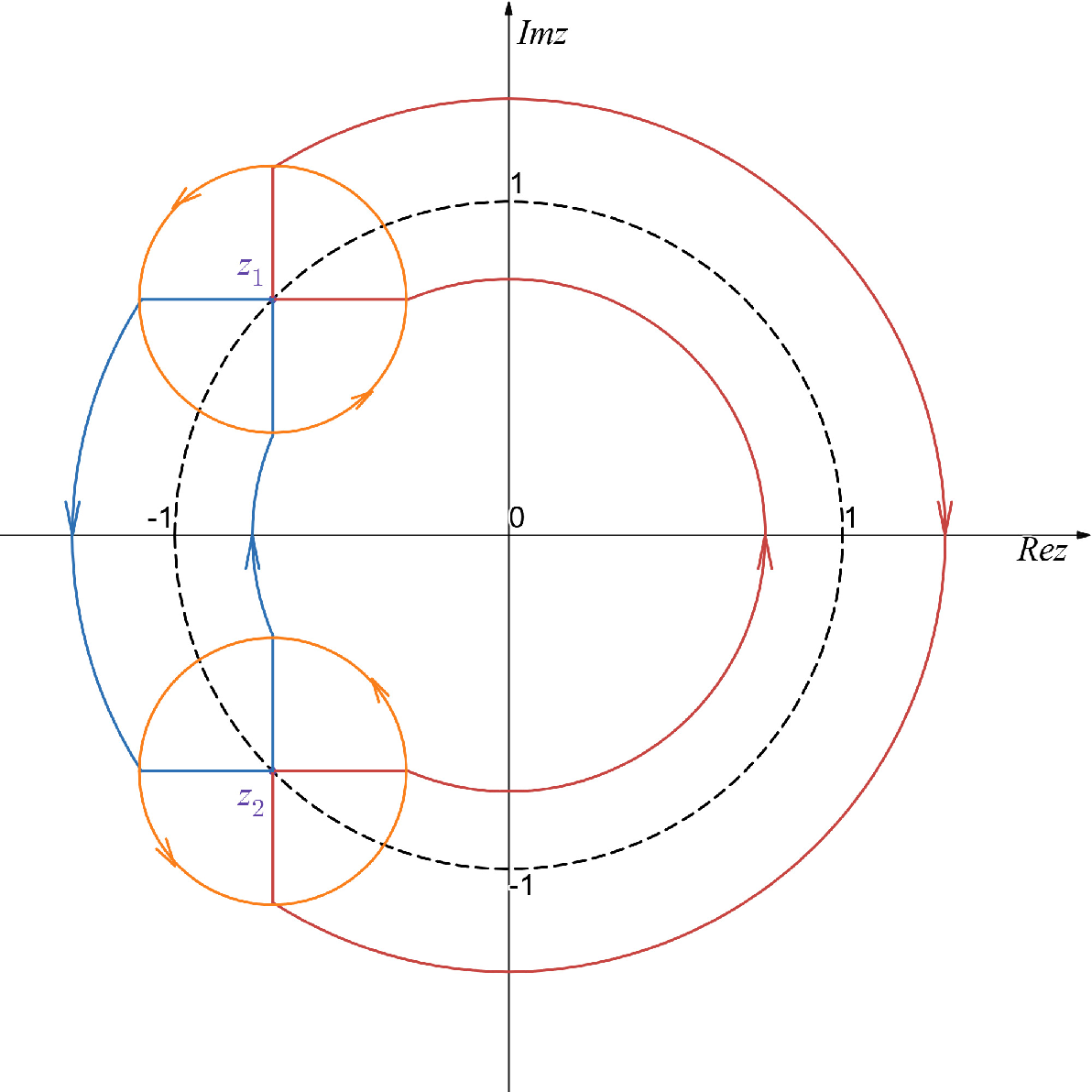}}}\hspace{-0.3in}
 	\caption{The jump contour $\Sigma_E:=\Sigma\cup \partial U(z_1,\epsilon_0)\cup \partial U^{-1}(z_1,\epsilon_0)$.}	
 	\label{Fig7}	
 \end{figure}

As discussion above, the outer model $M^{out}$ leads to the leading term and the local model $M^{in}$ modifies the asymptotic behavior near the stationary phase points. In the following, we will focus on the $\bar{\partial}-$vanishing component of error term $m^{(2)}\big(M^{out}M^{in}\big)^{-1}$ with jump on
 $\Sigma_E:=\Sigma\cup \partial U(z_1,\epsilon_0)\cup \partial U^{-1}(z_1,\epsilon_0)$
  which satisfies the following Riemann-Hilbert problem (see \figref{Fig7}).

\begin{RH}  \label{RHP4}
	$E(z)$ is an invertible analytical matrix function in $\mathbb{C}\setminus\Sigma_E$ that solves
	\begin{itemize}
		\item Jump condition:
		\begin{equation}
			E_+(z)=E_-(z)\big(M^{out}\big)V_E(z)\big(M^{out}\big)^{-1},\quad z\in\Sigma_E,
		\end{equation}
		where
		\begin{equation}  \label{03.52}
			\begin{aligned}
				V_E&=\begin{cases}
					V_2(z), \quad z\in\Sigma\setminus\big(U(z_1,\epsilon_0)\cup U(z_1,\epsilon_0)^{-1}\big),\\[0.5em]
					M_-^{in}(z)\left(V_2(z)\!-\!\phi_1^{-\sigma_3}V_{pc}\big(\eta(z),R(z_1)\big)\phi_1^{\sigma_3}\!+\!I\right)M_+^{in}(z)^{-1},\quad z\in\Sigma\cap U(z_1,\epsilon_0),\\[0.5em]
					M_-^{in}(z)\left(V_2(z)\!-\!\sigma_1\phi_1^{-\sigma_3}V_{pc}\big(\eta(z^{-1}),R(z_1)\big)\phi_1^{\sigma_3}\sigma_1\!+\!I\right)M_+^{in}(z)^{-1},\quad z\in\Sigma\cap U^{-1}(z_1,\epsilon_0),\\[0.5em]
					M_+^{in}(z)^{-1},\quad z\in\partial U(z_1,\epsilon_0)\cup \partial U(z_1,\epsilon_0)^{-1},
				\end{cases}\\
			\end{aligned}
		\end{equation}
		and $V_{pc}(\eta,\tau)$ is defined in Appendix \ref{A}.
		
		\item Symmetry:
		\begin{equation} \label{03.53}
			E(z^{-1})=\sigma_1E(z)\sigma_1.
		\end{equation}
		
		\item Normalization:
		\begin{equation} \label{03.54}
			E(0)\begin{pmatrix}
				1\\0
			\end{pmatrix}=\begin{pmatrix}
			1\\0
		\end{pmatrix}.
		\end{equation}
		
	\end{itemize}
\end{RH}
Before solving this RHP, we give out a Cauchy operator
\begin{equation} \label{03.55}
	C_E(f)(z)=\int_{\Sigma_E}f(s)\bigg(M^{out}V_E(M^{out})^{-1}-I\bigg) G(s,z)
\end{equation}
where
\begin{equation} \label{03.56}
	G(s,z)=\begin{pmatrix}
		\dfrac{1}{s-z}-\dfrac{1}{s}&0\\[0.5em]
		0&\dfrac{1}{s-z}
	\end{pmatrix}\frac{ds}{2\pi i}
\end{equation}
and one can easily check that
\begin{equation} \label{03.57}
	G(1/s,1/z)=\sigma_1G(s,z)\sigma_1.
\end{equation}
This Cauchy operator satisfies the next result.
\begin{proposition}
	For sufficiently large t, $(1_d-C_E)^{-1}$ exists and is bounded on $L^2(\Sigma_E)$ where $1_d$ represents identity mapping. Moreover, there is
	\begin{equation} \label{03.58}
		(1_d-C_E)I(1/z)=\sigma_1(1_d-C_E)I(z)\sigma_1.
	\end{equation}
\end{proposition}

\v\noindent {\bf Proof.}
	Note that there is $c>0$ such that
	\begin{equation} \label{03.59}
		|V_E-I|\leq e^{-ct},\quad z\in\Sigma\setminus\big(U(z_1,\epsilon_0)\cup U(z_1,\epsilon_0)^{-1}\big).
	\end{equation}
And from \proref{pro5}, we have
\begin{equation} \label{03.60}
	|V_E-I|\lesssim t^{-\frac{1}{4}}|\eta|^{\frac{1}{2}}e^{-\frac{|\eta|^2}{2}},\quad z\in \Sigma\cap\big(U(z_1,\epsilon_0)\cup U(z_1,\epsilon_0)^{-1}\big).
\end{equation}
In view of \eqref{03.49}, it follows that
\begin{equation} \label{03.61}
	|V_E-I|\lesssim t^{-\frac{1}{2}}, \quad z\in \partial U(z_1,\epsilon_0)\cup \partial U(z_1,\epsilon_0)^{-1}.
\end{equation}
Combining the above estimate and the boundedness of $\big(M^{out}\big)^{\pm 1}$ and $\left(M^{in}\right)^{\pm 1}$, we have
\begin{equation}
	|M^{out}V_E(M^{out})^{-1}-I|\leq|M^{out}||V_E-I||(M^{out})^{-1}|\lesssim t^{-\frac{1}{4}},\quad z\in \Sigma_E,
\end{equation}
which leads to
\begin{equation} \label{03.63}
	\|C_E\|_{L^2(\Sigma_E)}\lesssim t^{-\frac{1}{4}}.
\end{equation}
This proofs the boundedness and existence of $(1_d-C_E)^{-1}$. Due to \eqref{03.57} and $$\sigma_1M^{out}(1/z)\sigma_1=M^{out}(z),\quad\sigma_1V_E(1/z)\sigma_1=V_E(z),\quad\Sigma_E=\Sigma_E^{-1},$$
it can be verified that for the testing function $f$
\begin{equation} \label{03.64}
	(1_d-C_E)(\sigma_1f\sigma_1)(1/z)=\sigma_1(1_d-C_E)f(z)\sigma_1.
\end{equation}
Hence $1_d-C_E$ being bijective implies \eqref{03.58}.
$\hfill\square$

\v Based on the above discussion, we are now able to state the existence and uniqueness of the solution to RHP \ref{RHP4} and determine its long-time asymptotics.
\begin{proposition}
	 For sufficiently large t, the solution $E(z)$ of RHP \ref{RHP4} exists uniquely and can be expressed as
	\begin{equation} \label{03.65}
		E(z)=I+\int_{\Sigma_E}\big[(1_d-C_E)^{-1}I\big](s)M^{out}(s)(V_E(s)-I)M^{out}(s)^{-1}G(s,z).
	\end{equation}
    As $t\to +\infty$ near $z=0$,
    \begin{align}
    		&E(z)=I+t^{-\frac{1}{2}}\dfrac{M^{out}(z_1)}{\sqrt{-2\sin\theta_0}}\begin{pmatrix}
    			0&P_{12}(R(z_1))\phi_1^{-2}\\[0.5em]
    			-P_{21}(R(z_1))\phi_1^2&0
    		\end{pmatrix}\big(M^{out}(z_1)\big)^{-1}\begin{pmatrix}
    		1&0\\
    		0&0
    	\end{pmatrix}  \no \\[0.5em]
            &\quad+t^{-\frac{1}{2}}\frac{\sigma_1M^{out}(z_1)\sigma_1}{\sqrt{-2\sin\theta_0}}\left(\begin{matrix}
            	0&P_{21}(R(z_1))\phi_1^2\\[0.5em]
            	-P_{12}(R(z_1))\phi_1^{-2}&0
            \end{matrix}\right)\sigma_1\left(M^{out}(z_1)\right)^{-1}\sigma_1\begin{pmatrix}
            1&0\\
            0&0
        \end{pmatrix} \no \\[0.5em]
    		&\quad+t^{-\frac{1}{2}}\frac{M^{out}(z_1)z_1}{\sqrt{-2\sin\theta_0}(z_1-z)}\left(\begin{matrix}
    			0&-P_{12}(R(z_1))\phi_1^{-2} \\[0.5em]
    			P_{21}(R(z_1))\phi_1^2&0
    		\end{matrix}\right)\left(M^{out}(z_1)\right)^{-1} \no \\[0.5em]
    		 &\quad+t^{-\frac{1}{2}}\frac{\sigma_1M^{out}(z_1)\sigma_1z_1^{-1}}{\sqrt{-2\sin\theta_0}(z_1^{-1}-z)}\left(\begin{matrix}
    			0&-P_{21}(R(z_1))\phi_1^2\\[0.5em]
    			P_{12}(R(z_1))\phi_1^{-2}&0
    		\end{matrix}\right)\sigma_1\left(M^{out}(z_1)\right)^{-1}\sigma_1 \no \\
    	&\quad+\mathcal{O}(t^{-\frac{3}{4}}).  \label{03.66}
    \end{align}
\end{proposition}

\v\noindent {\bf Proof.}
	If $E$ and $E'$ are the solution of RHP \ref{RHP4}, by considering $E'(z)E^{-1}(z)$, from the symmetry \eqref{03.53} and normalization \eqref{03.54}, we can get
	$$E'(z)E^{-1}=I,\quad z\in\mathbb{C},$$
	which implies the uniqueness.
	The invertibility of the Cauchy operator implies both the existence of the solution to RHP \ref{RHP4} and the validity of its expression \eqref{03.65}.
	
	It can be directly verified that \eqref{03.65} satisfied the jump condition \eqref{03.52}. And \eqref{03.57} \eqref{03.58} leads to the symmetry \eqref{03.53}. From the definition \eqref{03.56}, we have
	\begin{equation}
		G(s,0)=\begin{pmatrix}
			0&0\\[0.5em]
			0& 1/s
		\end{pmatrix}\frac{ds}{2\pi i}.
	\end{equation}
 which together with \eqref{03.65} lead to the normalization \eqref{03.54}.
Near $z=0$, we have
\begin{equation}\label{03.67}
	\begin{split}
		E(z)&=I+\int_{\partial U(z_1,\epsilon_0)\cup\partial U(z_1,\epsilon_0)^{-1}}[(1_d-C_{E})^{-1}C_{E}I](s)M^{out}(s)(V_E(s)-I)M^{out}(s)^{-1}G(s,z)\\
		&\qquad+\int_{\Sigma}[(1_d-C_{E})^{-1}I](s)M^{out}(s)(V_E(s)-I)M^{out}(s)^{-1}G(s,z)\\
		&\qquad+\int_{\partial U(z_1,\epsilon_0)\cup\partial U(z_1,\epsilon_0)^{-1}}M^{out}(s)(V_E(s)-I)M^{out}(s)^{-1}G(s,z).
	\end{split}
\end{equation}
 The first integral is dominated by $\mathcal{O}(t^{-\frac{3}{4}})$ because of \eqref{03.61} and \eqref{03.63}, and in view of \eqref{03.59} and \eqref{03.60}, it follows that the second integral is also constrained by $\mathcal{O}(t^{-\frac{3}{4}})$,
that is, as $t\to+\infty$,
\begin{equation}\label{e5.6}
	\begin{split}
		&E(z)=I+\int_{\partial U(z_1,\epsilon_0)\cup\partial U(z_1,\epsilon_0)^{-1}}M^{out}(s)(V_E(s)-I)M^{out}(s)^{-1}G(s,z)+\mathcal{O}(t^{-\frac{3}{4}}).
	\end{split}
\end{equation}
Using \eqref{03.49} and Cauchy's integral formula, we formulate the integral term in \eqref{e5.6}, and consequently obtain \eqref{03.66}. $\hfill\square$

\v From the above proposition, there is
$$\det(E(z))=1+\mathcal{O}(t^{-\frac{1}{2}}).$$
which implies that $E(z$) is invertible for sufficiently large $t$. Based on the discussion of $M^{in}$ and $M^{out}$ before, $EM^{out}M^{in}$ is invertible and the decomposition \eqref{03.029} is well-defined.

\subsection{The $\bar{\partial}$-Part $m^{D}(z)$ of the Error Term} \label{section3.4}

This section deals with the pure $\bar{\partial}$-part $m^D(z)$ satisfying the $\bar{\partial}$ condition \eqref{03.22}.
Based on the preceding analysis of each part in \eqref{03.029}, $m^D(z)$
exists uniquely and solves the following
$\bar{\partial}$-problem:
\begin{dbar} \label{dbar1}
	$m^D(z)$ is a continuous vector function on $\mathbb{C}\setminus\Sigma_E$ such that
	\begin{itemize}
		\item $\bar{\partial}$-condition:
		\begin{equation}
			\bar\partial m^{D}(z)=m^{D}(z)\bar{\partial}R_D(z),
		\end{equation}
	where
	\begin{equation}
		\bar{\partial}R_D(z)=\Big(E(z)M^{out}(z)M^{in}(z)\Big)\bar\partial\mathcal{R}(z)\Big(E(z)M^{out}(z)M^{in}(z)\Big)^{-1}.
	\end{equation}
	
	  \item Symmetry:
	  \begin{equation}
	  	m^{D}(1/z)=m^{D}(z)\sigma_1.
	  \end{equation}
	
	   \item Normalization:
	   \begin{equation}
	   	m^D(0)\begin{pmatrix}
	   		1\\0
	   	\end{pmatrix}=1.
	   \end{equation}
	\end{itemize}
\end{dbar}

Before giving the expression for $m^D(z)$, we first consider the following construction
\begin{equation}
	Q(z)=\begin{pmatrix}
		1&1
	\end{pmatrix}+\mathcal{S}[Q](z),
\end{equation}
where $S$ is operator
\begin{equation}  \label{03.75}
	\mathcal{S}[f](z)=-\dfrac{1}{\pi}\iint_{\mathbb{C}}\dfrac{f(s)\bar{\partial}R_D(s)}{s-z}dL(s)
\end{equation}
and $dL(s)$ is Lebesgue measure on the plane. Next we focus on estimating the norm of operator $\mathcal{S}:L^{\infty}(\mathbb{C})\mapsto L^{\infty}(\mathbb{C})$.

\begin{proposition}\label{pro8}
	Define the integral operator $\mathcal{S}$ as \eqref{03.75}.
	If $R(z)\in H^1$, then $\mathcal{S}$ is bounded on $L^\infty(\mathbb{C})$ and
	\begin{align}
		\|\mathcal{S}\|_{L^\infty(\mathbb{C})}\lesssim t^{-\frac{1}{4}}
	\end{align}
   as $t\to +\infty$.
\end{proposition}
\v\noindent {\bf Proof.}	Recalling that $\bar{\partial}R_D$ is supported on $\bigcup_{k=1}^4\Omega_k$ and that the discrete spectrum of RH problem \ref{RHP1}-\ref{RHP4} is away from $\bigcup_{k=1}^4\Omega_k$, we obtain that $(M^{out})^{\pm 1}$, $(M^{in})^{\pm 1}$, $E^{\pm 1}$ and $\delta^{\pm 1}$ are all bounded on $\bigcup_{k=1}^4\Omega_k$, and consequently,
	\begin{equation}\label{e4.52}
		\begin{split}
			&|\mathcal{S}f(\lambda)| \lesssim\|f\|_{L^\infty(\mathbb{C})}\sum_{k=1}^4\iint_{\Omega_k}\bigg|\frac{\bar\partial R_D(z)}{s-z}\bigg|\frac{d L(s)}{\pi}
			\lesssim\|f\|_{L^\infty(\mathbb{C})}\sum_{k=1}^4\iint_{\Omega_k}\bigg|\frac{[e^{(-1)^{k-1}t\Phi}\bar\partial R_k](s)}{s-z}\bigg|\frac{d L(s)}{\pi}.
		\end{split}
	\end{equation}
	Utilizing \eqref{03.23}, we estimate the integral on $\Omega_1$,
	\begin{align}\notag
			&\iint_{\Omega_1}\bigg|\frac{[\bar\partial R_1e^{t\Phi}](s)}{s-z}\bigg|\frac{dL(s)}{\pi} \overset{\textcircled{1}}{=}\int^{1}_{\rho_1}\int_{\check{\theta}_\rho}^{\hat{\theta}_\rho}\bigg|\frac{\rho^{-1}\partial_\theta(R(e^{\ii\theta}))e^{t\Phi(\rho e^{\ii\theta})}}{2\pi(\rho e^{\ii\theta}-z)}\bigg|\rho d\theta d\rho\\
			\notag&\quad \le\int^{1}_{\rho_1}\int_{\check{\theta}_\rho}^{\hat{\theta}_\rho}\frac{|\partial_\theta (R(e^{\ii\theta}))|e^{t[(\rho-\rho^{-1})\cos\theta+2\xi\ln\rho]}}{2\pi|\rho e^{\ii\theta}-z|}d\theta d\rho\\
			\notag&\quad \overset{\textcircled{2}}{\lesssim}\int^{1}_{\rho_1} \frac{e^{t[(\rho-\rho^{-1})\cos\hat{\theta}_\rho+2\xi\ln\rho]}}{2\pi}\|R\|_{H^1}\left( \int_{0}^{\pi}|\rho e^{\ii\theta}-z|^{-2} d\theta\right)^\frac{1}{2}d\rho\\
			\notag&\qquad\,\, +\int^{1}_{\rho_1} \frac{e^{t[(\rho-\rho^{-1})\cos\check{\theta}_\rho+2\xi\ln\rho]}}{2\pi}\|R\|_{H^1}\left( \int_{-\pi}^{0}|\rho e^{\ii\theta}-z|^{-2} d\theta\right)^\frac{1}{2}d\rho\\
			\notag&\quad =\int^{1}_{\rho_1} \frac{e^{t{\rm Re}\Phi(\rho e^{i\hat{\theta}_\rho})}}{2\pi}\|R\|_{H^1}\left( \int_{0}^{\pi}|\rho e^{\ii\theta}-z|^{-2} d\theta\right)^\frac{1}{2}d\rho\\
			\notag&\qquad\,\, +\int^{1}_{\rho_1} \frac{e^{t{\rm Re}\Phi(\rho e^{i\check{\theta}_\rho})}}{2\pi}\|R\|_{H^1}\left( \int_{-\pi}^{0}|\rho e^{\ii\theta}-z|^{-2} d\theta\right)^\frac{1}{2}d\rho\\
			\notag&\quad(\text{for $|z|\neq 0$})\overset{\textcircled{3}}{\lesssim}\int^{1}_{\rho_1}\frac{e^{-tc_{\epsilon_0}(\rho-1)^2}}{2\pi\big|\rho-|z|\big|^{1/2}}d\rho\lesssim
				t^{-\frac{1}{4}},\\
		    &\quad(\text{for $|z|=0$})\overset{\textcircled{4}}{\lesssim}\int^{1}_{\rho_1}\frac{e^{-tc_{\epsilon_0}(\rho-1)^2}}{2\pi\big|\rho\big|}d\rho\lesssim
		    t^{-\frac{1}{2}}.\label{03.80}
	\end{align}
   In \eqref{03.80}, for equality \textcircled{1}, we rewrite s in the polar coordinates: $s=\rho e^{i\theta}$, and
   $$\hat{\theta}_\rho=\max\{\theta\,|\,\rho e^{i\theta}\in\Omega_1\},\quad \check{\theta}_\rho=\min\{\theta\,|\,\rho e^{i\theta}\in\Omega_1\},\quad \check{\theta}_\rho<0<\hat{\theta}_\rho.$$
   For $\theta\in[0,\hat{\theta}_\rho](\theta\in[\check{\theta}_\rho,0])$, it follows that $\cos\theta>\cos\hat{\theta}_\rho(\cos\theta>\cos\check{\theta}_\rho)$, and then, together with Schwarz’s inequality, we obtain \textcircled{2}.
   And \textcircled{3}\textcircled{4} are based on \eqref{3-23} and
   \begin{align*}
   	\int_{-\pi}^{\pi}\frac{1}{|\rho e^{i\theta}-\lambda|^2}d \theta=\int_{-\pi}^\pi\frac{d\theta}{(\rho-|\lambda|)^2+4\rho|\lambda|\sin^2\frac{\theta}{2}}
   	\le\int_{-\pi}^\pi\frac{d\theta}{(\rho-|\lambda|)^2+\frac{4\rho|\lambda|}{\pi^2}\theta^2}\lesssim\begin{cases}
   		|\rho-|\lambda||^{-1},\,\, &|z|\neq 0,\\
   		|\rho|^{-2},\,\, &|z|=0.
   	\end{cases}
   \end{align*}
   In other $\Omega_k(k=2,3,4)$, it is parallel to proof
	\begin{equation}
		\iint_{\Omega_k}\bigg|\frac{[e^{(-1)^{k-1}t\Phi}\bar\partial R_k](s)}{s-z}\bigg|\frac{d L(s)}{\pi}\lesssim t^{-\frac{1}{4}},
	\end{equation}
    which completes the proof. $\hfill\square$

\v
This proposition implies that $(1_d-\mathcal{S})^{-1}$ exists and is bounded. Hence we have
\begin{equation} \label{03.82}
	\begin{aligned}
			Q(z)&=\begin{pmatrix}
				1&1
			\end{pmatrix}+\mathcal{S}\left[(1_d-\mathcal{S})^{-1}[\begin{pmatrix}
			1&1
		\end{pmatrix}]\right](z)\\
			&=\begin{pmatrix}
				1&1
			\end{pmatrix}-\dfrac{1}{\pi}\iint_{\mathbb{C}}\dfrac{(1_d-\mathcal{S})^{-1}[\begin{pmatrix}1&1
			\end{pmatrix}](s)\bar{\partial}R_D(s)}{s-z}dL(s)\\
		&=\begin{pmatrix}
			1&1
		\end{pmatrix}-\dfrac{1}{\pi}\sum_{k=1}^{4}\iint_{\Omega_k}\dfrac{(1_d-\mathcal{S})^{-1}[\begin{pmatrix}1&1
		\end{pmatrix}](s)\bar{\partial}R_D(s)}{s-z}dL(s)
	\end{aligned}
\end{equation}
and
\begin{equation}
	\begin{aligned}
		&\bar{\partial}Q(z)=Q(z)\bar{\partial}R_D(z),\\
		&Q(z)=\begin{pmatrix}
			1&1
		\end{pmatrix}+\mathcal{O}(z^{-1}),\quad \text{as}\,\, z\to \infty.
	\end{aligned}
\end{equation}
Therefore, near $z=0$, \eqref{03.82} leads to
\begin{equation} \label{03.84}
	\begin{aligned}
			&\bigg|\iint_{\Omega_1}\dfrac{(1_d-\mathcal{S})^{-1}[\begin{pmatrix}1&1
				\end{pmatrix}](s)\bar{\partial}R_D(s)}{s-z}\dfrac{dL(s)}{\pi}\bigg|
			\lesssim\iint_{\Omega_1}\bigg|\dfrac{\bar\partial R_1e^{t\Phi(s)}}{s-z}\bigg|\frac{d L(s)}{\pi}\\
			&\leq\int^1_{\rho_1}\frac{e^{{t\rm Re}\Phi(\rho e^{\ii\theta_\rho})}}{2\pi(\rho-|z|)}\left(\int_{0}^{\hat{\theta}_\rho}\left|\partial_\theta R(e^{i\theta})e^{t{\rm Re}\Phi(\rho e^{\ii\theta})-t{\rm Re}\Phi(\rho e^{\ii\hat{\theta}_\rho})}\right|d\theta\!+\!\int^{0}_{\check{\theta}_\rho}\left|\partial_\theta R(e^{i\theta})e^{t{\rm Re}\Phi(\rho e^{\ii\theta})-t{\rm Re}\Phi(\rho e^{\ii\check{\theta}_\rho})}\right|d\theta\right) d\rho\\
			&\le\|R\|_{H^1}\int^1_{\rho_1}\frac{ e^{t{\rm Re}\phi(\rho e^{\ii\theta_\rho})}}{2\pi(\rho-|z|)}d\rho
			\left(\int_{0}^{\hat{\theta}_\rho}e^{t(\rho-\rho^{-1})(\cos\theta-\cos\hat{\theta}_\rho)}d\theta+\int_{\check{\theta}_\rho}^{0}e^{t(\rho-\rho^{-1})(\cos\theta-\cos\check{\theta}_\rho)}d\theta\right)^{\frac{1}{2}}\\
			&\lesssim\|R\|_{H^1}\int^1_{\rho_1}\frac{ e^{t{\rm Re}\phi(\rho e^{\ii\theta_\rho})}}{2\pi(\rho-|z|)}d\rho
			\left(\int_{0}^{\hat{\theta}_\rho}e^{-\frac12t(\rho-\rho^{-1})\sin\hat{\theta}_\rho(\theta-\hat{\theta}_\rho)}d\theta+\int_{\check{\theta}_\rho}^{0}e^{-\frac12t(\rho-\rho^{-1})\sin\check{\theta}_\rho(\theta-\check{\theta}_\rho)}d\theta\right)^{\frac{1}{2}}\\
			&\lesssim\int^1_{\rho_1}\frac{e^{-t
					c_{\epsilon_0}(\rho-1)^2}}{2\pi(\rho-|z|)}t^{-\frac{1}{2}}(\rho-\rho^{-1})^{-\frac{1}{2}}d\rho
			=t^{-\frac{1}{2}}\int^{1}_{\rho_1}\dfrac{e^{-tc_{\epsilon_0}(\rho-1)^2}}{2\pi\rho (\rho-\rho^{-1})^{1/2}}\bigg[1+\dfrac{|z|}{\rho}+\mathcal{O}(|z|^2)\bigg]d\rho\\	
		    &\leq t^{-\frac{3}{4}}+|z|t^{-\frac{3}{4}}.
	       \end{aligned}
\end{equation}
For $\Omega_k(k=2,3,4)$, as $t\to +\infty,\,z\to 0$, the parallel discussion leads to
\begin{equation} \label{3-93}
   Q(z)=\begin{pmatrix}
		1+\mathcal{O}(t^{-\frac{3}{4}})&1+\mathcal{O}(t^{-\frac{3}{4}})
	\end{pmatrix}+\mathcal{O}(zt^{-\frac{3}{4}}).
\end{equation}
And then we can construct $m^D(z)$ as
\begin{equation}
	m^D(z)=\frac{1}{1+\left(Q(0)\right)_{11}}\left(Q(z)+Q(1/z)\sigma_1\right)
\end{equation}
which satisfies
$$m^D(1/z)=m^D(z)\sigma_1,\quad m^D(0)\begin{pmatrix}
	1\\0
\end{pmatrix}=1.$$
In view of
\begin{equation}  \nonumber
	\bar{\partial}\left(Q(1/z)\right)=-\dfrac{1}{(z^*)^2}(\bar{\partial}Q)(1/z)
\end{equation}
and
\begin{equation} \nonumber
	\bar{\partial}R_D(z)=-\dfrac{1}{(z^*)^2}\sigma_1(\bar{\partial}R_D)(1/z)\sigma_1
\end{equation}
obtained from \eqref{03.20},
it can be verified that
\begin{equation}\nonumber
	\begin{aligned}
		\bar{\partial}m^D(z)&=\frac{1}{1+\left(Q(0)\right)_{11}}\left(\bar{\partial}Q(z)+\bar{\partial}\left(Q(1/z)\right)\sigma_1\right)\\
		&=\frac{1}{1+\left(Q(0)\right)_{11}}\left(Q(z)\bar{\partial}R_D(z)-\dfrac{1}{(z^*)^2}Q(1/z)(\bar{\partial}R_D)(1/z)\sigma_1\right)\\
		&=\frac{1}{1+\left(Q(0)\right)_{11}}\left(Q(z)+Q(1/z)\sigma_1\right)\bar{\partial}R_D(z)\\
		&=m^D(z)\bar{\partial}R_D(z).
	\end{aligned}
\end{equation}
Hence the construction above solve the $\bar{\partial}$-Problem \ref{dbar1} and \eqref{3-93} leads to
\begin{equation}\label{3-95}
	m^D(z)=\begin{pmatrix}
		1&1+\mathcal{O}(t^{-\frac{3}{4}})
	\end{pmatrix}+\mathcal{O}(zt^{-\frac{3}{4}})
\end{equation}
as $t\to+\infty,\,z\to 0$.

\subsection{Asymptotic Formula} \label{section3.5}

From \eqref{03.47} and \eqref{03.66}, as $z\to 0$ we can rewrite
\begin{equation}  \label{03.85}
	\begin{aligned}
		 & M^{in}(z)=I+\mathcal{O}(z^2),\\[0.5em]
       &E(z)=\begin{pmatrix}
       	1&t^{-\frac{1}{2}}\left(E_{1}(n,t)+E_2(n,t)\right)\\[0.5em]
       	0&1+t^{-\frac{1}{2}}E_{3}(n,t)
       \end{pmatrix}\\[0.5em]
       &\qquad\quad+z\begin{pmatrix}
       -t^{-\frac{1}{2}}{\rm Re}(z_1)E_{3}(n,t)&t^{-\frac{1}{2}}\left(z_1^*E_{1}(n,t)+z_1E_{2}(n,t)\right)\\[0.5em]
       -t^{-\frac{1}{2}}\left(z_1^*E_{2}(n,t)+z_1E_{1}(n,t)\right)&t^{-\frac{1}{2}}{\rm Re}(z_1)E_{3}(n,t)
   \end{pmatrix}\\[0.5em]
    &\qquad\quad+\mathcal{O}(z^2+t^{-\frac{3}{4}}),\\[0.5em]
	\end{aligned}
\end{equation}
where
\begin{align}
		\notag&E_1(n,t)\!=-\dfrac{\!\left(M^{out}(z_1,n,t)\right)_{11}^2P_{12}\left(R(z_1)\right)\phi_1^{-2}+\left(M^{out}(z_1,n,t)\right)_{12}^2P_{21}(R(z_1))\phi_1^2}{\sqrt{-2\sin\theta_0}\det M^{out}},\\[0.5em]
		\notag&E_2(n,t)\!=-\dfrac{\!\left(M^{out}(z_1,n,t)\right)_{21}^2P_{12}\left(R(z_1)\right)\phi_1^{-2}+\left(M^{out}(z_1,n,t)\right)_{22}^2P_{21}(R(z_1))\phi_1^2}{\sqrt{-2\sin\theta_0}\det M^{out}},\\[0.5em]
		\notag&E_3(n,t)\!=-\dfrac{2\!\left[\left(M^{out}\right)_{11}\left(M^{out}\right)_{21}\right](z_1,n,t)P_{12}\left(R(z_1)\right)\phi_1^{-2}}{\sqrt{-2\sin\theta_0}\det M^{out}}\\
		&\qquad\qquad-\dfrac{2\left[\left(M^{out}\right)_{12}\left(M^{out}\right)_{22}\right](z_1,n,t)P_{21}(R(z_1))\phi_1^2}{\sqrt{-2\sin\theta_0}\det M^{out}}. \label{03.86}
\end{align}
Based on \eqref{03.18}, \eqref{03.029} and \eqref{3-95}, we have 
\begin{equation}
	\begin{aligned}
		&\delta^{-2}(0)A^{-2}(n,t)\!=\!1\!+\!\left[M^{(0)}_{12}\!+\!M^{(0)}_{22}\right](n,t)\!+\!t^{-\frac{1}{2}}\left[(1+M^{(0)}_{22})\sum_{j=1}^{3}E_j\right](n,t)+\mathcal{O}(t^{-\frac{3}{4}}),\\
		&\dfrac{\partial_z\delta(0)}{\delta(0)}-2B(n-1,t)=\left[M^{(1)}_{11}+M^{(1)}_{21}\right](n,t)\\
		&\qquad\qquad \!+\!t^{-\frac{1}{2}}\left[M^{(1)}_{21}\sum_{j=1}^{3}E_j-\left({\rm Re}(z_1)E_{3}+z_1^*E_{2}+z_1E_{1}\right)\right](n,t)+\mathcal{O}(t^{-\frac{3}{4}}).
	\end{aligned}
\end{equation}
Then the definition of $A(n,t)$ and $B(n,t)$ leads to
\begin{equation} \label{03.88}
	\begin{aligned}
		a(n,t)&=\frac{1}{2}\sqrt{\dfrac{1+\left[M^{(0)}_{12}+M^{(0)}_{22}\right](n+1,t)}{1+\left[M^{(0)}_{12}+M^{(0)}_{22}\right](n,t)}}\\
		&\qquad +t^{-\frac{1}{2}}\left(\dfrac{\left[(1+M_{22}^{(0)})\sum_{j=1}^{3}E_j\right](n+1,t)}{4\left(1+[M^{(0)}_{12}+M^{(0)}_{22}](n,t)\right)^{\frac{1}{2}}\left(1+[M^{(0)}_{12}+M^{(0)}_{22}](n+1,t)\right)^{\frac{1}{2}}}\right)\\
		&\qquad -t^{-\frac{1}{2}}\left(\dfrac{\left(1+[M^{(0)}_{12}+M^{(0)}_{22}](n+1,t)\right)^{\frac{1}{2}}\left[(1+M^{(0)}_{22})\sum_{j=1}^3E_j\right](n,t)}{4\left(1+[M^{(0)}_{12}+M^{(0)}_{22}](n,t)\right)^{\frac{3}{2}}}\right)+\mathcal{O}(t^{-\frac{3}{4}}),\\
		b(n,t)&=\frac{1}{2}\left(\left[M^{(1)}_{11}+M^{(1)}_{21}\right](n,t)-\left[M^{(1)}_{11}+M^{(1)}_{21}\right](n+1,t)\right)\\
		&\qquad +\frac{1}{2}t^{-\frac{1}{2}}\bigg(\left[M^{(1)}_{21}\sum_{j=1}^{3}E_j-\left({\rm Re}(z_1)E_{3}+z_1^*E_{2}+z_1E_{1}\right)\right](n,t)\\
		&\qquad -\left[M^{(1)}_{21}\sum_{j=1}^{3}E_j-\left({\rm Re}(z_1)E_{3}+z_1^*E_{2}+z_1E_{1}\right)\right](n+1,t)\bigg)+\mathcal{O}(t^{-\frac{3}{4}}).
	\end{aligned}
\end{equation}

\section{Painlev$\acute{\mathbf{e}}$-Type Asymptotics in Transition Zones} \label{section4}
In this section, we focus on the transition zones as \figref{Fig2} which the stationary phase points are fairly near $\pm 1$. As $\xi\to \pm 1$, we have
\begin{equation}
	\begin{cases}
		z_1,z_2\to -1,\,\, \text{as}\,\, \xi \to 1,\\
		z_1,z_2\to 1,\,\, \text{as}\,\, \xi \to -1.
	\end{cases}
\end{equation}
For ease of reading, we shall adopt the notation from the previous sections.

\subsection{The Case: $-C<(\xi-1)t^{2/3}<0$} \label{section4.1}
\begin{figure}[!t]
	\centering
	{\scalebox{0.45}[0.45]{\includegraphics{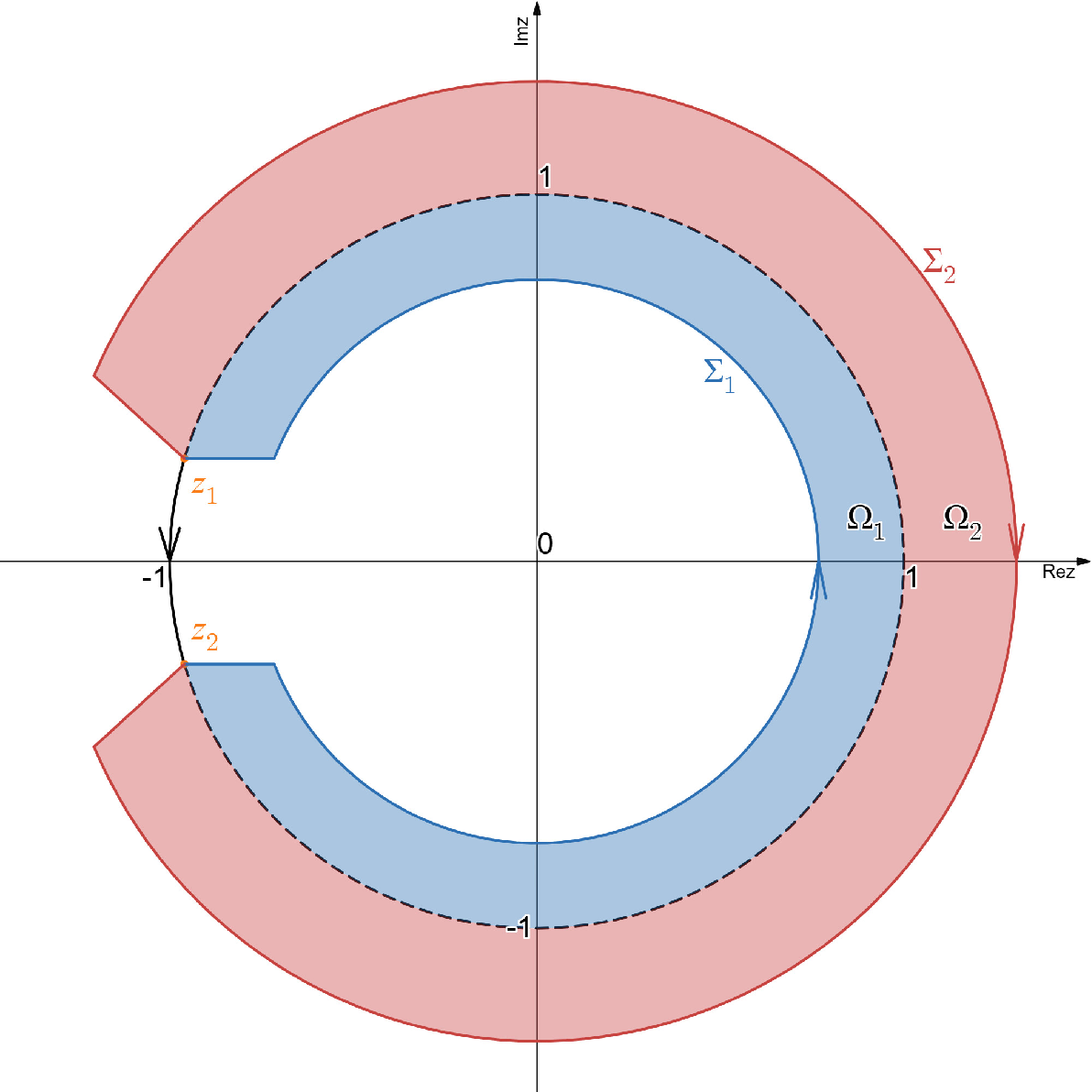}}}\hspace{-0.3in}
	\caption{The jump contour $\Sigma\!=\!\cup_{j=1}^{2}\Sigma_j\cup\widehat{z_1z_2}$ and $\Omega_j(j\!=\!1,2)$ where $\Sigma_1\!=\!\partial\Omega_1\cap D_-$ and $\Sigma_2\!=\!\partial\Omega_2\cap D_+$.}	
	\label{Fig4}	
\end{figure}

We first consider the right side $-C<(\xi-1)t^{2/3}<0(C>0)$ of the former case and construct the following scalar function
\begin{equation} \label{04.2}
	\delta(z)=\prod\limits_{\zeta_k\in\mathcal{Z_+}}\biggl(|\zeta_k|^{-1}\dfrac{z-\zeta_k}{z-\zeta_k^{-1}}\biggr).
\end{equation}
Considering the same transform as \eqref{03.11}, we can get a new Riemann-Hilbert problem similar to RHP \ref{RH2} with jump condition
	\begin{align*}
	m^{(1)}_+(z)=m^{(1)}_-(z)V_1(z),\quad	V_1(z)=
		\begin{pmatrix}
			1-|R(z)|^2&-R^*(z)\delta^{-2}(z)e^{-t\Phi(z)}\\[0.5em]
			R(z)\delta^{2}(z)e^{t\Phi(z)}&1
		\end{pmatrix},\quad z\in\mathbb{T},
	\end{align*}
and $\delta(z)$ constructed in \eqref{04.2}. Define $R_k(z)(k=1,2)$ as \eqref{03.20} and transform $m^{(1)}$ into
\begin{equation}  \label{04.3}
	\begin{aligned}
		m^{(2)}(z)=m^{(1)}(z)\mathcal{R}(z),\quad \mathcal{R}(z)=\begin{cases}
			\left(\begin{matrix}
				1&0\\
				-R_1(z)\delta^2(z)e^{t\Phi(z)}&1
			\end{matrix}\right),&z\in\Omega_1,\\[1.5em]
			\left(\begin{matrix}
				1&-R_2(z)\delta^{-2}(z)e^{-t\Phi(z)}\\
				0&1
			\end{matrix}\right),&z\in\Omega_2,\\[1.5em]
			I,&otherwise,
		\end{cases}
	\end{aligned}
\end{equation}
where the region $\Omega_k(k=1,2)$ is determined by the jump contour $\Sigma$ shown in \figref{Fig4}. By a suitable choice, we can ensure that the jump contour such that $\bigcup_{k=1}^2 \Omega_k$ avoids the discrete spectrum with symmetry $\Sigma_1^{-1}=\Sigma_2$. Since the choice of the curve $\Sigma$ enjoys a certain degree of freedom, we will impose some more specific requirements later as needed for the analysis.

Then we get the following $\bar{\partial}$-Riemann-Hilbert problem.
\begin{dRH} \label{dRH2}
	$m^{(2)}(z)$ is a continuous vector function in $\mathbb{C}\setminus\{\Sigma\cup\mathcal{Z}\cup\overline{\mathcal{Z}^{-1}}\}$ that solves
	\begin{itemize}
		\item Jump condition:
		\begin{align}\label{jump-v2-sector}
		m^{(2)}_+(z)=m^{(2)}_-(z)V_2(z),\quad	V_2(z)=\begin{cases}
				\left(\begin{matrix}
					1&0\\
					R_1(z)\delta^2(z)e^{t\Phi(z)}&1
				\end{matrix}\right),&z\in\Sigma_1=\partial\Omega_1\cap D_-,\\[1.5em]
				\left(\begin{matrix}
					1&R_2(z)\delta^{-2}(z)e^{-t\Phi(z)}\\0&1
				\end{matrix}\right),&z\in\Sigma_2=\partial\Omega_2\cap D_+,\\[1.5em]
			   V_1(z),\quad &z\in\widehat{z_1z_2}.
			\end{cases}
		\end{align}
		\item Residue condition: It is the same as that of RHP \ref{RH2} with $m^{(1)}(z)$ replaced by $m^{(2)}(z)$ and $\delta(z)$ defined as \eqref{04.2}.
		\item $\bar{\partial}$ condition:
		\begin{equation}
			\bar\partial m^{(2)}(z)=m^{(2)}(z)\bar\partial\mathcal{R}(z).
		\end{equation}
		
		\item Symmetry:
		\begin{equation}
			m^{(2)}(z^{-1})=m^{(2)}(z)\sigma_1.
		\end{equation}
		
		\item Normalization:
		\begin{equation}
			m^{(2)}(0)=m^{(1)}(0).
		\end{equation}		
	\end{itemize}
\end{dRH}
If we consider the decomposition \eqref{03.029}, then $M^{out}(z)$ retains the same construction, but with the parameter $\delta(z)$ replaced by \eqref{04.2}. The construction of the remaining parts will be presented below.

\subsubsection{The Local Model $M^{in}(z)$}

In order to construct the local parametrix, we begin with selecting an appropriate neighborhood $U$ of the stationary phase point as
\begin{equation} \label{4-9}
	U=\left\{\rho e^{i\theta}\,\bigg|\, \rho\in\left(1-\epsilon_1,\frac{1}{1\!-\!\epsilon_1}\right),\,\,\theta\in\left(\theta_{0,t},2\pi\!-\!\theta_{0,t}\right)\right\}
\end{equation}
where
\begin{equation}\nonumber
	z_1=e^{i\theta_0},\quad z_2=e^{-i\theta_0},\quad\epsilon_1=\min\left\{|z_1+1|t^{\frac{1}{30}},|1+\zeta_k|/2\,\Big|\,\zeta_k\in\mathcal{Z}\right\}
\end{equation}
and $\theta_{0,t}$ satisfies
$$|e^{i\theta_{0,t}}+1|=|z_1+1|t^{\frac{1}{30}}.$$
And a particular feature of this choice is that
$$\mathcal{U}^{-1}=\mathcal{U},\quad \partial\mathcal{U}^{-1}=\partial\mathcal{U}.$$
Next, we consider the local parametrix inside the neighborhood. In neighborhood $\mathcal{U}$, we can expand the phase function near $z=-1$ as
\begin{equation} \label{04.10}
	t\Phi(z)
	=2t(1-\xi)(z+1)+t(1-\xi)(z+1)^2
	+t\left(1-\frac{2\xi}{3}\right)(z+1)^3
	+\mathcal{O}(t(z+1)^4).
\end{equation}
Considering a local M$\ddot{\text{o}}$bius transformation as
\begin{equation} \label{04.11}
	\zeta(z)=-it^{\frac{1}{3}}\frac{z+1}{z-1},
\end{equation}
with inverse transform
$$z(\zeta)=-\frac{1+it^{-1/3}\zeta}{1-it^{-1/3}\zeta}\, ,$$
by \eqref{4-9} and \eqref{02.37}, it holds that
\begin{equation} \label{04.20}
	\begin{cases}
		|\zeta(z)|\lesssim t^{\frac{1}{30}}, \quad &z\in \mathcal{U},\\
		|\zeta(z)|\asymp t^{\frac{1}{30}}, &z\in\partial\mathcal{U}.
	\end{cases}
\end{equation}
Then the each term in right side of \eqref{04.10} has following estimate
\begin{equation}
\begin{array}{l}
		2t(1-\xi)(z+1)=\dfrac{2i\hat{s}\zeta}{1-it^{-1/3}\zeta}
=2i\hat{s}\zeta+\mathcal{O}(t^{-1/3}|\hat{s}||\zeta|^2), \v\\
		t(1-\xi)(z+1)^2=\dfrac{2\hat{s}t^{-1/3}\zeta^2}{(1-it^{-1/3}\zeta)^2}
		=\mathcal{O}(t^{-1/3}|\hat{s}||\zeta|^2),\v\\
		t\left(1-\frac{2\xi}{3}\right)(z+1)^3
		=i\dfrac{8\left(1-\hat{s}t^{-2/3}\right)\zeta^3}{3(1-it^{-1/3}\zeta)^3}
		=i\dfrac83\zeta^3+\mathcal{O}(t^{-1/3}|\zeta|^4+t^{-2/3}|\hat{s}||\zeta|^3), \v\\
		\mathcal{O}\left(t(z+1)^4\right)=\mathcal{O}(t^{-1/3}|\zeta|^4)
	\end{array}
\end{equation}
where
\begin{equation}
	\hat{s}=2(\xi-1)t^{2/3}=\mathcal{O}(1).
\end{equation}
Hence there is
\begin{equation} \label{04.15}
	t\Phi(z)
	=i\left(\frac83\zeta^3+2\hat{s}\zeta\right)
	+\mathcal{O}\left(t^{-1/3}|\zeta|^4+t^{-1/3}|\hat{s}||\zeta|^2
	+t^{-2/3}|\hat{s}||\zeta|^3\right).
\end{equation}
And the transform \eqref{04.11} maps $\mathbb{T}$ to $\mathbb{R}$ and \eqref{02.37} shows that
$$-C<\hat{\zeta}_1<0<\hat{\zeta}_2=-\hat{\zeta}_1<C,\quad \hat{\zeta}_j=\zeta(z_j),\quad j=1,2,$$
when $0<(\xi-1)t^{2/3}<C$.
Hence for suitable chose of $\Sigma$, it can satisfies the following condition.
\begin{condition} For large enough $t>0$, it holds that:
	\begin{itemize}
		\item The jump condition \eqref{jump-v2-sector} in $\mathcal{U}$ under transform \eqref{04.11} comes to
		\begin{equation}
			V_U(\zeta)=V_2(z(\zeta))=\begin{cases}
				\begin{pmatrix}
					1&0\\
					R_1(z(\zeta))\delta^2(z(\zeta))e^{t\Phi(z(\zeta))}&1
				\end{pmatrix},\quad &\zeta\in \Sigma^{(1)}_1,\\[1.5em]
				\begin{pmatrix}
					1&0\\
					R_1(z(\zeta))\delta^2(z(\zeta))e^{t\Phi(z(\zeta))}&1
				\end{pmatrix},\quad &\zeta\in\Sigma^{(1)}_2,\\[1.5em]
				\begin{pmatrix}
					1&R_2(z(\zeta))\delta^{-2}(z(\zeta))e^{-t\Phi(z(\zeta))}\\
					0&1
				\end{pmatrix},\quad &\zeta\in\Sigma^{(1)}_3,\\[1.5em]
				\begin{pmatrix}
					1&R_2(z(\zeta))\delta^{-2}(z(\zeta))e^{-t\Phi(z(\zeta))}\\
					0&1
				\end{pmatrix},\quad &\zeta\in\Sigma^{(1)}_4,\\[1.5em]
				V_1(\zeta),\quad &\zeta\in[\hat{\zeta}_1,\hat{\zeta}_2],
			\end{cases}
		\end{equation}
		where
		\begin{equation}
			\begin{aligned}
				&\Sigma^{(1)}_1=\hat{\zeta}_2+e^{i\frac{\pi}{4}}(0,c_ut^{1/30}),\quad \Sigma^{(1)}_2=\hat{\zeta}_1+ e^{-i\frac{\pi}{4}}(-c_ut^{1/30},0)\\
				&\Sigma^{(1)}_3=\hat{\zeta}_2+ e^{i\frac{3\pi}{4}}(-c_ut^{1/30},0),\quad \Sigma^{(1)}_4=\hat{\zeta}_1+ e^{-i\frac{3\pi}{4}}(0,c_ut^{1/30}),
			\end{aligned}
		\end{equation}
		and $c_u$ is a positive constant corresponding to $\mathcal{U}$ and $\Sigma$.
		
		\item If $z(\hat{\zeta}_1- e^{-i\frac{\pi}{4}}c_ut^{1/30})\!=\!\rho_3e^{i\theta_5}(\rho_3<1)$, by calculation there is
		$$z(\hat{\zeta}_2+e^{i\frac{\pi}{4}}c_ut^{1/30})\!=\!\rho_3e^{-i\theta_5},\quad z(\hat{\zeta}_2-e^{i\frac{3\pi}{4}}c_ut^{1/30})\!=\!\rho^{-1}_3e^{-i\theta_5},\quad
z(\hat{\zeta}_1+e^{-i\frac{3\pi}{4}}c_ut^{1/30})\!=\!\rho^{-1}_3e^{i\theta_5}.$$
		Then $\Sigma$ satisfies
		$$\Sigma\setminus \mathcal{U}=\{\rho_3e^{i\theta}\,|\,\theta\in[-\theta_5,\theta_5]\}\cup\{\rho_3^{-1}e^{-i\theta}\,|\,\theta\in[-\theta_5,\theta_5]\}.$$

        \item There is a symmetry:
        $\left(\Sigma\setminus\mathcal{U}\right)^{-1}=\Sigma\setminus\mathcal{U}.$
	\end{itemize}
\end{condition}

\begin{figure}[!t]
	\centering
	{\scalebox{0.4}[0.4]{\includegraphics{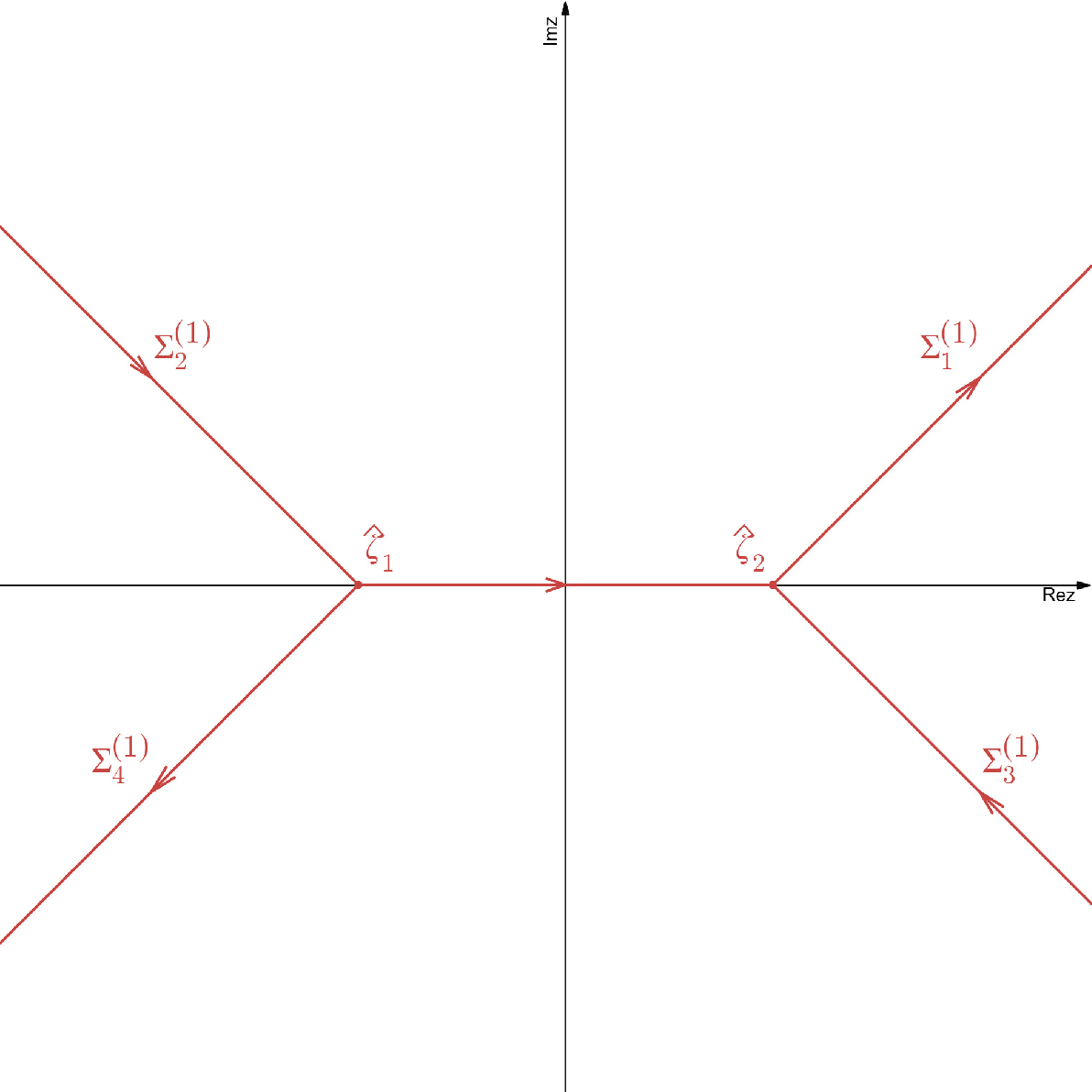}}}\hspace{-0.3in}
	\caption{The jump contour $ \Sigma^{(1)}=\cup_{j=1}^4\Sigma^{(1)}_j\cup[\hat{\zeta}_1,\hat{\zeta}_2]$.}	
	\label{Fig8}	
\end{figure}

To deal with the local behavior, we consider the follow Riemann-Hilbert problem on $\zeta$-plane with jump counter (see \figref{Fig8})
$$
	\Sigma^{(1)}=\cup_{j=1}^4\Sigma^{(1)}_j\cup[\hat{\zeta}_1,\hat{\zeta}_2].
$$

\begin{RH}\label{pmu}
	$M^{U}(\zeta,n,t)$ is an analytical matrix function on $\mathbb{C}\setminus\Sigma^{(1)}$ such that
	\begin{itemize}
		\item Jump condition:  $$M^{U}_+(\zeta)=M^{U}_-(\zeta)V_{U}(\zeta),\quad \zeta\in \Sigma^{(1)}.$$

	  \item Symmetry:
	  $$M^U(-\zeta)=\sigma_1M^{U}(\zeta)\sigma_1.$$
	
	  \item Normalization:
	  $$M^{U}(\zeta)=I+\mathcal{O}(\zeta^{-1}),\quad \zeta\to\infty.$$	
	\end{itemize}
\end{RH}
In view of the limiting behavior
\begin{equation}\nonumber
	\begin{cases}
		t\Phi(z)\to i\left(\frac83\zeta^3+2\hat{s}\zeta\right),\quad &z\in\mathcal{U},\\
		R_j(z)\to R(-1),\quad &z\in\mathcal{U},\\
		\zeta\to \infty,\quad &z\in\partial\mathcal{U},
	\end{cases}
\end{equation}
as $t\to +\infty$, the following Riemann-Hilbert problem, related to the asymptotics of the above $\mathbf{RHP}$ \ref{pmu}, is obtained.
\begin{RH} \label{RHP7}
	$M^{\infty}(\zeta,n,t)$ is an analytical matrix function on $\mathbb{C}\setminus\Sigma^{\infty}$ ($\Sigma^\infty$ defined in \eqref{4-19}) such that
	\begin{itemize}
		\item Jump condition:  $$M^{\infty}_+(\zeta)=M^{\infty}_-(\zeta)V_{\infty}(\zeta),\quad \zeta\in \Sigma^{\infty},$$
		where
		\begin{equation}
			V_\infty(\zeta)=\begin{cases}
				\begin{pmatrix}
					1&0\\
					R(-1)\delta^2(-1)e^{i\left(\frac83\zeta^3+2\hat{s}\zeta\right)}&1
				\end{pmatrix},\quad &\zeta\in \Sigma^{\infty}_1,\\[1.5em]
				\begin{pmatrix}
					1&0\\
					R(-1)\delta^2(-1)e^{i\left(\frac83\zeta^3+2\hat{s}\zeta\right)}&1
				\end{pmatrix},\quad &\zeta\in\Sigma^{\infty}_2,\\[1.5em]
				\begin{pmatrix}
					1&R(-1)\delta^{-2}(-1)e^{-i\left(\frac83\zeta^3+2\hat{s}\zeta\right)}\\
					0&1
				\end{pmatrix},\quad &\zeta\in\Sigma^{\infty}_3,\\[1.5em]
				\begin{pmatrix}
					1&R(-1)\delta^{-2}(-1)e^{-i\left(\frac83\zeta^3+2\hat{s}\zeta\right)}\\
					0&1
				\end{pmatrix},\quad &\zeta\in\Sigma^{\infty}_4,\\[1.5em]
				\begin{pmatrix}
					1-|R(-1)|^2&-R(-1)\delta^{-2}(-1)e^{-i\left(\frac83\zeta^3+2\hat{s}\zeta\right)}\\[0.5em]
					R(-1)\delta^{2}(-1)e^{i\left(\frac83\zeta^3+2\hat{s}\zeta\right)}&1
				\end{pmatrix},\quad &\zeta\in[\hat{\zeta}_1,\hat{\zeta}_2],
			\end{cases}
		\end{equation}
	    and
	   \begin{equation} \label{4-19}
	   	\begin{aligned}
	   		&\Sigma^{\infty}=\cup_{j=1}^4\Sigma^{\infty}_j\cup[\hat{\zeta}_1,\hat{\zeta}_2],\\
	   		&\Sigma^{\infty}_1=\hat{\zeta}_2+e^{i\frac{\pi}{4}}(0,+\infty),\quad \Sigma^{\infty}_2=\hat{\zeta}_1+ e^{-i\frac{\pi}{4}}(-\infty,0),\\
	   		&\Sigma^{\infty}_3=\hat{\zeta}_2+ e^{i\frac{3\pi}{4}}(-\infty,0),\quad \Sigma^{\infty}_4=\hat{\zeta}_1+ e^{-i\frac{3\pi}{4}}(0,+\infty).
	   	\end{aligned}
	   \end{equation}
		
		\item Symmetry:
		$$M^\infty(-\zeta)=\sigma_1M^{\infty}(\zeta)\sigma_1.$$
		
		\item Normalization:
		$$M^{\infty}(\zeta)=I+\mathcal{O}(\zeta^{-1}),\quad \zeta\to\infty.$$	
	\end{itemize}
\end{RH}

In what follows, we will estimate the error between $M^U$ and $M^\infty$. By decomposing the jump matrix as follows:
\begin{equation}
	\begin{aligned}
		&V_U(\zeta)=(I-w_-(\zeta))^{-1}(I+w_+(\zeta)),\\
		&V_\infty(\zeta)=(I-\bar{w}_-(\zeta))^{-1}(I+\bar{w}_+(\zeta)),
	\end{aligned}
\end{equation}
where
\begin{align}
		\notag	&w_+(\zeta)=\begin{cases}
			\begin{pmatrix}
				0&0\\
				R_1(z(\zeta))\delta^2(z(\zeta))e^{t\Phi(z(\zeta))}&0
			\end{pmatrix},\quad &\zeta\in\cup_{j=1}^2\Sigma^{(1)}_j\cup[\hat{\zeta}_1,\hat{\zeta}_2],\\[1.5em]
			0,\quad &else,
		\end{cases}\\[1em]
\notag	&w_-(\zeta)=\begin{cases}\begin{pmatrix}
		0&-R_2(z(\zeta))\delta^{-2}(z(\zeta))e^{-t\Phi(z(\zeta))}\\
		0&0
	\end{pmatrix},\quad &\zeta\in [\hat{\zeta}_1,\hat{\zeta}_2],\\[1.5em]
   \begin{pmatrix}
   	0&R_2(z(\zeta))\delta^{-2}(z(\zeta))e^{-t\Phi(z(\zeta))}\\
   	0&0
   \end{pmatrix},&\zeta\in \cup_{j=3}^4\Sigma^{(1)}_j\\[1.5em]
     0,\quad &else.
   \end{cases}\\[1em]
  \notag  &\bar{w}_+(\zeta)=\begin{cases}
    	\begin{pmatrix}
    		0&0\\
    		R(-1)\delta^2(-1)e^{i\left(\frac83\zeta^3+2\hat{s}\zeta\right)}&0
    	\end{pmatrix},\quad &\zeta\in\cup_{j=1}^2\Sigma^{\infty}_j\cup[\hat{\zeta}_1,\hat{\zeta}_2],\\
    	0,\quad &else,
    \end{cases}\\[1em]
  \notag  &\bar{w}_-(\zeta)=\begin{cases}\begin{pmatrix}
    		0&-R(-1)\delta^{-2}(-1)e^{-i\left(\frac83\zeta^3+2\hat{s}\zeta\right)}\\
    		0&0
    	\end{pmatrix},\quad &\zeta\in[\hat{\zeta}_1,\hat{\zeta}_2],\\[1.5em]
        \begin{pmatrix}
        	0&R(-1)\delta^{-2}(-1)e^{-i\left(\frac83\zeta^3+2\hat{s}\zeta\right)}\\
        	0&0
        \end{pmatrix},\quad &\zeta\in\cup_{j=3}^4\Sigma^{\infty}_j,\\[1.5em]
    	0,\quad &else,
    \end{cases}
\end{align}
we can define the following Cauchy-type integral operators:
\begin{equation} \label{4-23}
	\begin{aligned}
		&\bar{C}_1[f]=C_+^{\Sigma^\infty}(fw_-)+C_-^{\Sigma^\infty}(fw_+),\quad \bar{C}_2[f]=C_+^{\Sigma^\infty}(f\bar{w}_-)+C_-^{\Sigma^\infty}(f\bar{w}_+),\\
		&C^{\Sigma^\infty}_\pm [f](\zeta):=\lim\limits_{\zeta'\to\zeta,\,\zeta'\text{on}\,\pm\, \text{side of}\, \Sigma^\infty }\frac{1}{2\pi i}\int_{\Sigma^\infty}\dfrac{f(s)ds}{s-\zeta'}.
	\end{aligned}
\end{equation}
The matrices $w_\pm,\bar{w}_\pm$ and these two operators satisfy:
\begin{proposition} \label{Pro9}
	For enough large $t>0$, it holds that
	\begin{equation}
		w_\pm,\bar{w}_\pm \in L^1(\Sigma^\infty)\cap L^2(\Sigma^\infty)\cap L^\infty(\Sigma^\infty).
	\end{equation}
	And as $t\to +\infty$, we can obtain that
	\begin{equation} \label{4-24}
		\|\bar{C}_1-\bar{C}_2\|_{L^2(\Sigma^\infty)\to L^2(\Sigma^\infty)}\lesssim t^{-\frac{1}{6}}.	\end{equation}
\end{proposition}

\v\noindent {\bf Proof.} Noting that exist $c_\Sigma>0$ such that
$$\begin{cases}
	|e^{i(\frac{8}{3}\zeta^3+2\hat{s}\zeta)}|\lesssim e^{-c_\Sigma|\zeta|^3},\quad &\zeta\in\cup_{j=1}^2\Sigma^{\infty}_j,\\[0.5em]
	|e^{-i(\frac{8}{3}\zeta^3+2\hat{s}\zeta)}|\lesssim e^{-c_\Sigma|\zeta|^3},\quad &\zeta\in\cup_{j=3}^4\Sigma^{\infty}_j,
\end{cases}$$
we can get
$$\bar{w}_\pm\in L^1(\Sigma^\infty)\cap L^2(\Sigma^\infty)\cap L^\infty(\Sigma^\infty).$$
Recalling $R\!\in\! H^{1}$, \eqref{04.10} and $\eqref{04.11}$ lead to
\begin{equation} \label{04.018}
	\begin{aligned}
		&\left|R_1(z(\zeta))\delta^{2}(z(\zeta))-R(-1)\delta^{2}(-1)\right|\lesssim t^{-\frac{1}{6}}|\zeta|^{\frac{1}{2}},\quad \zeta\in\cup_{j=1}^2\Sigma^{(1)}_j\cup[\hat{\zeta}_1,\hat{\zeta}_2],\\
		&\left|R_2(z(\zeta))\delta^{-2}(z(\zeta))-R(-1)\delta^{-2}(-1)\right|\lesssim t^{-\frac{1}{6}}|\zeta|^{\frac{1}{2}},\quad \zeta\in\cup_{j=3}^4\Sigma^{(1)}_j\cup[\hat{\zeta}_1,\hat{\zeta}_2].
	\end{aligned}
\end{equation}
Secondly, \eqref{04.15} implies that
\begin{equation} \label{04.019}
	\begin{aligned}
		&\left|R_1(z(\zeta))\delta^2(z(\zeta))e^{t\Phi}-R(-1)\delta^2(-1)e^{i\left(\frac83\zeta^3+2\hat{s}\zeta\right)}\right|\\
		&\leq\left|e^{i\left(\frac83\zeta^3+2s\zeta\right)}\right|\left|R_1(z(\zeta))\delta^2(z(\zeta))e^{\left(t\Phi-i\left(\frac83\zeta^3+2s\zeta\right)\right)}-R(-1)\delta^2(-1)\right|\\
		&\lesssim\begin{cases}
			 e^{-c_\Sigma|\zeta|^3}\left(t^{-\frac{1}{3}}|\zeta|^4+t^{-\frac{1}{6}}|\zeta|^{\frac{1}{2}}\right),\quad &\zeta\in \cup_{j=1}^{2}\Sigma^{(1)}_j,\\[0.5em]
			 t^{-\frac{1}{3}}|\zeta|^4+t^{-\frac{1}{6}}|\zeta|^{\frac{1}{2}},\quad &\zeta\in [\hat{\zeta}_1,\hat{\zeta}_2],
		\end{cases}
	\end{aligned}
\end{equation}
and
\begin{equation}
	\begin{aligned}
		&\left|R_2(z(\zeta))\delta^{-2}(z(\zeta))e^{-t\Phi}-R(-1)\delta^{-2}(-1)e^{-i\left(\frac83\zeta^3+2\hat{s}\zeta\right)}\right|\\
		\lesssim& \begin{cases}
			e^{-c_\Sigma|\zeta|^3}\left(t^{-\frac{1}{3}}|\zeta|^4+t^{-\frac{1}{6}}|\zeta|^{\frac{1}{2}}\right),\quad &\zeta\in \cup_{j=3}^{4}\Sigma^{(1)}_j,\\[0.5em]
			t^{-\frac{1}{3}}|\zeta|^4+t^{-\frac{1}{6}}|\zeta|^{\frac{1}{2}},\quad &\zeta\in [\hat{\zeta}_1,\hat{\zeta}_2].
		\end{cases}
	\end{aligned}
\end{equation}
Finally we can get
\begin{equation} \label{4-28}
	|w_\pm-\bar{w}_\pm|\lesssim
	\begin{cases}
		 t^{-\frac{1}{6}},\quad &\zeta\in[\hat{\zeta}_1,\hat{\zeta}_2],\\[0.5em]
		 e^{-c_\Sigma|\zeta|^3}\left(t^{-\frac{1}{3}}|\zeta|^4+t^{-\frac{1}{6}}|\zeta|^{\frac{1}{2}}\right),\quad &\zeta\in\cup_{j=1}^4{\Sigma^{(1)}_j},
	\end{cases}
\end{equation}
and
\begin{equation} \label{4-29}
	\begin{aligned}
		|w_\pm-\bar{w}_\pm|&\lesssim\begin{cases}
			\left|R(-1)\delta^2(-1)e^{i\left(\frac{8}{3}\zeta^3+2\hat{s}\zeta\right)}\right|,\quad \zeta\in\hat{\zeta}_2+e^{i\frac{\pi}{4}}[c_ut^{1/30},+\infty),\\[0.5em]
			\left|R(-1)\delta^2(-1)e^{i\left(\frac{8}{3}\zeta^3+2\hat{s}\zeta\right)}\right|,\quad \zeta\in\hat{\zeta}_1+e^{i\frac{3\pi}{4}}(-\infty,-c_ut^{1/30}],\\[0.5em]
			\left|R(-1)\delta^{-2}(-1)e^{-i\left(\frac{8}{3}\zeta^3+2\hat{s}\zeta\right)}\right|,\quad \zeta\in\hat{\zeta}_2+e^{-i\frac{\pi}{4}}[c_ut^{1/30},+\infty),\\[0.5em]
			\left|R(-1)\delta^{-2}(-1)e^{-i\left(\frac{8}{3}\zeta^3+2\hat{s}\zeta\right)}\right|,\quad \zeta\in\hat{\zeta}_2+e^{-i\frac{3\pi}{4}}(-\infty,-c_ut^{1/30}],
		\end{cases}\\
		&\lesssim t^{-\frac{1}{3}}|\zeta|^{10}e^{-c_\Sigma|\zeta|^3},\quad \zeta\in\Sigma^\infty\setminus\Sigma^{(1)}.
	\end{aligned}
\end{equation}
Hence
$$\|w_\pm-\bar{w}_\pm\|_{L^1(\Sigma^\infty)\cap L^2(\Sigma^\infty)\cap L^\infty(\Sigma^\infty)}\lesssim t^{-1/6}$$
which leads to
$$w_\pm\in L^1(\Sigma^\infty)\cap L^2(\Sigma^\infty)\cap L^\infty(\Sigma^\infty)$$
for large enough $t>0$.
Combing the definition of $\bar{C}_1$ and $\bar{C}_2$, we can directly get \eqref{4-24}.  $\hfill\square$

\v Due to \cite{DeiftZhou1995} and the Theorem 5.10 in \cite{Lenells2018}, we know that \textbf{RHP} \ref{RHP7} has the unique solution and operator $1_d\!-\!\bar{C}_2: L^2(\Sigma^\infty)\to L^2(\Sigma^\infty)$ is Fredholm with Fredholm index zero, which implies $1_d\!-\!\bar{C}_2$ is bijective and
\begin{equation} \nonumber
	\|(1_d-\bar{C}_2)^{-1}\|_{L^2(\Sigma^\infty)\to L^2(\Sigma^\infty)}<\infty.
\end{equation}
Hence from
$$(1_d-\bar{C}_1)^{-1}=(1_d-\bar{C}_2)^{-1}\left(1_d-(\bar{C}_1-\bar{C}_2)(1_d-\bar{C}_2)^{-1}\right)^{-1}$$
and \eqref{4-24}, it holds that $(1_d-\bar{C}_1)^{-1}$ exists and
\begin{equation}\nonumber
	\|(1_d-\bar{C}_1)^{-1}\|_{L^2(\Sigma^\infty)\to L^2(\Sigma^\infty)}<\infty.
\end{equation}
Therefore by Beals-Coifman theorem\cite{BealsCoifman1984}, we can give out
\begin{equation}
	\begin{aligned}
		&M^U(\zeta)=I+\frac{1}{2\pi i}\int_{\Sigma^\infty}\dfrac{(1_d-\bar{C}_1)^{-1}I(s)(w_+(s)+w_-(s))}{s-\zeta}ds,\\
		&M^\infty(\zeta)=I+\frac{1}{2\pi i}\int_{\Sigma^\infty}\dfrac{(1_d-\bar{C}_2)^{-1}I(s)(\bar{w}_+(s)+\bar{w}_-(s))}{s-\zeta}ds,
	\end{aligned}
\end{equation}
with expansion at $\zeta=\infty$ as
\begin{equation}
	\begin{aligned}
		&M^U(\zeta)=I+\frac{M^U_1}{\zeta}+\mathcal{O}(\zeta^{-2}),\\
		&M^\infty(\zeta)=I+\frac{M^\infty_1}{\zeta}+\mathcal{O}(\zeta^{-2}),
	\end{aligned}
\end{equation}
where
\begin{equation}
	\begin{aligned}
		M^U_1=-\frac{1}{2\pi i}\int_{\Sigma^\infty}(1_d-\bar{C}_1)^{-1}I(s)(w_+(s)+w_-(s))ds,\\
		M^\infty_1=-\frac{1}{2\pi i}\int_{\Sigma^\infty}(1_d-\bar{C}_2)^{-1}I(s)(\bar{w}_+(s)+\bar{w}_-(s))ds.
	\end{aligned}
\end{equation}
Based on \eqref{4-24}\eqref{4-28}\eqref{4-29}, we obtain that
\begin{equation} \label{4-33}
	\begin{aligned}
		\left|M^U_1-M^\infty_1\right|&\lesssim\left|\int_{\Sigma^\infty}\left[(1_d-\bar{C}_1)^{-1}-(1_d-\bar{C}_2)^{-1}\right]I(s)\left(\bar{w}_+(s)+\bar{w}_-(s)ds\right)\right|\\
		&+\left|\int_{\Sigma^\infty}(1_d-\bar{C}_1)^{-1}I(s)\left[\left(w_+(s)-\bar{w}_+(s)\right)+\left(w_-(s)-\bar{w}_-(s)\right)\right]ds\right|\\
		&\overset{\textcircled{1}}{\leq} \left|\int_{\Sigma^\infty}\left[(1_d-\bar{C}_1)^{-1}(\bar{C}_1-\bar{C}_2)(1_d-\bar{C}_2)^{-1}\right]I(s)\left(\bar{w}_-(s)+\bar{w}_+(s)\right)ds\right|\\
		&+\left|\int_{\Sigma^\infty}(1_d-\bar{C}_1)^{-1}\bar{C}_1I(s)\left[\left(w_+(s)-\bar{w}_+(s)\right)+\left(w_-(s)-\bar{w}_-(s)\right)\right]ds\right|\\
		&+\left|\int_{\Sigma^\infty}\left[\left(w_+(s)-\bar{w}_+(s)\right)+\left(w_-(s)-\bar{w}_-(s)\right)\right]ds\right|\\
		&\lesssim\left|\int_{\Sigma^\infty}\left[(1_d-\bar{C}_1)^{-1}(\bar{C}_1-\bar{C}_2)(1_d-\bar{C}_2)^{-1}\right]I(s)\left(\bar{w}_-(s)+\bar{w}_+(s)\right)ds\right|\\
		&+\left|\int_{\Sigma^\infty}(1_d-\bar{C}_1)^{-1}\bar{C}_1I(s)\left[\left(w_+(s)-\bar{w}_+(s)\right)+\left(w_-(s)-\bar{w}_-(s)\right)\right]ds\right|+t^{-\frac{1}{6}}\\
		&\overset{\textcircled{2}}{\lesssim} \left|\int_{\Sigma^\infty}\left[(1_d-\bar{C}_1)^{-1}(\bar{C}_1-\bar{C}_2)(1_d-\bar{C}_2)^{-1}\right]I(s)\left(\bar{w}_-(s)+\bar{w}_+(s)\right)ds\right|\\
		&+\left(\|w_-\|_{L^2(\Sigma^\infty)}+\|w_+\|_{L^2(\Sigma^\infty)}\right)\left(\|w_--\bar{w}_-\|_{L^2(\Sigma^\infty)}+\|w_+-\bar{w}_+\|_{L^2(\Sigma^\infty)}\right)+t^{-\frac{1}{6}}\\
		&\lesssim\|(1_d-\bar{C}_1)^{-1}(\bar{C}_1-\bar{C}_2)(1_d-\bar{C}_2)^{-1}I\|_{L^2(\Sigma^\infty)}\left(\|\bar{w}_-\|_{L^2(\Sigma^\infty)}+\|\bar{w}_+\|_{L^2(\Sigma^\infty)}\right)+t^{-\frac{1}{6}}\\
		&\overset{\textcircled{3}}{\lesssim} t^{-\frac{1}{6}}.
	\end{aligned}
\end{equation}
In \eqref{4-33}, \textcircled{1} comes from
\begin{align*}
	&(1_d-\bar{C}_1)^{-1}-(1_d-\bar{C}_2)^{-1}=(1_d-\bar{C}_1)^{-1}(\bar{C}_1-\bar{C}_2)(1_d-\bar{C}_2)^{-1},\\
	&(1_d-\bar{C}_1)^{-1}=(1_d-\bar{C}_1)^{-1}\bar{C}_1+1_d.
\end{align*}
\textcircled{2} is the consequence of Schwarz’s inequality and the boundedness of $\|(1_d-\bar{C}_1)^{-1}\|_{L^2(\Sigma^\infty)}$.
Recalling \proref{Pro9}, there is
\begin{equation}
	\begin{aligned}
		&\,\,\quad\|(1_d-\bar{C}_1)^{-1}(\bar{C}_1-\bar{C}_2)(1_d-\bar{C}_2)^{-1}I\|_{L^2(\Sigma^\infty)}\\
		&=\|(1_d-\bar{C}_1)^{-1}(\bar{C}_1-\bar{C}_2)I+(1_d-\bar{C}_1)^{-1}(\bar{C}_1-\bar{C}_2)(1_d-\bar{C}_2)^{-1}\bar{C}_2I\|_{L^2(\Sigma^\infty)}\\
		&\lesssim \|(\bar{C}_1-\bar{C}_2)I\|_{L^2(\Sigma^\infty)}+\|(\bar{C}_1-\bar{C}_2)\|_{L^2(\Sigma^\infty)}\|\bar{C}_2I\|_{L^2(\Sigma^\infty)}\\
		&\lesssim \|(w_--\bar{w}_-)+(w_+-\bar{w}_+)\|_{L^2(\Sigma^\infty)}+\|(\bar{C}_1-\bar{C}_2)\|_{L^2(\Sigma^\infty)\to L^2(\Sigma^\infty)}\|\bar{w}_-+\bar{w}_+\|_{L^2(\Sigma^\infty)}\\
		&\lesssim t^{-\frac{1}{6}},
	\end{aligned}
\end{equation}
which implies \textcircled{3}.
Finally we get
\begin{equation} \label{4-36}
	|M^U_1-M^\infty_1|\lesssim t^{-\frac{1}{6}}.
\end{equation}
 In view of $$\delta(z^{-1})=\delta^{-1}(z),$$ after a similar argue in section 5 of \cite{DeiftZhou1993}, $M^{\infty}$ matches a Painlev\'{e} II model $M^P(\zeta;\bar{p},\bar{q},\bar{r})$ in \textbf{Appendix} \ref{B} with
$$\bar{p}=-R(-1),\quad \bar{q}=R(-1),\quad \bar{r}=0,$$
and
\begin{equation} \label{4-37}
	M_1^\infty=M^P_1(\hat{s};-R(-1),R(-1),0),
\end{equation}
where $M_1^P(\hat{s})$ is defined as \eqref{posee}.

Finally, We may therefore construct $M^{in}$ as follows:
\begin{equation} \label{04.015}
	M^{in}(z)=\begin{cases}
		M^U(\zeta(z)),\quad &z\in \mathcal{U},\\[0.5em]
		I,\quad &else.
	\end{cases}
\end{equation}
Hence there is following properties:
\begin{itemize}
	\item For transform \eqref{04.11}, the only possible singular point is $z=1\notin\mathcal{U}$, hence $M^{in}(z)$ is analytical in $\mathcal{U}$.
	
	\item Noticing that $$\zeta(z^{-1})=-\zeta(z),$$ the symmetry of $M^U$ leads to that
	\begin{equation} \label{04.19}
		M^{in}(z^{-1})=\sigma_1M^{in}(z)\sigma_1.
	\end{equation}

    \item As $t\to +\infty$,
    $\zeta(z)\to \infty,\quad z\in\partial\mathcal{U},$
    then \eqref{4-36} and \eqref{4-37} imply that
    \begin{equation} \label{04.22}
    	\begin{aligned}
    		M^{in}(z)=I+\frac{1}{\zeta(z)}M^U_1+\mathcal{O}\left(\frac{1}{\zeta(z)^2}\right)
    		=I+it^{-\frac{1}{3}}\frac{z-1}{z+1}M_1^{P}(s)+\mathcal{O}\left(t^{-\frac{1}{2}}\right),\quad z\in\partial \mathbf{U}.
    	\end{aligned}
    \end{equation}
\end{itemize}

\subsubsection{The $\bar{\partial}$-Vanishing Component $E(z)$ of the Error Term}

\begin{figure}[!t]
	\centering
	{\scalebox{0.4}[0.4]{\includegraphics{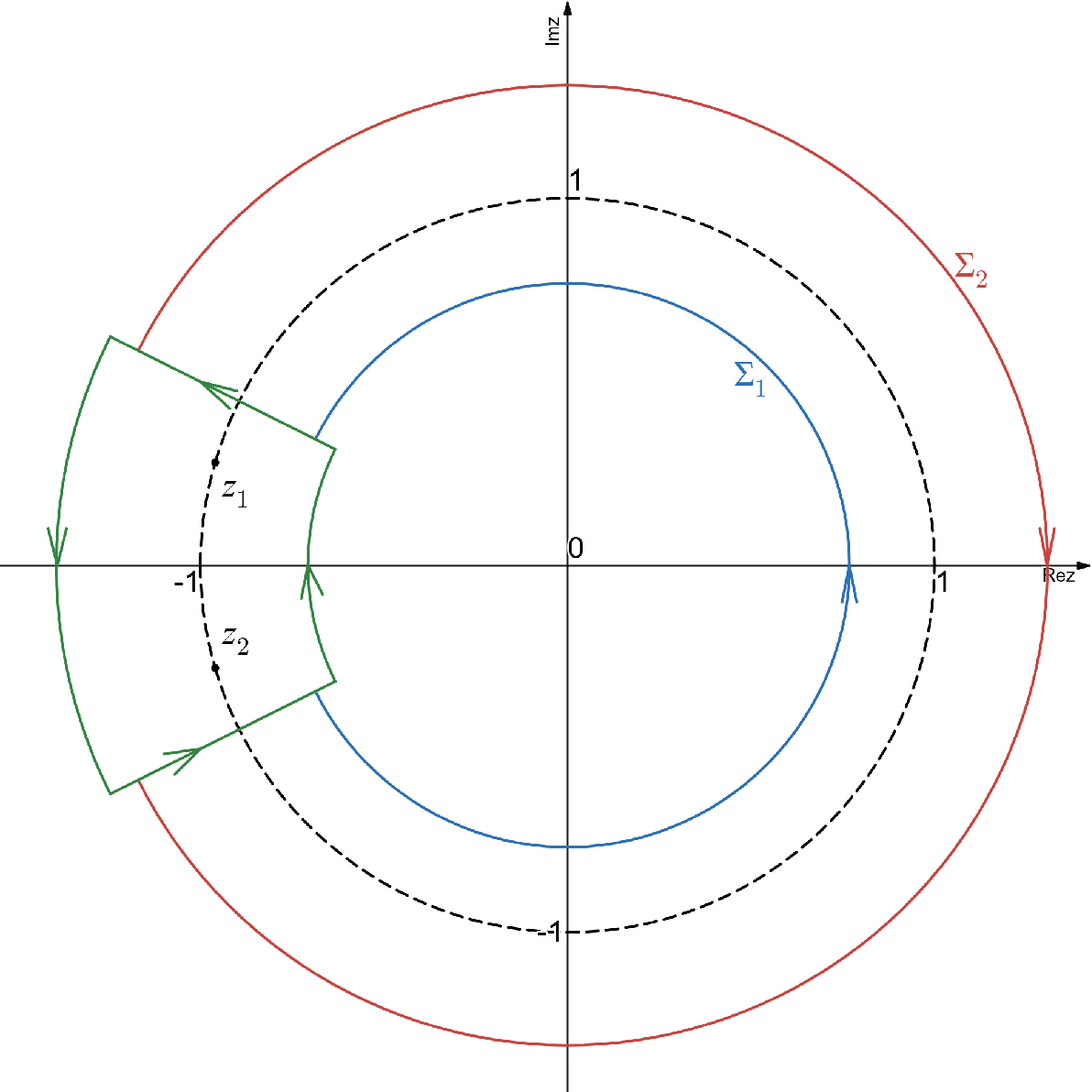}}}\hspace{-0.3in}
	\caption{The jump contour $\Sigma_E:=(\Sigma\setminus \mathcal{U})\cup \partial \mathcal{U}$.}	
	\label{Fig9}	
\end{figure}

In this section, we will focus on the $\bar{\partial}-$vanishing component of error term $m^{(2)}\big(M^{out}M^{in}\big)^{-1}$ with jump on counter (see \figref{Fig9})
 $$\Sigma_E:=(\Sigma\setminus \mathcal{U})\cup \partial \mathcal{U}$$
which satisfies the following Riemann-Hilbert problem.

\begin{RH}  \label{RHP5}
	$E(z)$ is an invertible analytical matrix function in $\mathbb{C}\setminus\Sigma_E$ that solves
	\begin{itemize}
		\item Jump condition:
		\begin{equation}  \label{04.25}
			E_+(z)=E_-(z)\big(M^{out}\big)V_E(z)\big(M^{out}\big)^{-1},\qquad	\begin{aligned}
				V_E&=\begin{cases}
					V_2(z), \quad &z\in\Sigma\setminus \mathcal{U},\\[0.5em]
					M_+^{in}(z)^{-1},\quad &z\in\partial \mathbf{U}.
				\end{cases}\\
			\end{aligned}
		\end{equation}
		
		\item Symmetry:
		\begin{equation} \label{04.26}
			E(z^{-1})=\sigma_1E(z)\sigma_1.
		\end{equation}
		
		\item Normalization:
		\begin{equation} \label{04.27}
			E(0)\begin{pmatrix}
				1\\0
			\end{pmatrix}=\begin{pmatrix}
				1\\0
			\end{pmatrix}.
		\end{equation}
		
	\end{itemize}
\end{RH}
Note that exist $c>0$ such that
\begin{equation}
	|V_E-I|=|V_2-I|\lesssim e^{-ct},\quad z\in\Sigma\setminus U.
\end{equation}
secondly, from \eqref{04.20} and \eqref{04.22}, there is
\begin{equation}
	|V_E-I|\lesssim |\zeta(z)|^{-1}\lesssim t^{-\frac{1}{30}},\quad z\in\partial U.
\end{equation}
Therefore we have
\begin{equation} \label{04.31}
	|V_E-I|\lesssim t^{-\frac{1}{30}},\quad z\in \Sigma_E.
\end{equation}
Following the definition \eqref{03.55} about operator $C_E$ in \sectionref{section3.3}, we adopt the same notation, with the understanding that their meanings are now those specified in this section. Based on \eqref{04.31} and boundedness of $M^{out}$, it follows that
\begin{equation}
	\left\|C_E\right\|_{L^2(\Sigma_E)}\lesssim \left\|V_E-I\right\|_{L^\infty(\Sigma_E)}\lesssim t^{-\frac{1}{30}},
\end{equation}
which implies that $1_d-C_E$ is invertible and bounded for sufficiently large t. Hence the solution of RHP \ref{RHP5} can be expressed as
\begin{equation}
	E(z)=I+\int_{\Sigma_E}\bar{w}^E(s)M^{out}(s)\left(V_E(s)-I\right)M^{out}(s)^{-1}G(s,z),
\end{equation}
where $\bar{w}^E(s)$ denotes
\begin{equation} \label{04.34}
	\begin{aligned}
		\bar{w}^E(z)&=I+\int_{\Sigma_E}(1_d-C_E)^{-1}(I)(s)M^{out}(s)\left(V_E-I\right)M^{out}(s)^{-1}G(s,z)\\
		&=I+(1_d-C_E)^{-1}C_E(I)(z)
	\end{aligned}
\end{equation}
Before deal with $E(z)$, we estimate $\bar{w}^E(z)$ on $z=-1$ as
\begin{equation} \label{04.35}
	\begin{aligned}
		\bar{w}^E(-1)-I&=\int_{\Sigma\setminus \mathcal{U}}+\int_{\partial \mathcal{U}}(1_d-C_E)^{-1}(I)(s)M^{out}(s)\left(V_E-I\right)M^{out}(s)^{-1}G(s,-1)\\
		&\lesssim \int_{\partial \mathcal{U}}(1_d-C_E)^{-1}(I)(s)M^{out}(s)\left(V_E-I\right)M^{out}(s)^{-1}G(s,-1) +\mathcal{O}(e^{-ct})\\
		&\leq \left\|C_G\right\|_{L^2(\Sigma_E)}\left\|(1_d-C_E)^{-1}I\right\|_{L^2(\Sigma_E)}l\left(\partial \mathcal{U}\right)^{\frac{1}{2}}\left\|V_E-I\right\|_{L^\infty(\Sigma_E)}\\
		&\lesssim t^{-\left(\frac{3}{20}+\frac{1}{30}\right)}=t^{-\frac{11}{60}}
	\end{aligned}
\end{equation}
where $\ell(A)$ denotes the length of set $A$ and $C_G$ is Cauchy operator
\begin{equation}
	C_G(f)(z)=\int_{\Sigma_E}f(s)G(s,z).
\end{equation}
Next we can rewrite $E(z)$ as
\begin{equation}
	\begin{aligned}
		E(z)=I +  \int_{\partial U}M^{out}(s)\left(V_E(s)-I\right)M^{out}(s)^{-1}G(s,z)+ I_1+I_2+I_3,
	\end{aligned}
\end{equation}
where
\begin{equation} \label{04.37}
	\begin{aligned}
		I_1&=\int_{\Sigma\setminus U}M^{out}(s)\left(V_E(s)-I\right)M^{out}(s)^{-1}G(s,z)\\
		I_2&=\int_{\partial U}\left(\bar{w}^E(s)-I\right)M^{out}(s)(V_E(s)-I)M^{out}(s)^{-1}G(s,z)\\
		I_3&=\int_{\Sigma\setminus U}\left(\bar{w}^E(s)-I\right)M^{out}(s)(V_E(s)-I)M^{out}(s)^{-1}G(s,z).\\
	\end{aligned}
\end{equation}
By the boundedness of $M^{out}$, the first and third terms in \eqref{04.37} can be estimate as follow
\begin{equation}
	\begin{aligned}
		|I_1|,|I_3|\lesssim\mathcal{O}(e^{-ct}).
	\end{aligned}
\end{equation}
From the Cauchy's integral formula and \eqref{04.35} \eqref{04.22}, we have
\begin{equation}
	\begin{aligned}
		|I_2|\lesssim |\bar{w}^E(-1)-I||M^{out}(1)||V_E(-1)-I||M^{out}(-1)^{-1}|
		\lesssim t^{-\frac{11}{60}-\frac{1}{3}}=t^{-\frac{31}{60}}.
	\end{aligned}
\end{equation}
Therefore \eqref{04.22} \eqref{03.56} and Cauchy's integral formula lead to as $z\to 0$,
\begin{equation}
	\begin{aligned}
		E(z)&=I+\int_{\partial U}M^{out}(s)\left(V_E(s)-I\right)M^{out}(s)^{-1}G(s,z)+\mathcal{O}(t^{-\frac{1}{2}})\\
		&=I+2it^{-\frac{1}{3}}M^{out}(-1)M_1^{in}M^{out}(-1)^{-1}\begin{pmatrix}
			1&0\\
			0&0
		\end{pmatrix}\\
		&\qquad-2it^{-\frac{1}{3}}\dfrac{1}{1+z}M^{out}(-1)M_1^{in}M^{out}(-1)^{-1}+\mathcal{O}(t^{-\frac{2}{3}}+t^{-\frac{1}{2}})\\
	    &=I+2it^{-\frac{1}{3}}M^{out}(-1)M_1^{in}M^{out}(-1)^{-1}\begin{pmatrix}
	    	1&0\\
	    	0&0
	    \end{pmatrix}\\
	    &\qquad-2it^{-\frac{1}{3}}\dfrac{1}{1+z}M^{out}(-1)M_1^{in}M^{out}(-1)^{-1}+\mathcal{O}(t^{-\frac{1}{2}}).\\
	\end{aligned}
\end{equation}
where
\begin{equation}
	M^{in}_1=M^P_1\left(\hat{s};-R(-1),R(-1),0\right).
\end{equation}

\subsubsection{The $\bar{\partial}$-Part $m^{D}(z)$ of the Error Term}  \label{section4.3}
As discussion above, we can get the construction of $M^{out} and M^{in}$ together with existence and uniqueness of $E(z)$.
Hence from \eqref{03.029}, $m^D(z)$
exists uniquely and solves the $\bar{\partial}$-problem \ref{dbar1} with $\mathcal{R}(z)$ redefined as \eqref{04.3} and $E(z),M^{out}(z),M^{in}(z)$ redefined in section \ref{section4}.
Next we focus on estimating the norm of operator $\mathcal{S}:L^{\infty}(\mathbb{C})\mapsto L^{\infty}(\mathbb{C})$.

\begin{proposition}
	Define the integral operator $S$ as \eqref{03.75}  with $\mathcal{R}(z)$ redefined as \eqref{04.3} and $E(z),M^{out}(z),M^{in}(z)$ redefined in section \ref{section4}.
	If $R(z)\in H^1$, then $\mathcal{S}$ is bounded on $L^\infty(\mathbb{C})$ and
	\begin{align}
		\|\mathcal{S}\|_{L^\infty(\mathbb{C})}\lesssim t^{-\frac{1}{6}}
	\end{align}
	as $t\to +\infty$.
\end{proposition}
\v\noindent {\bf Proof.}	Recalling that $\bar{\partial}R_D$ is supported on $\bigcup_{k=1}^2\Omega_k$ as \figref{Fig4} and that the discrete spectrum of RH problem \ref{RHP1}-\ref{RHP4} is away from $\bigcup_{k=1}^2\Omega_k$, we obtain that $(M^{out})^{\pm 1}$, $(M^{in})^{\pm 1}$, $E^{\pm 1}$ and $\delta^{\pm 1}$ are all bounded on $\bigcup_{k=1}^2\Omega_k$, and consequently,
	\begin{equation}\label{dbar-operator-sector}
		\begin{split}
			&|\mathcal{S}f(\lambda)| \lesssim\|f\|_{L^\infty(\mathbb{C})}\sum_{k=1}^2\iint_{\Omega_k}\bigg|\frac{\bar\partial R_D(z)}{s-z}\bigg|\frac{d L(s)}{\pi}
			\lesssim\|f\|_{L^\infty(\mathbb{C})}\sum_{k=1}^2\iint_{\Omega_k}\bigg|\frac{[e^{(-1)^{k-1}t\Phi}\bar\partial R_k](s)}{s-z}\bigg|\frac{d L(s)}{\pi}.
		\end{split}
	\end{equation}
	For the region $\Omega_1$, we write $s\in\Omega_1$ in the polar coordinates: $s=\rho e^{\ii\theta}$ and set
	\begin{equation}
		\begin{aligned}
			\theta_\rho&=\max\{\arg z\,\big|\, \{|z|=\rho\}\cap\Omega_1\}\in(0,\pi).
		\end{aligned} \notag
	\end{equation}
	When $0<(1-\xi)t^{2/3}<C$, let
	$$z=z_1+e^{i\theta_0}z_\Delta,$$
	then the expansion of ${\rm Re}\Phi(z)$ near the stationary phase point $z_1$ is
	\begin{equation} \label{4-61}
		\begin{aligned}
			{\rm Re}\Phi(z_1\!+\!e^{i\theta_0}z_\Delta)=\!-t^{-\frac{1}{3}}2\sqrt{-\hat{s}}x_\Delta y_\Delta\!-\!\frac{1}{3}\left(x_\Delta^3\!-\!3x^2_\Delta y_\Delta\right)
			\!+\!\mathcal{O}(t^{-\frac{1}{3}}|z_\Delta|^3\!+\!t^{-1}|z_\Delta|^2+|z_\Delta|^4)
		\end{aligned}
	\end{equation}
    where
    $$z_\Delta=x_\Delta+iy_\Delta,\quad x_\Delta=|z_\Delta|\cos(\arg z_\Delta),\quad y_\Delta=|z_\Delta|\sin(\arg z_\Delta).$$
    For $z\!=\!z_1\!+\!e^{i\theta}z_\Delta\in\{z\,|\,\zeta(z)\in\Sigma^{(1)}_2\}$, as $t\to +\infty$, by calculation we have
    \begin{equation}
    	\arg(z_\Delta)=\arg\left(\dfrac{z(\zeta)-z_1}{z_1}\right)=\arctan\dfrac{t^{1/3}+|\zeta-\hat{\zeta}_1|/\sqrt{2}}{-\hat{\zeta}_1+|\zeta-\hat{\zeta}_1|/\sqrt{2}}-\arctan\dfrac{t^{1/3}}{-\hat{\zeta}_1}-\frac{3\pi}{4}\to-\frac{3\pi}{4},
    \end{equation}
    and
    \begin{equation}
    	\dfrac{|z(\zeta)-z_1|}{||z|-1|}=\dfrac{\sqrt{{\rm Re}\zeta^2+({\rm Im}\zeta+t^{1/3})^2}+\sqrt{{\rm Re}\zeta^2+({\rm Im}\zeta-t^{1/3})^2}}{\sqrt2\,\sqrt{\hat{\zeta}_1^2+t^{2/3}}}\to \sqrt{2},
    \end{equation}
   which implies that
   \begin{equation} \label{4-64}
   	x_\Delta y_\Delta>0,\quad x^3_\Delta-3x_\Delta^2 y_\Delta>0.
   \end{equation}
   Combining \eqref{4-61}-\eqref{4-64}, there exists $c_\Delta>0$ for enough large $t>0$ such that
   \begin{equation}
   	t{\rm Re}\Phi(z)\leq-c_\Delta\left(\sqrt{-\hat{s}}t^{2/3}(|z|-1)^2-t(|z|-1)^3\right),\quad \zeta(z)\in\Sigma^{(1)}_2.
   \end{equation}
   Similarly, we also have
   \begin{equation}
   	t{\rm Re}\Phi(z)\leq-c_\Delta\left(\sqrt{-\hat{s}}t^{2/3}(|z|-1)^2-t(|z|-1)^3\right),\quad \zeta(z)\in\Sigma^{(1)}_1.
   \end{equation}
	
	Utilizing \eqref{03.23}, we estimate the integral on $\Omega_1$,
	\begin{align}
			\iint_{\Omega_1}\bigg|\frac{[\bar\partial R_1e^{t\Phi}](s)}{s-z}\bigg|\frac{dL(s)}{\pi} \notag&=\int^{1}_{\rho_3}\int_{-\theta_\rho}^{\theta_\rho}\bigg|\frac{\rho^{-1}\partial_\theta(R(e^{\ii\theta}))e^{t\Phi(\rho e^{\ii\theta})}}{2\pi(\rho e^{\ii\theta}-z)}\bigg|\rho d\theta d\rho\\
			\notag&\quad \le\int^{1}_{\rho_3}\int_{-\theta_\rho}^{\theta_\rho}\frac{|\partial_\theta (R(e^{\ii\theta}))|e^{t{\rm Re}\Phi(\rho e^{\ii\theta_\rho})}}{2\pi|\rho e^{\ii\theta}-z|}d\theta d\rho\\
		\notag	&\quad =\int^{1}_{\rho_3}\int_{-\theta_\rho}^{\theta_\rho}\frac{|\partial_\theta (R(e^{\ii\theta}))|e^{t[(\rho-\rho^{-1})\cos\theta+2\xi\ln\rho]}}{2\pi|\rho e^{\ii\theta}-z|}d\theta d\rho\\
		\notag	&\quad \le\int^{1}_{\rho_3}\int_{-\theta_\rho}^{\theta_\rho}\frac{|\partial_\theta (R(e^{\ii\theta}))|e^{t[(\rho-\rho^{-1})\cos\theta_\rho+2\xi\ln\rho]}}{2\pi|\rho e^{\ii\theta}-z|}d\theta d\rho\\
		\notag	&\quad \leq\int^{1}_{\rho_3} \frac{e^{t{\rm Re}\Phi(\rho e^{i\theta_\rho})}}{2\pi}\|R\|_{H^1}\left( \int_{-\pi}^{\pi}|\rho e^{\ii\theta}-z|^{-2} d\theta\right)^\frac{1}{2}d\rho\\
			&\quad\lesssim\int^{1}_{\rho_3}\frac{e^{-c_\Delta\left(\sqrt{-\hat{s}}t^{2/3}(\rho-1)^2-t(\rho-1)^3\right)}}{2\pi\big|\rho-|z|\big|^{1/2}}d\rho\lesssim t^{-\frac{1}{6}} \label{04.49}
	\end{align}
	In $\Omega_2$, it is parallel to proof
	\begin{equation}
		\iint_{\Omega_2}\bigg|\frac{[e^{-t\Phi}\bar\partial R_k](s)}{s-z}\bigg|\frac{d L(s)}{\pi}\lesssim t^{-\frac{1}{6}}
	\end{equation}
	which completes the proof. $\hfill\square$

\v This proposition implies that $(1_d-\mathcal{S})^{-1}$ exists and is bounded. Similar to \sectionref{section3}, we can construct
\begin{equation} \label{04.51}
	\begin{aligned}
		Q(z)&=\begin{pmatrix}
			1&1
		\end{pmatrix}+\mathcal{S}\left[(1_d-\mathcal{S})^{-1}[\begin{pmatrix}
			1&1
		\end{pmatrix}]\right](z)\\
		&=\begin{pmatrix}
			1&1
		\end{pmatrix}-\dfrac{1}{\pi}\iint_{\mathbb{C}}\dfrac{(1_d-\mathcal{S})^{-1}[\begin{pmatrix}1&1
			\end{pmatrix}](s)\bar{\partial}R_D(s)}{s-z}dL(s)\\
		&=\begin{pmatrix}
			1&1
		\end{pmatrix}-\dfrac{1}{\pi}\sum_{k=1}^{2}\iint_{\Omega_k}\dfrac{(1_d-\mathcal{S})^{-1}[\begin{pmatrix}1&1
			\end{pmatrix}](s)\bar{\partial}R_D(s)}{s-z}dL(s)
	\end{aligned}
\end{equation}
which satisfies
$$\bar{\partial}Q(z)=Q(z)\bar{\partial}R_D(z).$$
Again taking $s=\rho e^{\ii\theta}\in\Omega_1$, when $z\to 0$
\begin{equation}\label{04.52}
	\begin{aligned}
		&\quad\left|\iint_{\Omega_1}(1_d-\mathcal{S})^{-1}[\begin{pmatrix}
			1&1
		\end{pmatrix}](s)\bar{\partial}R_D(s)\frac{d L(s)}{\pi(s-z)}\right|\\
		&\lesssim \iint_{\Omega_1}\left|\bar\partial R_1(s)e^{t\Phi(s)}s^{-1}\left(1+\frac{z}{s}+\mathcal{O}\left(\frac{z^2}{s^2}\right)\right)\right|\frac{d L(\varsigma)}{\pi}\\
		&\lesssim\int^1_{\rho_3}\frac{e^{t{\rm Re}\Phi(\rho e^{\ii\theta_\rho})}}{2\pi\rho}\left(1+\frac{|z|}{\rho}+\mathcal{O}\left(\frac{|z|^2}{\rho^2}\right)\right)d\rho\int_{-\theta_\rho}^{\theta_\rho}\left|\partial_\theta(R(e^{\ii\theta}))\right|e^{t{\rm Re}\Phi(\rho e^{\ii\theta})-t{\rm Re}\Phi(\rho e^{\ii\theta_\rho})}d\theta \\
		&\lesssim \int^1_{\rho_3}\frac{ e^{t{\rm Re}\Phi(\rho e^{\ii\theta_\rho})}}{2\pi\rho}\left(1\!+\!\frac{|z|}{\rho}\!+\!\mathcal{O}\left(\frac{|z|^2}{\rho^2}\right)\right)d\rho
		\bigg[	\left(\int_{0}^{\theta_\rho}e^{	-\frac12t(\rho-\rho^{-1})\sin\theta_\rho(\theta-\theta_\rho)}d\theta \right)^{\frac{1}{2}} \\
		&\qquad+ \left(\int_{-\theta_\rho}^{0}e^{\frac12t(\rho-\rho^{-1})\sin\theta_\rho(\theta+\theta_\rho)}d\theta \right)^{\frac{1}{2}} \bigg]\\
		&\lesssim \int^1_{\rho_3}\frac{ e^{t{\rm Re}\Phi(\rho e^{\ii\theta_\rho})}}{\pi\rho}\left(1\!+\!\frac{|z|}{\rho}\!+\!\mathcal{O}\left(\frac{|z|^2}{\rho^2}\right)\right)d\rho
		\left(\int_{0}^{\theta_\rho}e^{	-\frac12t(\rho-\rho^{-1})\sin\theta_0(\theta-\theta_\rho)}d\theta \right)^{\frac{1}{2}} \\
		&= \int^1_{\rho_3}\frac{ e^{t{\rm Re}\Phi(\rho e^{\ii\theta_\rho})}}{\pi\rho}\left(1\!+\!\frac{|z|}{\rho}\!+\!\mathcal{O}\left(\frac{|z|^2}{\rho^2}\right)\right)d\rho
		\left(\int_{0}^{\theta_\rho}e^{	-\frac12t(\rho-\rho^{-1})\sqrt{1-\xi^2}(\theta-\theta_\rho)}d\theta \right)^{\frac{1}{2}} \\
		&\lesssim \int^1_{\rho_3}\frac{ e^{t{\rm Re}\Phi(\rho e^{\ii\theta_\rho})}}{\pi\rho}\left(1\!+\!\frac{|z|}{\rho}\!+\!\mathcal{O}\left(\frac{|z|^2}{\rho^2}\right)\right)d\rho
		\left(\int_{0}^{\theta_\rho}e^{	-\frac14t^{\frac{2}{3}}(\rho-\rho^{-1})\sqrt{-\hat{s}}(\theta-\theta_\rho)}d\theta \right)^{\frac{1}{2}}\\
		&\lesssim t^{-\frac{1}{3}}\int^1_{\rho_3}\frac{ e^{-c_\Delta\left(\sqrt{-\hat{s}}t^{2/3}(\rho-1)^2-t(\rho-1)^3\right)}}{\pi\rho(\rho-\rho^{-1})^{\frac{1}{2}}}\left(1\!+\!\frac{|z|}{\rho}\!+\!\mathcal{O}\left(\frac{|z|^2}{\rho^2}\right)\right)d\rho\\
		&\lesssim t^{-\frac{1}{2}}+|z|t^{-\frac{1}{2}}.
	\end{aligned}
\end{equation}
For $\Omega_2$, the parallel discussion leads to
\begin{equation}
	Q(z)=\begin{pmatrix}
		1+\mathcal{O}(t^{-\frac{1}{2}})&1+\mathcal{O}(t^{-\frac{1}{2}})
	\end{pmatrix}+\mathcal{O}(zt^{-\frac{1}{2}})
\end{equation}
as $t\to +\infty,\,z\to 0$. Finally we can construct $m^D(z)$ as
$$m^D(z)=\frac{1}{1+\left(Q(0)\right)_{11}}\left(Q(z)+Q(1/z)\sigma_1\right)$$
which satisfies
\begin{equation} \label{4-53}
	m^D(z)=\begin{pmatrix}
		1&1+\mathcal{O}(t^{-\frac{1}{2}})
	\end{pmatrix}+\mathcal{O}(zt^{-\frac{1}{2}}).
\end{equation}

\subsubsection{Asymptotic Formula} \label{section4.1.4}
Similar to section \ref{section3.5}, we rewrite $M^{out}$ as \eqref{03.85} while $E(z)$ as
\begin{equation}
	\begin{aligned}
		E(z,n,t)&=\begin{pmatrix}
			1&t^{-\frac{1}{3}}\hat{E}_{12}(n,t)\\[0.5em]
			0&1+t^{-\frac{1}{3}}\hat{E}_{11}(n,t)
		\end{pmatrix}
	+zt^{-\frac{1}{3}}\begin{pmatrix}
		\hat{E}_{11}(n,t)&-\hat{E}_{12}(n,t)\\[0.5em]
		\hat{E}_{21}(n,t)&-\hat{E}_{11}(n,t)
	\end{pmatrix}+\mathcal{O}(t^{-\frac{1}{2}}+z^2),
	\end{aligned}
\end{equation}
where
\begin{equation}  \label{04.55}
	\begin{aligned}
		\hat{E}_{11}(n,t)&\!=\dfrac{1}{\det M^{out}}
		\bigg(\left[\left(M^{out}\right)_{11}\left(M^{out}\right)_{22}+\left(M^{out}\right)_{12}\left(M^{out}\right)_{21}\right](-1,n,t)\int_{\hat{s}}^{\infty}\omega^2(x)dx,\\
		&\qquad\qquad\qquad-\left[\left(M^{out}\right)_{11}\left(M^{out}\right)_{21}+\left(M^{out}\right)_{12}\left(M^{out}\right)_{22}\right](-1,n,t)\omega(\hat{s})\bigg)\\
		\hat{E}_{12}(n,t)&\!=\!\frac{1}{\det M^{out}}\bigg(-\left[\left(M^{out}\right)^2_{11}\!+\!\left(M^{out}\right)^2_{12}\right](-1,n,t)\omega(\hat{s})\\
		&\qquad\qquad\quad+2\left[\left(M^{out}\right)_{11}\left(M^{out}\right)_{12}\right](-1,n,t)\int_{\hat{s}}^{\infty}\omega^2(x)dx\bigg),\\
		\hat{E}_{21}(n,t)&\!=\!\dfrac{1}{\det M^{out}}\bigg(-\left[\left(M^{out}\right)^2_{21}\!+\!\left(M^{out}\right)^2_{22}\right](-1,n,t)\omega(\hat{s})\\
		&\qquad\qquad\quad+2\left[\left(M^{out}\right)_{21}\left(M^{out}\right)_{22}\right](-1,n,t)\int_{\hat{s}}^{\infty}\omega^2(x)dx\bigg),\\
	\end{aligned}
\end{equation}
and $\omega(s)=\omega(s;-R(-1),R(-1),0)$ is the solution of Painlev\'e \uppercase\expandafter{\romannumeral2} equation in appendix \ref{B}. Then there is
\begin{equation}
	\begin{aligned}
		&\delta^{-2}(0)A^{-2}(n,t)\!=\!1\!+\!\left[M_{12}^{(0)}\!+\!M_{22}^{(0)}\right](n,t)+t^{-\frac{1}{3}}[(1\!+\!M_{22}^{(0)})(\hat{E}_{12}\!+\!\hat{E}_{11})](n,t)+\mathcal{O}(t^{-\frac{1}{2}}),\\
		&\dfrac{\partial_z\delta(0)}{\delta(0)}\!-\!2B(n-1,t)=[M^{(1)}_{11}\!+\!M^{(1)}_{21}](n,t)+t^{-\frac{1}{3}}\left[M^{(1)}_{21}(\hat{E}_{12}\!+\!\hat{E}_{11})\!+\!\hat{E}_{11}\!+\!\hat{E}_{21}\right](n,t)+\mathcal{O}(t^{-\frac{1}{2}}).
	\end{aligned}
\end{equation}
Finally, we get
\begin{align}
	\notag	a(n,t)&=\frac{1}{2}\sqrt{\dfrac{1+\left[M^{(0)}_{12}+M^{(0)}_{22}\right](n+1,t)}{1+\left[M^{(0)}_{12}+M^{(0)}_{22}\right](n,t)}}\\
	\notag	&\quad+t^{-\frac{1}{3}}\left(\dfrac{\left[(1+M_{22}^{(0)})\left(\hat{E}_{12}\!+\!\hat{E}_{11}\right)\right](n+1,t)}{4\left(1+[M^{(0)}_{12}+M^{(0)}_{22}](n,t)\right)^{\frac{1}{2}}\left(1+[M^{(0)}_{12}+M^{(0)}_{22}](n+1,t)\right)^{\frac{1}{2}}}\right)\\
	\notag	&\quad-t^{-\frac{1}{3}}\left(\dfrac{\left(1+[M^{(0)}_{12}+M^{(0)}_{22}](n+1,t)\right)^{\frac{1}{2}}\left[(1+M^{(0)}_{22})\left(\hat{E}_{12}\!+\!\hat{E}_{11}\right)(n,t)\right]}{4\left(1+[M^{(0)}_{12}+M^{(0)}_{22}](n,t)\right)^{\frac{3}{2}}}\right)+\mathcal{O}(t^{-\frac{1}{2}}),\\
	\notag	b(n,t)&=\frac{1}{2}\left([M^{(1)}_{11}\!+\!M^{(1)}_{21}](n,t)-[M^{(1)}_{11}\!+\!M^{(1)}_{21}](n+1,t)\right)\\
	\notag	&\quad+\frac{1}{2}t^{-\frac{1}{3}}\bigg(\left[\hat{E}_{11}\!+\!\hat{E}_{21}\!+\!M_{21}^{(1)}\left(\hat{E}_{11}+\hat{E}_{12}\right)\right](n,t)-\left[\hat{E}_{11}\!+\!\hat{E}_{21}\!+\!M_{21}^{(1)}\left(\hat{E}_{11}+\hat{E}_{12}\right)\right](n+1,t)\bigg)\\
		&\quad+\mathcal{O}(t^{-\frac{1}{2}}).\label{04.57}
\end{align}

\subsection{The Case: $0<(\xi-1)t^{2/3}<C$} \label{section4.2}

\begin{figure}[!tbp]
	\centering
	{\scalebox{0.4}[0.4]{\includegraphics{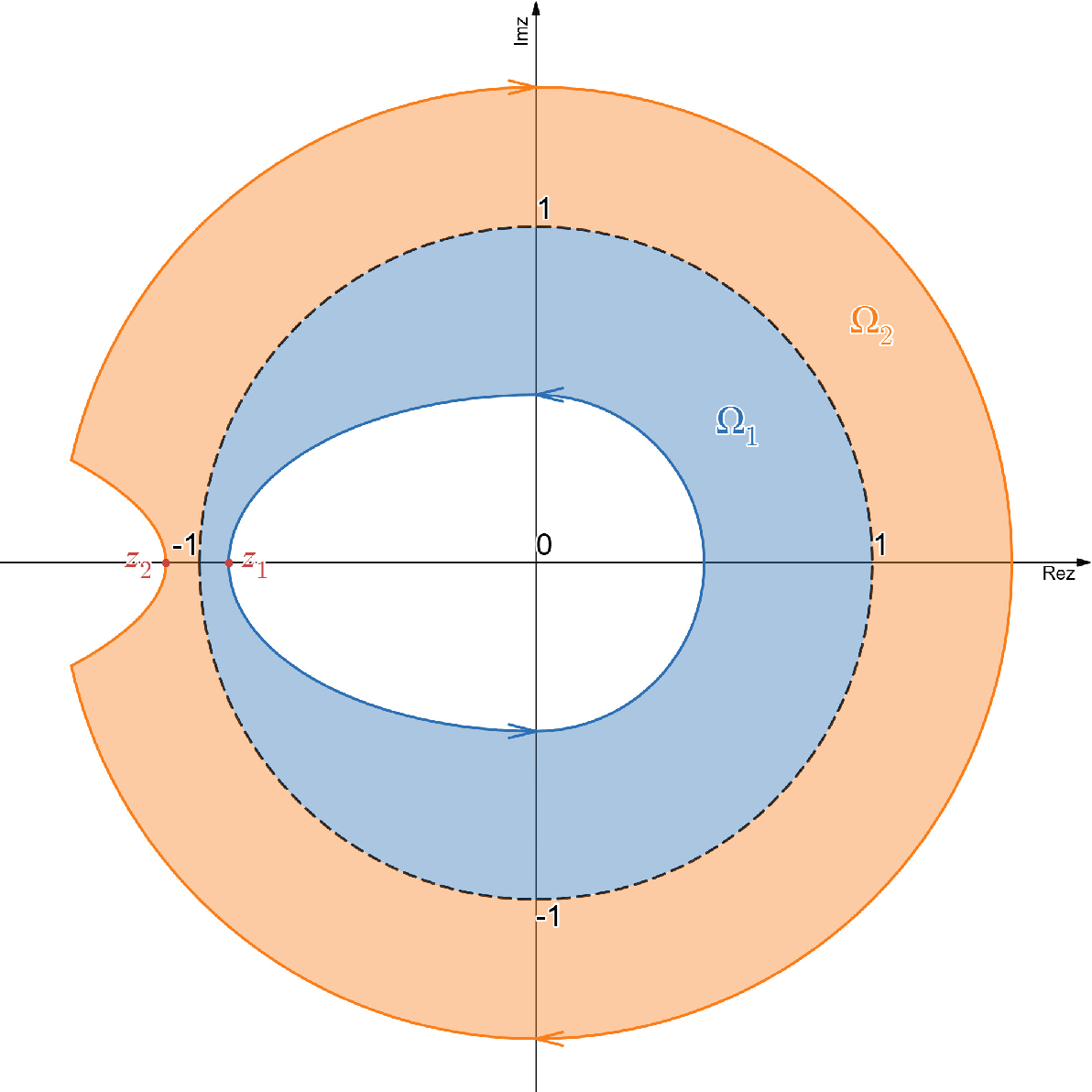}}}\hspace{-0.3in}
	\caption{The jump contour $\Sigma\!=\!\cup_{j=1}^{2}\Sigma_j$ and $\Omega_j(j\!=\!1,2)$ where $\Sigma_1\!=\!\partial\Omega_1\cap D_-$ and $\Sigma_2\!=\!\partial\Omega_2\cap D_+$.}	
	\label{Fig6}	
\end{figure}

When $0<(\xi-1)t^{2/3}<C(C>0)$, the stationary points $z_1,z_2$ are distributed on the real axis on both sides of $z=-1$ and
\begin{equation}
	z_{j}=-\xi+(-1)^{j}\left|\sqrt{\xi^2-1}\right|,\quad j=1,2.
\end{equation}
Applying the transformation \eqref{04.3}, we obtain a mixed problem similar to the $\bar{\partial}$-RHP~\ref{dRH2}, but with the regions $\Omega_k(k=1,2)$ and the jump contour replaced by those shown in \figref{Fig6}. Moreover, by a suitable choice, the deformed contour $\Sigma$ can be made to satisfy $\Sigma = \Sigma^{-1}$ and $\Omega_k \cap \mathcal{Z} = \varnothing$. Then we still consider the local transformation
$$\zeta(z)=-it^{\frac{1}{3}}\frac{z+1}{z-1}$$
near $z=-1$. By a parallel discussion we obtain the same long-time asymptotics as equation \eqref{04.57}.

\begin{remark}
When $|\xi+1|<Ct^{-\frac{2}{3}}$, the two stationary phase points $z_1,z_2$ tend to $z=1$ as $t\to +\infty$. The $\delta(z)$ should be repaired as
\begin{equation} \label{04.58}
	\delta(z,\xi):=\prod\limits_{\zeta_k\in\mathcal{Z_+}}\biggl(|\zeta_k|^{-1}\dfrac{z-\zeta_k}{z-\zeta_k^{-1}}\biggr)\exp\bigg[\frac{-1}{4\pi i}\int_{\mathbb{T}}\ln(1-|R(s)|^2)\dfrac{s+z}{s-z}\dfrac{ds}{s}\bigg]
\end{equation}
with counterclockwise integration direction.
By a transformation similar to that in section \ref{section4.1}, we can also obtain a $\bar{\partial}$-RHP. In contrast to the case $\xi\to -1$ as $t\to +\infty$, the local transformation
$$\zeta(z)=-it^{\frac{1}{3}}\frac{z-1}{z+1}$$
is used in treating the analytic part of the error term. The resulting asymptotic behavior is again governed by the Painlev\'e II model, but with $R(-1)$ and $\hat{s}\!=\!2(\xi-1)t^{2/3}$ replaced by $R(1)$ and $\hat{s}\!=\!-2(\xi+1)t^{2/3}$, respectively. Finally, we can obtain an asymptotic result of the same form as \eqref{04.57}, with the parameters replaced as described above.
\end{remark}

\section*{Acknowledgements}
This work was  supported by the National Natural Science Foundation of China (Grant Nos. 12471242 and 12671305) and the Beijing Natural Science Foundation (Grant No. 1262023).

\appendix

\v\v\v \noindent {\Large\bf Appendix}

\section{The Construction of N-Soliton Solutions} \label{C}

With the aim of obtaining the soliton solution, we return to the Riemann–Hilbert problem \ref{RH3-1}. Adopting the notation $\mathcal{Z_-}\!=\!\{\zeta_i\}_{i=1}^{p}$ and $\mathcal{Z_+}\!=\!\{\zeta_{p+j}\}_{j=1}^{q}$ in \sectionref{section3.1}, we set
\begin{equation}
	m^{out}(z,n,t)=\bigl(m^{out}_0(1/z,n,t),m^{out}_0(z,n,t)\bigr),
\end{equation}
where
\begin{equation}
	m^{out}_0(z,n,t)=1+
	\sum_{i=1}^{p}\frac{\mathcal{B}_i(n,t)}{z-\zeta_i^{-1}}
	+
	\sum_{j=1}^{q}
	\frac{\mathcal{B}_{p+j}(n,t)}{z-\zeta_{p+j}},
	\qquad
	\zeta_j\in(-1,0)\cup(0,1)
\end{equation}
and $\mathcal{B}_i(n,t)(i=1,\dots,p+q)$ are remained to be determined. With $\vec{g}(n,t)$ defined as \eqref{3-35}, the residue condition leads to
\begin{equation}
	\vec{\mathcal{B}}(n,t)+\mathbf{L}\vec{\mathcal{B}}(n,t)=\vec{g}(n,t),\quad \vec{\mathcal{B}}(n,t)=\left(\mathcal{B}_1(n,t),\dots,\mathcal{B}_{p+q}(n,t)\right)^\top,
\end{equation}
where $\mathbf{L}$ is defined as \eqref{3-37}. Note that
the principal minor of matrix $\mathbf{L}$ for any subset of indicators $\mathcal{N}\subset\{1,2,\dots,N\}$ is
\begin{equation}
	\det\, \mathbf{L}[\mathcal{N}]
	=
	\prod_{i\in \mathcal{N}}\dfrac{\mathcal{K}_i\mathcal{J}_i}{1-\mathcal{J}_i^2}
	\prod_{\substack{i<j\\i,j\in \mathcal{N}}}
	\dfrac{(\mathcal{J}_i-\mathcal{J}_j)^2}{(1-\mathcal{J}_i\mathcal{J}_j)^2},
\end{equation}
where
\begin{equation}
	\begin{aligned}
		\mathcal{J}_i&=
		\begin{cases}
			\zeta_i,&1\leq i\leq p,\\
			\zeta_i^{-1},&p+1\leq i\leq N,
		\end{cases}\qquad
	   \mathcal{K}_i&=g_i(n,t),\quad 1\leq i\leq N.
	\end{aligned}
\end{equation}
Due to $\{\zeta_{k}\}_{k=1}^N\subset(-1,0)\cup(0,1)$ and
$$\dfrac{\mathcal{K}_i\mathcal{J}_i}{1-\mathcal{J}_i^2}=\begin{cases}
	\dfrac{\delta^{2}(\zeta_i)\gamma_ie^{t\Phi(\zeta_{i})}}{1-\zeta_i^2}>0,
	&1\leq a\leq p,\\[3mm]
	\dfrac{\left(\partial_z\delta(\zeta_i)\right)^{-2}\gamma_i^{-1}e^{-t\Phi(\zeta_i)}\zeta_i^2}{1-\zeta_i^2}>0,
	&p+1\leq a\leq N,
\end{cases}$$
it can be directly verified
$$\det \mathbf{L}[\mathcal{N}]>0,\quad \mathcal{N}\subset\{1,2,\dots,N\}.$$
Hence
$$\det(I+\mathbf{L})
=
\sum_{\mathcal{N}\subseteq\{1,\ldots,N\}}
\det\, \mathbf{L}[\mathcal{N}]>0,$$
$I+\mathbf{L}$ is invertible and
\begin{equation} \label{A-6}
	\vec{\mathcal{B}}(n,t)=(I+\mathbf{L})^{-1}\vec{g}(n,t)=\vec{u}(n,t)+\vec{v}(n,t)
\end{equation}
where $\vec{u}$ and $\vec{v}$ are defined as \eqref{3-35}.
From \eqref{3-44}, there is
\begin{equation}
	\begin{aligned}
		&\delta^{-2}(0)A^{-2}(n,t)=1-\displaystyle\sum_{i=1}^{p}\zeta_i\mathcal{B}_i(n,t)-\displaystyle\sum_{j=1}^{q}\zeta_{p+j}^{-1}\mathcal{B}_{p+j}(n,t),\\
		&\dfrac{\partial_z\delta(0)}{\delta(0)}-2B(n-1,t)
		=\displaystyle\sum_{i=1}^{p+q}\mathcal{B}_i(n,t).
	\end{aligned}
\end{equation}
Finally we get the N-soliton
\begin{equation} \label{A-8}
	\begin{aligned}
		a(n,t)&=\frac{1}{2}\sqrt{\dfrac{1-\displaystyle\sum_{i=1}^{p}\zeta_i\mathcal{B}_i(n+1,t)-\displaystyle\sum_{j=1}^{q}\zeta_{p+j}^{-1}\mathcal{B}_{p+j}(n+1,t)}{1-\displaystyle\sum_{i=1}^{p}\zeta_i\mathcal{B}_i(n,t)-\displaystyle\sum_{j=1}^{q}\zeta_{p+j}^{-1}\mathcal{B}_{p+j}(n,t)}},\\
		b(n,t)&=\frac{1}{2}\left(\displaystyle\sum_{i=1}^{p+q}\mathcal{B}_i(n,t)-\displaystyle\sum_{i=1}^{p+q}\mathcal{B}_i(n+1,t)\right).
	\end{aligned}
\end{equation}
By comparing the corresponding parameters, we find that this soliton solution has the same form as the one obtained in \sectionref{section3.1}.

Next, we will show that when $|n/t-c_k|<\epsilon$ for some $\epsilon>0$ such that the intervals $[c_k - \epsilon,c_k + \epsilon](1\leq k \leq N)$ ,
are disjoint and lie inside $(-\infty,-1) \cup (1,\infty)$, the difference between the N-soliton solution and the single soliton corresponding to $\zeta_k$ decays exponentially in time.
It is no loss of generality to assume that $n/t=c_k=c_1$ and the corresponding single soliton is
\begin{equation}
	\begin{aligned}
		a_1(n,t)&=\frac{1}{2}\sqrt{\dfrac{1-\zeta_1\mathcal{B}^{(1)}_1(n+1,t)}{1-\zeta_1\mathcal{B}^{(1)}_1(n,t)}}\\
		&=\frac{1}{2}\dfrac{\sqrt{\left(1-\zeta_k^2+\tilde{\gamma}_k(n,t)\right)\left(1-\zeta_k^2+\tilde{\gamma}_k(n+2,t)\right)}}{1-\zeta_k^2+\tilde{\gamma}_k(n+1,t)},\\
		b_1(n,t)&=\frac{1}{2}\left(\mathcal{B}^{(1)}_1(n,t)-\mathcal{B}^{(1)}_1(n+1,t)\right)\\
		&=\dfrac{\tilde{\gamma}_1(n-1,t)\zeta_1(1-\zeta_1^2)}{2\left((\tilde{\gamma}_1(n-1,t)-1)\zeta_1^2+1\right)}-\dfrac{\tilde{\gamma}_1(n,t)\zeta_1(1-\zeta_1^2)}{2\left((\tilde{\gamma}_1(n,t)-1)\zeta_1^2+1\right)},
	\end{aligned}
\end{equation}
where
\begin{equation} \label{A-10}
	\mathcal{B}^{(1)}_1(n,t)=\dfrac{(1-\zeta_1^2)g_1(n,t)}{1-\zeta_1^2+\zeta_1g_1(n,t)},\quad \tilde{\gamma}_1(n,t)=\gamma_1\delta^{2}(c_{1})e^{t(\zeta_{1}-\zeta_{1}^{-1})}\zeta_1^{2n}.
\end{equation}
Then for the N-soliton as $t\to +\infty$,
there is
\begin{equation}
	\begin{aligned}
		&\vec{g}=\left(g_1,0,\dots,0\right)^\top+\mathcal{O}(e^{-Ct}),\\
		&I+\mathbf{L}={\rm diag}\left(1+\dfrac{g_1\zeta_1}{1-\zeta_1^2},1,\dots,1\right)+\mathcal{O}(e^{-Ct}),\\
		&C=\min\{|\Phi(c_j)-\Phi(c_1)|,1<j\leq N\}.
	\end{aligned}
\end{equation}
Hence
\begin{equation}
	\vec{\mathcal{B}}=(I+\mathbf{L})^{-1}\vec{g}=\left(\mathcal{B}^{(1)}_1,0,\dots,0\right)^\top+\mathcal{O}(e^{-Ct}).
\end{equation}

Substituting into \eqref{A-8}, when $n/t=c_1$ we finally get
\begin{equation} \label{A-12}
	|a(n,t)-a_1(n,t)|+|b(n,t)-b_1(n,t)|=\mathcal{O}(e^{-Ct}),\quad t\to +\infty.
\end{equation}
Similarly, If $n/t\neq c_1$ and $|n/t-c_1|<\epsilon$, since
$$\sum_{i=1}^{p+q}|g_i(n,t)|=\mathcal{O}(e^{-|\Phi(n/t)-\Phi(c_1)|t}),$$
\eqref{A-6} and \eqref{A-10} lead to
\begin{equation}
	|\mathcal{B}^{(1)}_1|+\sum_{i=1}^{p+q}|\mathcal{B}_i|=\mathcal{O}(e^{-|\Phi(n/t)-\Phi(c_1)|t}),
\end{equation}
which implies
\begin{equation}
	|a(n,t)-a_1(n,t)|+|b(n,t)-b_1(n,t)|=\mathcal{O}(e^{-|\Phi(n/t)-\Phi(c_1)|t}),\quad t\to +\infty.
\end{equation}
Moreover, the above discussion also shows that when $n/t\neq c_j$ for any $1\leq j\leq N$,
\begin{equation}
	\begin{aligned}
		&a(n,t)=\frac{1}{2}+\mathcal{O}(e^{-C't}),\\
		&b(n,t)=\mathcal{O}(e^{-C't}),\\
		&C'=\min\{|\Phi(c_j)-\Phi(n/t)|,1\leq j\leq N\},
	\end{aligned}
\end{equation}
as $t\to +\infty$.

\section{Parabolic Cylinder Model} \label{A}
The parabolic cylinder model, introduced by \cite{Its1981} and extended in \cite{DeiftZhou1993}, is widely used in long-time asymptotics for integrable systems \cite{BorgheseJenkinsMcLaughlin2018, GrunertTeschl2009, DiengMcLaughlin2008, KrugerTeschl2009}, and is closely tied to the Weber equation \cite{NISTDLMF}. Set $\Sigma^{PC}=\bigcup_{k=1}^4(e^{\frac{\pi\ii}{4}(2k-1)}\mathbb{R}^+)$ oriented outwards from the origin.
Consider the parabolic-cylinder RH problem below.
\begin{RH}\label{rhpc}
	$M^{PC}(\eta,\tau)$ is a analytical matrix function in $\mathbb{C}\setminus\Sigma^{PC}$ such that
	\begin{itemize}
		\item Normalization:
		$$M^{PC}= I+\mathcal{O}(\eta^{-1}),\quad \zeta\to\infty.$$
		\item Jump condition:
		\begin{align}
			&M^{PC}_+(\eta,\tau)=M^{PC}(\eta,\tau)V_{pc}(\eta,\tau),\quad \eta\in\Sigma^{PC},\\[0.5em]
			&V_{pc}(\eta,\tau)=
			\begin{cases}
				\left(\begin{matrix}
					1&0\\\tau\eta^{-2\ii\nu}e^{\frac{\ii\eta^2}{2}}&1
				\end{matrix}\right)&\eta\in e^{\frac{\ii\pi}{4}}\mathbb{R}^+,\\
				\left(\begin{matrix}
					1&\frac{\tau^*}{1-|\tau|^2}\eta^{2\ii\nu}e^{-\frac{\ii\zeta^2}{2}}\\0&1
				\end{matrix}\right)&\eta\in e^{\frac{3\ii\pi}{4}}\mathbb{R}^+,\\
				\left(\begin{matrix}
					1&0\\\frac{\tau}{1-|\tau|^2}\eta^{-2\ii\nu}e^{\frac{\ii\eta^2}{2}}&1
				\end{matrix}\right)&\eta\in e^{-\frac{3\ii\pi}{4}}\mathbb{R}^+,\\
				\left(\begin{matrix}
					1&\tau^*\eta^{2\ii\nu}e^{-\frac{\ii\eta^2}{2}}\\0&1
				\end{matrix}\right)&\eta\in e^{-\frac{\ii\pi}{4}}\mathbb{R}^+.
			\end{cases}
		\end{align}
		
	\end{itemize}
\end{RH}
It is well acknowledged that $M^{PC}$ admits the asymptotic property at $\zeta\to\infty$ \cite{BorgheseJenkinsMcLaughlin2018,DeiftZhou1993},
\begin{align}\label{e4.27}
	M^{PC}(\eta,\tau)=I+\frac{1}{\eta}M^{PC}_1(\tau)+\mathcal{O}(\eta^{-2}),
\end{align}
where
\begin{equation}
	\begin{aligned}
		&M^{PC}_1(\tau)=\begin{pmatrix}
			0&-\ii P_{12}(\tau)\\
			\ii P_{21}(\tau)&0
		\end{pmatrix},\\
	\end{aligned}
\end{equation}
and
\begin{equation}
	P_{12}(\tau)=\frac{\sqrt{2\pi}e^{\ii\pi/4-\pi\nu(\tau)/2}}{\tau\Gamma(-\ii\nu(\tau))},\quad P_{21}(\tau)=\frac{\sqrt{2\pi}e^{-\ii\pi/4-\pi\nu(\tau)/2}}{\tau^*\Gamma(\ii\nu(\tau))},\quad
	\nu(\tau)=\frac{\ln(1-|\tau|^2)}{2\pi}.
\end{equation}

\section{Painlev\'{e}-\uppercase\expandafter{\romannumeral2} Riemann-Hilbert Model} \label{B}
\begin{figure}
	\begin{center}
		\begin{tikzpicture}[scale=1.2]
			\node[shape=circle,fill=black,scale=0.15] at (0,0) {0};
			\node[below] at (0.3,0.25) {\footnotesize $0$};
			\draw [] (-2.5,0 )--(2.5,0);
			\draw [-latex] (0,0)--(1.25,0);
			\draw [-latex] (0,0 )--(-1.25,0);
			\draw [] (0,0 )--(2.5,2);
			\draw [-latex] (0,0)--(1.25,1);
			\draw [] (0,0 )--(2.5,-2);
			\draw [-latex] (0,0)--(1.25,-1);
			\draw [] (0,0 )--(-2.5,2);
			\draw [-latex] (0,0)--(-1.25,1);
			\draw [] (0,0 )--(-2.5,-2);
			\draw [-latex] (0,0)--(-1.25,-1);

			\node at (1.6,0.2) {\footnotesize$\Sigma^P_1$};
			\node at (1.1,-1.2) {\footnotesize$\Sigma^P_6 $};
			\node at (-1.2,1.2) {\footnotesize$\Sigma^P_3$};
			\node at (-1.6,-0.2) {\footnotesize$\Sigma^P_4$};
			\node at (1.2,1.2) {\footnotesize$\Sigma^P_2$};
			\node at ( -1.2,-1.2) {\footnotesize$\Sigma^P_5$};

			\node  at (3,0) {\footnotesize $\begin{pmatrix} 1 & p \\ 0 & 1 \end{pmatrix}$};
			\node  at (2.5,2.5) {\footnotesize $\begin{pmatrix} 1 & 0\\ q& 1 \end{pmatrix}$};
			\node  at (-2.5,2.5)  {\footnotesize $\begin{pmatrix} 1 & r\\ 0& 1 \end{pmatrix}$};
			\node  at (2.5,-2.5) {\footnotesize $\begin{pmatrix} 1 & 0 \\ r& 1 \end{pmatrix}$};
			\node  at (-2.5,-2.5) {\footnotesize $\begin{pmatrix} 1 & q\\ 0& 1 \end{pmatrix}$};
			\node  at (-3,0) {\footnotesize $\begin{pmatrix} 1 & 0 \\ p & 1 \end{pmatrix}$};
			
		\end{tikzpicture}
		\caption{ \footnotesize { The jump contour $\Sigma^P$.}}
		\label{Sixrays}
	\end{center}
\end{figure}
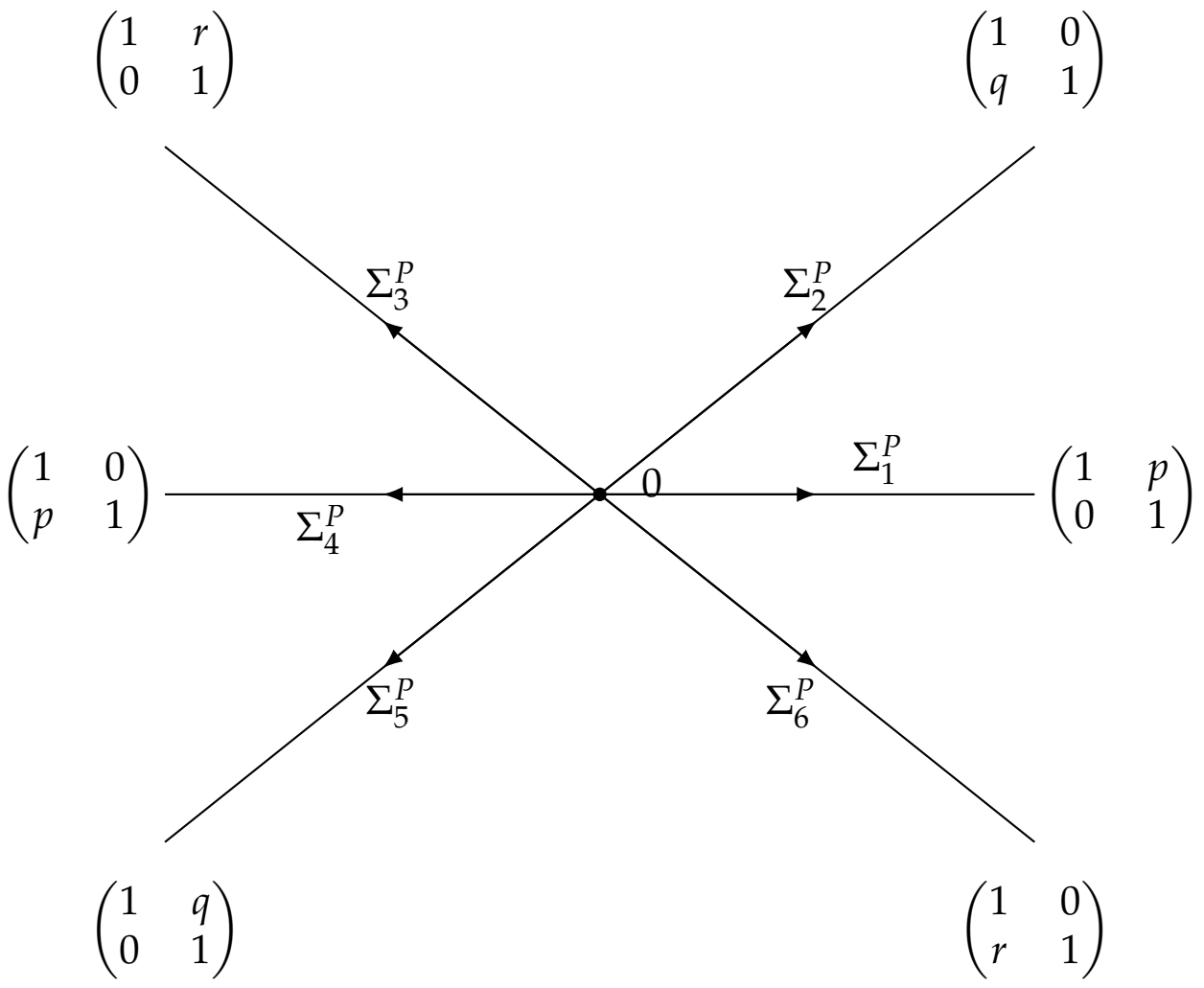

The   Painlev\'{e} \uppercase\expandafter{\romannumeral2} equation takes the form
\begin{equation}\label{p23}
	\omega_{\hat{s}\hat{s}} = 2 \omega^3 +\hat{s} \omega, \quad \hat{s} \in \mathbb{R},
\end{equation}
which is generally related to a $2 \times 2$ matrix-valued RH problem as follows \cite{DeiftZhou1993,CharlierLenells2020,FokasAblowitz1983,DeiftZhou1995}.
Let $\Sigma^P$ denote the oriented contour consisting of six rays,  $\Sigma^P = \bigcup_{n=1}^6\left\{  \Sigma_n^P = e^{\ii(n-1)\frac{\pi}{3}} \mathbb{R}_+ \right\}$, with associated jump matrix $V^P: \Sigma^P \to M_2(\mathbb{C})$, $V_P|_{\Sigma_1^P} =\begin{pmatrix} 1 & 0 \\ \bar{p} & 1 \end{pmatrix} $, etc., as depicted in  Figure \ref{Sixrays}, where $p$, $q$ and $r$ are complex numbers satisfying the relation
\begin{equation}
	\bar{p}+\bar{q}+\bar{r}+\bar{p}\bar{q}\bar{r} =0.
\end{equation}

\begin{RH}\label{1modp2}
	\
	\begin{itemize}
		\item $M^{P}=M^{P}(k;\hat{s},\bar{p},\bar{q},\bar{r})$ is analytical in $\mathbb{C}\setminus \Sigma^{P}$.
		\item $M^{P}$ satisfies the jump condition
		\begin{equation*}
			M^{P}_+(k)=M^{P}_-(k)e^{-\ii (\frac{4k^3}{3}+\hat{s}k)\sigma_3} V_P(k) e^{\ii (\frac{4k^3}{3}+\hat{s}k)\sigma_3}, \quad k \in \Sigma^P.
		\end{equation*}

		\item As $z\to \infty$ in $\mathbb{C}\setminus \Sigma^{P}$, we have $M^{P}(k)=I+\mathcal{O}(k^{-1})$.

	\end{itemize}
\end{RH}
Then,
\begin{align}\label{up2}
	\omega(\hat{s};\bar{p},\bar{q},\bar{r})=2 i \left(M_1^\mathrm{P}(\hat{s};\bar{p},\bar{q},\bar{r})\right)_{12} =-2 i  \left(M_1^\mathrm{P}(\hat{s};\bar{p},\bar{q},\bar{r})\right)_{21},
\end{align}
solves the Painlev\'{e} \uppercase\expandafter{\romannumeral2} equation \eqref{p23}, where
\begin{equation}\label{stanp}
	M^P(k) = I +\frac{M_1^P(\hat{s};\bar{p},\bar{q},\bar{r})}{k} + \mathcal{O} \left(\frac{1}{k^2}\right),\quad k\to\infty,
\end{equation}
where
\begin{align}\label{posee}
	M_1^P(\hat{s};\bar{p},\bar{q},\bar{r}) = \frac{i}{2} \begin{pmatrix} -\int_{\hat{s}}^\infty \omega^2(x;\bar{p},\bar{q},\bar{r}) d x & -\omega(\hat{s};\bar{p},\bar{q},\bar{r})  \\[0.5em] \omega(\hat{s};\bar{p},\bar{q},\bar{r}) & \int_{\hat{s}}^\infty \omega^2(x;\bar{p},\bar{q},\bar{r}) d x  \end{pmatrix}.
\end{align}

\end{document}